\documentclass[prd,aps,notitlepage,twocolumn,longbibliography,nofootinbib]{revtex4-1} 
\usepackage{amsfonts,amssymb,amsmath,mathrsfs,graphicx,xcolor,bm,mathtools,physics,orcidlink,url,revsymb}
\let\standardnot\not
\let\standardwidehat\widehat
\let\standardwidetilde\widetilde
\usepackage[mathx]{mathabx}
\let\not\standardnot
\let\widehat\standardwidehat
\let\widetilde\standardwidetilde
\definecolor{ultramarine}{rgb}{0.07, 0.04, 0.56}
\definecolor{cadmiumgreen}{rgb}{0.0, 0.42, 0.24}
\definecolor{indigo(dye)}{rgb}{0.0, 0.25, 0.42}
\usepackage{hyperref}
\hypersetup{
colorlinks=true,
citecolor=ultramarine,
linkcolor=cadmiumgreen,
urlcolor=indigo(dye),
pdftitle={Matsubara modes of Kerr black holes: Horizon decomposition, exact residues, and excitation factors},
pdfauthor={Hayato Motohashi},
}
\makeatletter
\let\HrefOrig\href
\renewcommand*{\href}[2]{\HrefOrig{#1}{#2}}
\makeatother

\usepackage[Euler]{upgreek} 

\newcommand{\be}{\begin{equation}}  
\newcommand{\ee}{\end{equation}}

\newcommand{\ve}{\varepsilon}
\renewcommand{\Re}{{\rm Re}\,}
\renewcommand{\Im}{{\rm Im}\,}

\newcommand{\HeunC}{\mathrm{HeunC}}
\newcommand{\res}{\operatorname*{Res}}
\newcommand{\sfconj}[1]{\widecheck{#1}}

\numberwithin{equation}{section}
\renewcommand{\theequation}{\arabic{section}.\arabic{equation}}

\begin{document}

\title{Matsubara modes of Kerr black holes:\\Horizon decomposition, exact residues, and excitation factors}

\author{Hayato Motohashi\,\orcidlink{0000-0002-4330-7024}}
\affiliation{Department of Physics, Tokyo Metropolitan University, 1-1 Minami-Osawa, Hachioji, Tokyo 192-0397, Japan}


\begin{abstract}
We analyze Matsubara modes of Kerr black holes, namely the poles of the horizon in/out components of the Green's function for the radial Teukolsky equation at the Matsubara frequencies, together with their residues.
We classify the poles on the upper and lower Matsubara sequences, an additional pole at the central Matsubara frequency, at which the Wronskian of the horizon ingoing and outgoing solutions vanishes, and the zero-frequency singularity.
We then derive the exact residues of the horizon components of the Green's function, which allow us to define Matsubara excitation factors analogous to the quasinormal-mode excitation factors, to obtain an exact formula for them, and to evaluate them as functions of the black-hole spin.
Toward extremality, we obtain the leading behavior of the horizon-normalized excitation factors analytically.
We also clarify the origin of the spin-dependent shift of the Matsubara frequencies in the Teukolsky formalism relative to those in the Regge--Wheeler formalism.
\end{abstract}

\maketitle  

\tableofcontents

\section{Introduction}
\label{sec:intro}

Black-hole ringdown is commonly described in terms of quasinormal modes (QNMs), whose complex frequencies encode damped oscillation in the time domain, and correspond to poles of the Green's function in the frequency domain~\cite{Leaver:1986gd,Andersson:1996cm}.
The contribution of each QNM to the response factorizes into an excitation factor, which depends only on the black hole and the mode, and factors that depend on the source and the observer~\cite{Leaver:1986gd,Sun:1988tz,Andersson:1995zk,Berti:2006wq,Dolan:2011fh}.
Excitation factors thus measure how strongly each mode can be excited, independently of the source, and consistent values of the excitation factors for Kerr black holes have recently been established by four independent methods: Leaver's method combined with the Mano--Suzuki--Takasugi (MST) formalism~\cite{Motohashi:2024fwt}, the squared biorthogonal norm~\cite{Motohashi:2024fwt}, the Sasaki--Nakamura formalism~\cite{Lo:2025njp}, and confluent Heun functions~\cite{Kubota:2025hjk}. 
The QNM frequencies and excitation factors are determined by the mass and spin of the black hole and hence play important roles in black-hole spectroscopy~\cite{Berti:2025hly}. 
Yet, a complete causal response also involves the prompt signal and, in asymptotically flat spacetimes, late-time power-law tails~\cite{Price:1972pw}.
For the prompt signal, the Matsubara frequencies provide a complementary perspective.

The Matsubara frequencies originate in finite-temperature quantum statistical mechanics~\cite{Matsubara:1955ws}.
For bosonic fields at temperature $T$, the Matsubara frequencies form the imaginary-frequency lattice $\omega_n=2\pi i nT$, with integer $n$~\cite{LeBellac1996,Kapusta:2006pm}.
For a rotating black hole, the corresponding horizon scale is set by the Hawking temperature $T_\mathrm{H}=\kappa_\mathrm{H}/(2\pi)$ and the corotating frequency $\omega-m\Omega_\mathrm{H}$.
Recent analyses of the P\"oschl--Teller problem~\cite{Kuntz:2025gdq,Arnaudo:2025uos} and of the Green's functions of the BTZ and Schwarzschild--de Sitter black holes~\cite{Arnaudo:2025uos} have shown how Matsubara sums can describe an early-time response in causal regions where a QNM expansion is not appropriate.
For Schwarzschild, the horizon decomposition provides a Matsubara representation near the event horizon~\cite{Arnaudo:2026tcy}, while studies of the infinity decomposition identify contributions from zero-frequency poles in a post-Minkowskian expansion~\cite{DeAmicis:2026tus} and from branch cuts~\cite{Su:2026fvj}.
The same frequencies have also been discussed in connection with horizon or redshift modes in black-hole ringdown, in particular for a particle plunging into a black hole~\cite{Mino:2008at,Zimmerman:2011dx,Oshita:2025qmn,DeAmicis:2025xuh,DeAmicis:2026wqd,Ma:2026hcb,Sun:2026mto,Kuntz:2026xep,Giataganas:2026efu,Kubota:2026qjh,Weller:2026wjh,Nakamoto:2026rah,DellaRocca:2026tvd,Abedi:2026mun}.
These results motivate identifying which Matsubara singularities occur in Kerr perturbations and which objects carry them.

In the Teukolsky formulation, our previous paper~\cite{Motohashi:2026mbn}, hereafter Paper~I, established the Matsubara pole structure of the horizon-normalized radial solutions and the connection coefficients at infinity for asymptotically flat subextremal Kerr black holes, and derived their residues from the confluent Heun representation of the radial solutions.
It was found that in the conventional up/down decomposition of the radial Green's function, the explicit Matsubara-pole factors cancel in the ratio of these coefficients, so that the Matsubara frequencies are not poles of the decomposed Green's function.
This leaves the question of how the same singularities appear when the Green's function is resolved into ingoing and outgoing horizon waves.
In this decomposition, the connection coefficients and homogeneous solutions must be considered together to distinguish singularities of the separate components from those of their sum.
A finite-frequency description of both the candidate poles and their residues is needed before investigating a Matsubara expansion of the response.
For Kerr, Ref.~\cite{Arnaudo:2026gtd} anticipates that a Matsubara sum replaces a QNM family near the horizon where the latter fails to converge, but, to our knowledge, the residues of the horizon components of the Kerr Green's function at the Matsubara frequencies have not been evaluated.
Nor have the corresponding excitation factors been defined or computed, although, as for QNMs, they would measure how strongly each of these poles can contribute to such a sum, independently of the source.

In this paper, Paper~II, we investigate the pole structure and residues of the horizon in/out decomposition of the Kerr Green's function.
In contrast to the up/down decomposition studied in Paper~I, the Matsubara frequencies remain poles of the individual horizon components, whose residues are candidate terms of a sum over the Matsubara index; the convergence of such a sum is not addressed here.
Our main aim is to define and evaluate the excitation factors of these poles, which we call Matsubara modes, in the same normalization as the QNM excitation factors, so that they measure how strongly each Matsubara mode is excited independently of the source.
To this end, we identify the Matsubara poles of the individual horizon components and derive their residues exactly.
We use the MST formalism~\cite{Mano:1996mf,Mano:1996gn,Mano:1996vt,Sasaki:2003xr} and Wronskian identities to relate the horizon connection coefficients to those at infinity.
We also examine the zero-frequency limit, including the scalar case and the nonzero-spin resonance at $ma=0$, and compare the horizon indices with those in the Regge--Wheeler formulation to clarify the role of spin weight in the Matsubara frequency shift.
From these residues, we obtain an exact expression for the Matsubara excitation factors and evaluate them numerically as functions of the black-hole spin, including their behavior toward extremality.

The rest of the paper is organized as follows.
Section~\ref{sec:Teu} fixes the homogeneous solutions and the two Green-function decompositions.
Section~\ref{sec:pole} derives the horizon pole and zero structure, and Sec.~\ref{sec:TeukolskyRW} explains the spin-dependent shift of the Matsubara frequencies.
Section~\ref{sec:time} gives the exact residue factorization and the cancellation of the residues in the full kernel, Sec.~\ref{sec:mm-excitation} defines and evaluates the Matsubara excitation factors, and Sec.~\ref{sec:con} concludes.
Throughout the paper, we work in units with $G=c=\hbar=k_\mathrm{B}=1$.
Frequencies and excitation factors are quoted in units $2M=1$, and spins and radii in units of $M$.

\section{Teukolsky homogeneous solutions}
\label{sec:Teu}

We fix the normalization of the homogeneous radial solutions and derive the connection identities used in the Green-function decompositions.
We first specify the angular continuation and four boundary-normalized radial solutions, then obtain the amplitude relations from their Wronskians, and construct the two decompositions of the same Green's function.
We use the mode convention $e^{-i\omega t+im\phi}$.

The homogeneous radial Teukolsky equation for perturbations of spin weight $s$ in Boyer--Lindquist coordinates is given by~\cite{Teukolsky:1972my,Teukolsky:1973ha}
\begin{align}
&\Delta^2 {}_sR_{\ell m}''+(s+1)\Delta\Delta'{}_sR_{\ell m}' \notag\\
&+[K^2-2is(r-M)K+(4is\omega r-\lambdabar)\Delta]{}_sR_{\ell m}=0,
\label{eq:Frob-polynomial-radial}
\end{align}
where primes here denote $r$ derivatives and
\begin{align}
\Delta&=r^2-2Mr+a^2=(r-r_+)(r-r_-),
\\
r_\pm&=M\pm\sqrt{M^2-a^2},\\
K&=(r^2+a^2)\omega-ma,\\
\lambdabar&={}_sA_{\ell m}(a\omega)+a^2\omega^2-2ma\omega.
\end{align}

The angular eigenvalue ${}_sA_{\ell m}(a\omega)$ is normalized so that ${}_sA_{\ell m}(0)=\ell(\ell+1)-s(s+1)$.
The argument of ${}_sA_{\ell m}$ is the dimensionless spheroidicity $a\omega$.
The label $\ell$ specifies the eigenvalue at $a\omega=0$; away from that point, we follow its analytic continuation along a specified path in the complex $a\omega$ plane.
Individual eigenvalues can have exceptional points, i.e., branch points, where two angular modes coalesce, so this spherical-limit label alone does not specify a globally single-valued eigenvalue~\cite{Casals:2016soq,Su:2026gmp}.
Each radial solution and connection coefficient below uses the same selected angular sheet; Sec.~\ref{sec:exact-cancellation} specifies the local continuation used for the residue identities.

For reference, two large-frequency behaviors are known near the imaginary $a\omega$ axis~\cite{Berti:2005gp,Vickers:2022ivk},
\begin{align}
\begin{aligned}
 {}_sA_{\ell m}(a\omega)&=\order{|a\omega|} &&\text{(prolate)},\\
 {}_sA_{\ell m}(a\omega)&=-a^2\omega^2+\order{|a\omega|} &&\text{(oblate)},
\end{aligned}
 \label{eq:angular-branch-classes}
\end{align}
as $|a\omega|\to\infty$ along the selected near-imaginary continuation, at fixed nonzero $a$ and fixed angular labels.
The names refer to the asymptotic expansion that the eigenvalue follows: the first line is the leading behavior of the expansion for purely imaginary $a\omega$~\cite{Flammer:1957,Berti:2005gp}, which is the prolate case of the spheroidal equation, and the second line that of the expansion for real $a\omega$~\cite{Breuer:1977,Casals:2004zq,Berti:2005gp}, the oblate case.
Both classes occur near the imaginary axis, where Ref.~\cite{Vickers:2022ivk} calls them normal and anomalous, respectively.
These names specify asymptotic behavior on the chosen continuation path, rather than additional boundary conditions for the angular equation.
The finite-frequency residue identities in Sec.~\ref{sec:exact-residue-factorization} require a specified angular sheet but do not assume either of these large-frequency behaviors.

Gravitational spin weight does not select the prolate class by itself: Ref.~\cite{Vickers:2022ivk}, Sec.~III.3 and Fig.~4, exhibits a sequence of the oblate class for $s=2$, $\ell=3$, $m=2$ on the imaginary spheroidicity axis.
The asymptotic class must therefore be determined for the angular state and continuation path used in the Green's function.

The radial Teukolsky equation~\eqref{eq:Frob-polynomial-radial} has a two-dimensional homogeneous solution space.
Four standard scattering solutions can be distinguished by their asymptotic behavior at the horizon and at infinity.
We follow the conventional in/up/out/down nomenclature for the four scattering solutions~\cite{Chrzanowski:1974nr}.
Although any pair of linearly independent homogeneous solutions may be used, a conventional choice is the in and up solutions, which satisfy
\begin{align} 
{}_sR^\mathrm{in}_{\ell m}(r) &\to
\begin{cases}
\Delta^{-s}e^{-ik r_*}, & (r\to r_+), \\
\begin{aligned}&{}_sB^\mathrm{ref}_{\ell m}r^{-1-2s}e^{i\omega r_*}\\
&\quad + {}_sB^\mathrm{inc}_{\ell m}r^{-1}e^{-i\omega r_*}\end{aligned}, & (r\to \infty),
\end{cases} \label{eq:Rinasymp} \\
{}_sR^\mathrm{up}_{\ell m}(r) &\to
\begin{cases}
\begin{aligned}&{}_sC^\mathrm{up}_{\ell m}e^{ik r_*}\\
&\quad + {}_sC^\mathrm{ref}_{\ell m}\Delta^{-s}e^{-ik r_*}\end{aligned}, & (r\to r_+), \\
r^{-1-2s}e^{i\omega r_*}, & (r\to \infty),
\end{cases}
\label{eq:Rupasymp}
\end{align}
where 
\begin{align}
k= \omega-m\Omega_\mathrm{H},
\label{eq:k-veplus-main}
\end{align}
and
\begin{align}
\Omega_\mathrm{H}
=\frac{a}{2Mr_+},
\qquad
\kappa_\mathrm{H}=\frac{r_+-r_-}{2(r_+^2+a^2)}.
\end{align}
Here, ${}_sB^\mathrm{inc/ref}_{\ell m}$ and ${}_sC^\mathrm{up/ref}_{\ell m}$ are complex asymptotic amplitudes.
Note that here we normalize ${}_sR^\mathrm{in}_{\ell m}$ and ${}_sR^\mathrm{up}_{\ell m}$ so that the transmission amplitudes are unity; see also \eqref{eq:Rin-norm} and \eqref{eq:Rup-norm} in Appendix~\ref{app:mst}.

The tortoise coordinate $r_*$ is defined by $\dd r_*/\dd r=(r^2+a^2)/\Delta$, and we fix the integration constant by the conventional choice
\be \label{eq:tortoise} r_* = r + \frac{2Mr_+}{r_+ - r_-}\ln\frac{r-r_+}{2M} - \frac{2Mr_-}{r_+ - r_-}\ln\frac{r-r_-}{2M}. \ee
We also write $d=r_+-r_-$ and $x=(r-r_+)/d$.
Near the horizon, $r_*=(2\kappa_{\rm H})^{-1}\ln x+C_{\rm H}+o(1)$, where the constant $C_{\rm H}=\lim_{r\to r_+}[r_*-(2\kappa_\mathrm H)^{-1}\ln x]$ only records the normalization of the horizon waves; in the convention \eqref{eq:tortoise},
\begin{align}
C_\mathrm{H}=r_++2M\ln[d/(2M)].
\label{eq:CH-residue-normalization}
\end{align}

The other two homogeneous solutions are defined analogously:
\begin{align}
{}_sR^\mathrm{out}_{\ell m}&\to e^{ik r_*}, & (r\to r_+), \\
{}_sR^\mathrm{down}_{\ell m}&\to r^{-1}e^{-i\omega r_*}, & (r\to \infty),
\end{align}
and can be constructed from the corresponding spin-flipped solutions ${}_{-s}R^\mathrm{in}_{\ell m}$ and ${}_{-s}R^\mathrm{up}_{\ell m}$ through the conjugation relations
\begin{align}
\label{eq:Routin} {}_sR^\mathrm{out}_{\ell m}&= \Delta^{-s} {}_s\sfconj{R}^\mathrm{in}_{\ell m},\\
\label{eq:Rdownup} {}_sR^\mathrm{down}_{\ell m}&= \Delta^{-s} {}_s\sfconj{R}^\mathrm{up}_{\ell m}.
\end{align}
Here, we introduce the spin-flip conjugation
\begin{align}
{}_{s}\sfconj{R}^\mathrm{in/up}_{\ell m}(\omega,r) \coloneqq \bigl[{}_{-s}R^\mathrm{in/up}_{\ell m}(\omega^*,r)\bigr]^*,
\end{align}
where we have written the $\omega$ dependence explicitly to take into account the complex conjugation.
The spin-$-s$ eigenstate at $\omega^*$ is continued along the complex-conjugate path of the chosen spin-$s$ state at $\omega$, starting with the paired spherical states.
This convention preserves the angular spin-flip identity needed for \eqref{eq:Routin} and \eqref{eq:Rdownup}; independently chosen sheets need not satisfy these radial relations.
We also apply this notation to the asymptotic amplitudes:
\begin{align}
{}_{s}\sfconj{B}^\mathrm{inc/ref}_{\ell m}(\omega)
&\coloneqq \bigl[{}_{-s}B^\mathrm{inc/ref}_{\ell m}(\omega^*)\bigr]^*, \\
{}_{s}\sfconj{C}^\mathrm{up/ref}_{\ell m}(\omega)
&\coloneqq \bigl[{}_{-s}C^\mathrm{up/ref}_{\ell m}(\omega^*)\bigr]^* .
\end{align}

The asymptotic behavior of $R^\mathrm{out}$ and $R^\mathrm{down}$ is then
\begin{align}
{}_{s}R^\mathrm{out}_{\ell m}&\to 
\begin{cases}
e^{ik r_*}, & (r\to r_+), \\
\begin{aligned}&{}_{s}\sfconj{B}^\mathrm{ref}_{\ell m}r^{-1}e^{-i\omega r_*}\\
&\quad + {}_{s}\sfconj{B}^\mathrm{inc}_{\ell m}r^{-1-2s}e^{i\omega r_*}\end{aligned}, & (r\to \infty),
\end{cases} \label{eq:Routasymp} \\
{}_{s}R^\mathrm{down}_{\ell m}&\to 
\begin{cases}
\begin{aligned}&{}_{s}\sfconj{C}^\mathrm{up}_{\ell m}\Delta^{-s}e^{-ik r_*}\\
&\quad + {}_{s}\sfconj{C}^\mathrm{ref}_{\ell m}e^{ik r_*}\end{aligned}, & (r\to r_+), \\
r^{-1}e^{-i\omega r_*}, & (r\to \infty). 
\end{cases} \label{eq:Rdownasymp} 
\end{align}
With the aid of this notation, below we omit the subscripts $s$ and $\ell m$ whenever no confusion arises.

At generic frequencies, the pairs $(R^\mathrm{in},R^\mathrm{out})$ and $(R^\mathrm{down},R^\mathrm{up})$ form bases adapted to the horizon and to infinity, respectively, as they describe ingoing and outgoing waves at the respective boundary.
Matching the stated boundary normalizations gives
\begin{align}
\label{eq:Rindecomp}
R^\mathrm{in}(r)&=B^\mathrm{ref}R^\mathrm{up}(r)+B^\mathrm{inc}R^\mathrm{down}(r), \\
\label{eq:Routdecomp}
R^\mathrm{out}(r)&=\sfconj{B}^\mathrm{inc}R^\mathrm{up}(r)+\sfconj{B}^\mathrm{ref}R^\mathrm{down}(r), \\
\label{eq:Rupdecomp}
R^\mathrm{up}(r)&=C^\mathrm{ref}R^\mathrm{in}(r)+C^\mathrm{up}R^\mathrm{out}(r),\\
\label{eq:Rdowndecomp}
R^\mathrm{down}(r)&= \sfconj{C}^\mathrm{up}R^\mathrm{in}(r)+\sfconj{C}^\mathrm{ref}R^\mathrm{out}(r).
\end{align}
These are also consistent with the spin-flip conjugations.
In this sense, the asymptotic amplitudes $B^\mathrm{inc/ref}$, $C^\mathrm{up/ref}$ and their spin-flip conjugates may be regarded as connection coefficients between the horizon-adapted solution and the asymptotic basis at infinity.

For two radial solutions, we define the conserved Wronskian
\begin{equation}
 W[f,g]=\Delta^{s+1}\left(f\frac{\dd g}{\dd r}-g\frac{\dd f}{\dd r}\right),
 \label{eq:radial-Wronskian-definition}
\end{equation}
such that $\dd W/\dd r=0$ follows from \eqref{eq:Frob-polynomial-radial}.
Evaluating it with the boundary normalizations gives
\begin{align}
 W[R^{\rm in},R^{\rm up}]&=2i\omega B^{\rm inc}, 
 \label{eq:boundary-Wronskians-in-up} \\
 W[R^{\rm in},R^{\rm out}]&=2i(r_+^2+a^2)(\omega-\omega_s),
 \label{eq:boundary-Wronskians-in-out}
\end{align}
where 
\begin{align}
\omega_s&\coloneqq m\Omega_\mathrm{H}+is\kappa_\mathrm{H},
\label{eq:Wronskian-pole}
\end{align}
which will play a special role below.
These identities fix both the Green-function denominator and the horizon-basis degeneracy at $\omega_s$.
We call $\omega_s$ the \emph{central Matsubara frequency}, or the central frequency for short: it is the point $n=s$ of the Matsubara lattice $\omega_n=m\Omega_{\rm H}+in\kappa_{\rm H}$ introduced in Sec.~\ref{sec:pole}, and it separates the upper and lower Matsubara sequences.

At $\omega_s$, the horizon-basis Wronskian $W[R^{\rm in},R^{\rm out}]$ vanishes as in \eqref{eq:boundary-Wronskians-in-out}; this differs from the QNM condition associated with $W[R^{\rm in},R^{\rm up}]$.
At $\omega_s$, the two horizon solutions are proportional,
\begin{equation}
R^{\rm in}(\omega_s,r)=d^{-2s}e^{2s\kappa_{\rm H}C_{\rm H}}R^{\rm out}(\omega_s,r), 
\label{eq:central-frequency-regular-solution}
\end{equation}
because their horizon series [Eq.~\eqref{eq:main-horizon-series} in Appendix~\ref{app:horizon-Frobenius}] have the same exponents $\sigma_{\rm in}=\sigma_{\rm out}=0$ and identical coefficients at the repeated index.

The asymptotic amplitudes in the infinity and horizon decompositions are not independent.  
There are six unordered pairs of the four homogeneous solutions and hence six pairwise Wronskians.
The four pairs consisting of one solution from the horizon basis $(R^\mathrm{in},R^\mathrm{out})$ and one from the infinity basis $(R^\mathrm{up},R^\mathrm{down})$ give the connection-coefficient relations
\begin{align}
C^\mathrm{up}
&=\frac{\omega B^\mathrm{inc}}{(r_+^2+a^2)(\omega-\omega_s)},
\label{eq:Cup-Binc-relation}
\\
C^\mathrm{ref}
&=-\frac{\omega\sfconj{B}^\mathrm{ref}}{(r_+^2+a^2)(\omega-\omega_s)},
\label{eq:Cref-Bref-relation}
\\
\sfconj{C}^\mathrm{up}
&=\frac{\omega\sfconj{B}^\mathrm{inc}}{(r_+^2+a^2)(\omega-\omega_s)},
\\
\sfconj{C}^\mathrm{ref}
&=-\frac{\omega B^\mathrm{ref}}{(r_+^2+a^2)(\omega-\omega_s)}.
\end{align}
More explicitly, these follow from the Wronskians of $(R^\mathrm{in},R^\mathrm{up})$, $(R^\mathrm{up},R^\mathrm{out})$, $(R^\mathrm{out},R^\mathrm{down})$, and $(R^\mathrm{down},R^\mathrm{in})$, respectively.
Again, the latter two can also be obtained by directly taking the spin-flip conjugation of the first two, using \eqref{eq:Routin} and \eqref{eq:Rdownup}.

The remaining two pairs, $(R^\mathrm{in},R^\mathrm{out})$ and $(R^\mathrm{up},R^\mathrm{down})$, give the determinant identities
\begin{align}
B^\mathrm{inc}\sfconj{B}^\mathrm{inc}
-B^\mathrm{ref}\sfconj{B}^\mathrm{ref}
&=\frac{(r_+^2+a^2)(\omega-\omega_s)}{\omega},
\\
C^\mathrm{up}\sfconj{C}^\mathrm{up}
-C^\mathrm{ref}\sfconj{C}^\mathrm{ref}
&=\frac{\omega}{(r_+^2+a^2)(\omega-\omega_s)}.
\label{eq:det-amplitude-relations}
\end{align}
The factor $\omega-\omega_s=k-is\kappa_\mathrm{H}$ is the Wronskian factor of the two Teukolsky horizon waves $\Delta^{-s}e^{-ikr_*}$ and $e^{ikr_*}$.

Thus, the four connection relations and the two determinant identities account for all six pairwise Wronskians, which are not algebraically independent in a two-dimensional solution space.
These identities are purely consequences of the boundary normalizations, the Wronskian, and the spin-flip conjugation; they do not rely on an explicit representation of the homogeneous solutions, such as their MST series.

The inhomogeneous radial Teukolsky equation can be solved by the Green's function method, where the Green's function is constructed from two linearly independent homogeneous solutions.
Choosing the conventional pair of $(R^\mathrm{in},R^\mathrm{up})$, the Green's function is given by
\begin{align}\label{eq:Green}
G(r,r') 
&= \frac{\Delta^s(r')}{2i\omega B^\mathrm{inc}} R^\mathrm{up}(r_>)R^\mathrm{in}(r_<),
\end{align}
where $r_>=\max(r,r')$ and $r_<=\min(r,r')$.
This normalization corresponds to a unit point source.
If ${}_sR_{\ell m}$ is replaced by $G(r,r')$, the left-hand side of \eqref{eq:Frob-polynomial-radial} divided by $\Delta$ equals $\delta(r-r')$, since $\partial_rG$ jumps by $1/\Delta(r')$ at $r=r'$ by \eqref{eq:boundary-Wronskians-in-up}.

Using \eqref{eq:Rindecomp} or \eqref{eq:Rupdecomp}, we can decompose the Green's function~\eqref{eq:Green} in two ways, the up/down or infinity-adapted decomposition
\begin{equation}
\begin{split} \label{eq:Gupdown}
G(r,r') &= G^\mathrm{up}(r,r') + G^\mathrm{down}(r,r') , \\
G^\mathrm{up}(r,r') &=
\frac{B^\mathrm{ref}}{2i\omega B^\mathrm{inc}} 
\Delta^s(r') R^\mathrm{up}(r_>) R^\mathrm{up}(r_<) , \\
G^\mathrm{down}(r,r') &=
\frac{1}{2i\omega } 
\Delta^s(r') R^\mathrm{up}(r_>) R^\mathrm{down}(r_<) ,
\end{split}
\end{equation}
and the in/out or horizon-adapted decomposition
\begin{equation}
\begin{split} \label{eq:Ginout}
G(r,r') &= G^\mathrm{in}(r,r') + G^\mathrm{out}(r,r') , \\
G^\mathrm{in}(r,r') &=
\frac{C^\mathrm{ref}}{2i\omega B^\mathrm{inc}} 
\Delta^s(r') R^\mathrm{in}(r_>) R^\mathrm{in}(r_<) , \\
G^\mathrm{out}(r,r') &=
\frac{C^\mathrm{up}}{2i\omega B^\mathrm{inc}} 
\Delta^s(r') R^\mathrm{out}(r_>) R^\mathrm{in}(r_<) .
\end{split}
\end{equation}
Plugging \eqref{eq:Cup-Binc-relation} and \eqref{eq:Cref-Bref-relation} into \eqref{eq:Ginout}, we can also write
\begin{equation}
\begin{split} \label{eq:Ginout-2} 
G^\mathrm{in}(r,r') &=
-\frac{\sfconj{B}^\mathrm{ref}}{B^\mathrm{inc}} \mathcal P R^\mathrm{in}(r_>) R^\mathrm{in}(r_<), \\
G^\mathrm{out}(r,r') &= \mathcal P R^{\rm out}(r_>)R^{\rm in}(r_<),
\end{split}
\end{equation}
where 
\begin{align}
\mathcal P(\omega,r')=\frac{\Delta^s(r')} {2i(r_+^2+a^2)(\omega-\omega_s)}.
\label{eq:mathcalP}
\end{align}

\section{Pole and zero structure}
\label{sec:pole}

\begin{figure*}[t]
\centering
\includegraphics[width=0.98\textwidth]{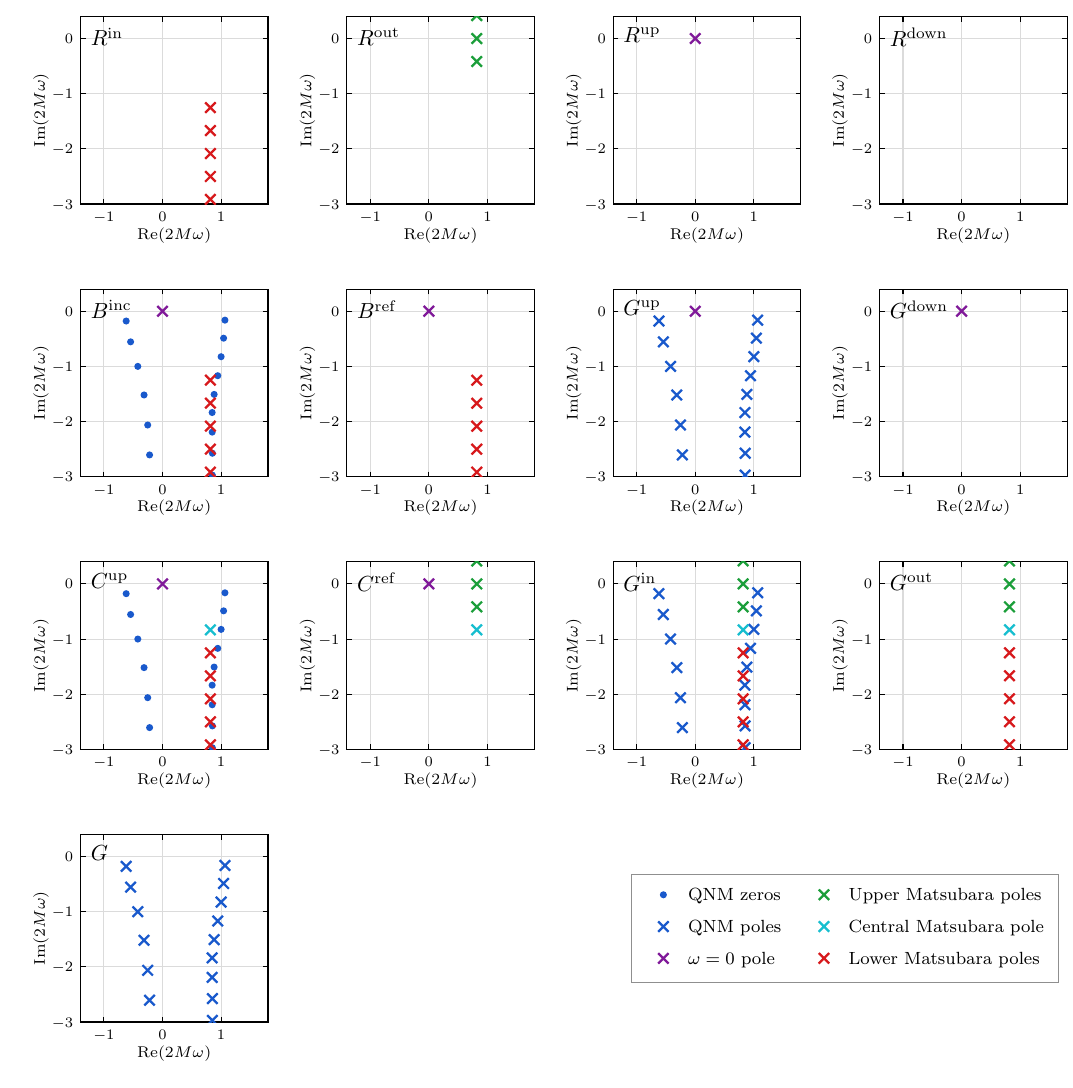}
\caption{Pole (crosses) and zero (dots) structure of Kerr Green's function building blocks in the complex frequency plane for $(s,\ell,m)=(-2,2,2)$ and $a/M=0.7$.
From left to right, the first row shows $R^{\rm in}$, $R^{\rm out}$, $R^{\rm up}$, and $R^{\rm down}$; the second row shows $B^{\rm inc}$, $B^{\rm ref}$, $G^{\rm up}$, and $G^{\rm down}$; the third row shows $C^{\rm up}$, $C^{\rm ref}$, $G^{\rm in}$, and $G^{\rm out}$.
The fourth row shows the full radial Green's function $G$.
The third row presents the results derived in this work; the other rows follow Fig.~1 in Paper~I.
The QNM (blue), lower (red), upper (green), and central (cyan) Matsubara, and zero-frequency (purple) pole-zero structures are shown, omitting branch cuts and any additional $r$-dependent poles or zeros.
The QNM frequencies are taken from the public dataset~\cite{motohashi_2024_12696857} associated with Ref.~\cite{Motohashi:2024fwt}.}
\label{fig:pole-structure-inout}
\end{figure*}

In Paper~I, we explored the pole and zero structure of the Green's function of Kerr perturbation in the up/down decomposition~\eqref{eq:Gupdown}. 
Below, we derive the pole and zero structure in the in/out decomposition~\eqref{eq:Ginout}.
A combined summary for a representative parameter set is shown in Fig.~\ref{fig:pole-structure-inout}.
We first trace the Matsubara candidates into the connection coefficients and sectoral kernels, then treat the separate zero-frequency limit.
As in Paper~I, we focus on the QNM, Matsubara, and zero-frequency pole-zero structures, including the pole at the central frequency $\omega_s$ of \eqref{eq:Wronskian-pole}, omitting the branch-cut structure and any additional $r$-dependent poles or zeros that may be present.
For instance, $R^\mathrm{in}(r)$ and $R^\mathrm{out}(r)$ are normalized by their horizon asymptotic forms \eqref{eq:Rinasymp} and \eqref{eq:Routasymp}, which have no Matsubara poles.
At fixed $r$, these solutions can still have Matsubara poles, but the residues vanish relative to the normalized leading term as $r\to r_+$; that is, the poles are accompanied by $r$-dependent zeros at the horizon.
This $r$-dependent structure is not considered in the present analysis and is not shown in Fig.~\ref{fig:pole-structure-inout}.

\subsection{Matsubara poles}
\label{sec:matsubara-poles}

For spin weight $s$, we distinguish upper and lower Matsubara sequences,
\be \label{eq:MM}
{}_s\omega_{mj}^{(\pm)} = m \Omega_\mathrm{H} + i [s \pm (j+1)] \kappa_\mathrm{H}, \quad (j=0,1,2,\ldots),
\ee
which, together with the central frequency $\omega_s$ of \eqref{eq:Wronskian-pole}, exhaust the lattice
\begin{equation}
 {}_s\omega_{mn}=m\Omega_{\rm H}+in\kappa_{\rm H},\qquad
 n=\begin{cases}
 s+j+1 & \text{(upper)},\\
 s & \text{(central)},\\
 s-j-1 & \text{(lower)},
 \end{cases}
 \label{eq:MM-lattice}
\end{equation}
with integer $n$.
For fixed $s$ and $m$ we write ${}_s\omega_{mn}$ simply as $\omega_n$.
Formally, the central frequency $n=s$ corresponds to $j=-1$ in the upper or lower sequence.
We refer to all $\omega_n$ as Matsubara frequencies: they are the frequencies at which the corotating frequency $\omega-m\Omega_{\rm H}$ takes the values $2\pi inT_{\rm H}$, where $T_{\rm H}=\kappa_{\rm H}/(2\pi)$ is the Hawking temperature.

The lattice itself does not depend on $s$, which only fixes its division into the upper sequence, $n>s$, the central frequency, $n=s$, and the lower sequence, $n<s$.
This division refers to the position relative to $n=s$ and should not be conflated with the sign of ${\rm Im}\,\omega_n$: for $s\ne0$ the central frequency is not real, and the real frequency $\omega_0=m\Omega_{\rm H}$ belongs to the upper sequence for $s<0$ and to the lower sequence for $s>0$.

Complex conjugation at fixed $m$ maps this lattice onto itself, $n\mapsto-n$.
For $s=-2$, for example, $({}_s\omega^{(+)}_{m0})^*={}_s\omega^{(+)}_{m2}$, ${}_s\omega^{(+)}_{m1}$ is real, $\omega_s^*={}_s\omega^{(+)}_{m3}$, and $({}_s\omega^{(-)}_{mj})^*={}_s\omega^{(+)}_{m,j+4}$.
The map $(\omega,m)\mapsto(-\omega^*,-m)$ takes each sequence, and $\omega_s$, for $m$ to the same sequence, with the same $j$, for $-m$.
Under $s\mapsto-s$, the two sequences are exchanged and conjugated, ${}_{-s}\omega^{(\pm)}_{mj}=({}_s\omega^{(\mp)}_{mj})^*$, and the central frequency for $-s$ is $\omega_{-s}=\omega_s^*$.

Equation~\eqref{eq:MM-lattice} specifies candidate horizon resonances, which need not all be poles.
The classification below and the residue formulae of Sec.~\ref{sec:time} hold under generic conditions: they apply at nonzero frequencies on a specified analytic continuation, away from angular branch points and from additional singularities of the radial functions or of the kernel at the same frequency, and the classification assumes nonvanishing residues.
Particular candidates can be removable, for example when the local coefficient that generates the pole of a homogeneous solution, the Frobenius obstruction (see Sec.~\ref{sec:exact-residue-factorization}), vanishes, or when another factor of a connection coefficient or of a kernel has a zero there. 
Poles that occur simultaneously in $G^{\rm in}$ and $G^{\rm out}$ are included; their cancellation in $G$, and the regularity conditions it requires, are discussed in Sec.~\ref{sec:exact-cancellation}, and the origin is treated in Sec.~\ref{sec:zero-frequency}.

\begin{figure}[t]
 \centering
 \includegraphics[width=\columnwidth]{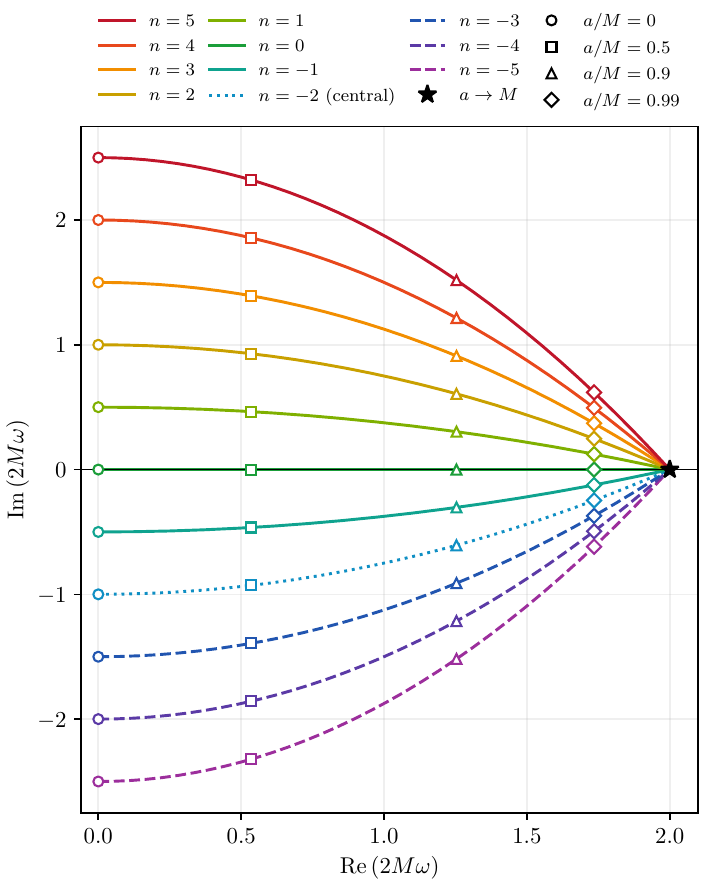}
 \caption{Trajectories of the Matsubara frequencies $\omega_n$ of \eqref{eq:MM-lattice} in the complex $2M\omega$ plane for $s=-2$, $m=2$, and $-5\le n\le5$, as the spin increases over $0\le a/M\le 1-10^{-12}$.
 Solid curves: upper sequence, $n>s$ ($n=-1,\ldots,5$); dotted curve: central frequency $n=s=-2$, $\omega_s$ of \eqref{eq:Wronskian-pole}; dashed curves: lower sequence, $n<s$ ($n=-3$, $-4$, $-5$).
 Symbols mark $a/M=0$ (circles), $0.5$ (squares), $0.9$ (triangles), and $0.99$ (diamonds); the star is the common limit $2M\omega=m$ for $a\to M$.
 The curves are the parabolic arcs \eqref{eq:MM-trajectory}.
 For $s=-2$ the point $n=0$ of the upper sequence is real, $\omega_0=m\Omega_{\rm H}$.}
 \label{fig:mm-frequencies}
\end{figure}

Since $r_-=a^2/r_+$, the horizon quantities are $2M\Omega_{\rm H}=a/r_+$ and $4M\kappa_{\rm H}=1-a^2/r_+^2$, where $a/r_+$ increases monotonically from $0$ to $1$ for $0\le a<M$, so that
\begin{equation}
 2M\omega_n=m\,\frac{a}{r_+}+\frac{in}{2}\left(1-\frac{a^2}{r_+^2}\right).
 \label{eq:MM-trajectory}
\end{equation}
For $m\ne0$, each Matsubara frequency thus moves along an arc of the parabola $\Im(2M\omega)=\frac{n}{2}[1-(\Re(2M\omega)/m)^2]$, from $2M\omega=in/2$ on the imaginary axis in the Schwarzschild limit to the real frequency $2M\omega=m$, at which all Matsubara frequencies accumulate in the extremal limit, where $\kappa_{\rm H}\to0$.
For $m=0$ the frequencies remain on the imaginary axis and accumulate at the origin.
Figure~\ref{fig:mm-frequencies} shows these trajectories for $s=-2$ and $m=2$ at the eleven lattice points.

The ingredients inherited from the up/down decomposition have the following generic pole-zero structure~\cite{Motohashi:2026mbn}:
The solution $R^\mathrm{in}$ has simple poles at ${}_s\omega^{(-)}_{mj}$ and $r$-dependent zeros, while $R^\mathrm{out}$ has simple poles at ${}_s\omega^{(+)}_{mj}$ and $r$-dependent zeros, the latter following from the spin-flip relation \eqref{eq:Routin}.
The coefficient $B^\mathrm{inc}$ has zeros at the QNM frequencies and simple poles on the same ${}_s\omega^{(-)}_{mj}$ sequence as $R^\mathrm{in}$, while $B^\mathrm{ref}$ has the same Matsubara poles.
These poles cancel in the ratio $B^\mathrm{ref}/B^\mathrm{inc}$ entering the up/down decomposition \eqref{eq:Gupdown} in the Kerr spacetime.
Thus, the explicit Matsubara poles cancel from the ratio $B^{\rm ref}/B^{\rm inc}$, whereas in general they remain in the horizon-normalized solutions $R^{\rm in}$ and $R^{\rm out}$.

We next determine which of these poles survive in the individual horizon in/out components.
In this paper, a \emph{sectoral pole} denotes a pole of an individual component, e.g., $G^\mathrm{in}$ or $G^\mathrm{out}$.
The term refers to a pole of a component, regardless of whether it cancels in the sum, as discussed after \eqref{eq:Ginout-pole-zero}.
Vanishing of the local obstruction $F_N^{(\pm)}$ instead removes the candidate Frobenius pole, as explained after \eqref{eq:main-obstruction} in Appendix~\ref{app:horizon-Frobenius}; this local removability is distinct from cancellation of two nonzero sectoral residues in their sum, and the zero-frequency limit is treated in Sec.~\ref{sec:zero-frequency}.

The general amplitude identities derived in Sec.~\ref{sec:Teu} now determine how the pole-zero structure is transferred to the horizon coefficients.  
From \eqref{eq:Cup-Binc-relation}, $C^\mathrm{up}$ has zeros at the QNM frequencies, i.e., at the zeros of $B^\mathrm{inc}$, and has the same Matsubara poles as $B^\mathrm{inc}$, except at special points where the explicit prefactor in \eqref{eq:Cup-Binc-relation} is singular or vanishing.  
In particular, the Wronskian factor generates the additional sectoral pole at the central Matsubara frequency \eqref{eq:Wronskian-pole}, unless it is removed by an accidental zero of $B^\mathrm{inc}$.  
This frequency is not included in the sequences ${}_s\omega^{(\pm)}_{mj}$ with $j\ge0$ in \eqref{eq:MM}, and its pole has a different origin: it comes from the zero of the horizon Wronskian rather than from a horizon resonance.
Thus, we obtain
\begin{align} \label{eq:Cup-pole-zero}
C^\mathrm{up}:\quad &\text{simple poles at }{}_s\omega^{(-)}_{mj}
\text{ and at }\omega_s, \notag\\
&\text{regular at }{}_s\omega^{(+)}_{mj}.
\end{align}
For the gravitational case $s=-2$, the central frequency lies in the lower half-plane at $\omega=m\Omega_\mathrm{H}-2i\kappa_\mathrm{H}$, whereas the superradiant-bound frequency $\omega=m\Omega_\mathrm{H}$ is not a singular point of the prefactor in \eqref{eq:Cup-Binc-relation}.  

Similarly, \eqref{eq:Cref-Bref-relation} explains why the Matsubara sequence of $C^\mathrm{ref}$ is the spin-flipped conjugate of that of $B^\mathrm{ref}$.
For $s=-2$, the superradiant-bound frequency $\omega=m\Omega_\mathrm{H}$ is precisely the $j=1$ member of the ${}_s\omega^{(+)}_{mj}$ sequence, since ${}_s\omega^{(+)}_{mj}=m\Omega_\mathrm{H}+i(s+j+1)\kappa_\mathrm{H}$.
At this point the prefactor in \eqref{eq:Cref-Bref-relation} is regular, and the pole of $C^\mathrm{ref}$ is inherited from the spin-flipped conjugate of $B^\mathrm{ref}$.
The same explicit prefactor also shows that $C^\mathrm{ref}$ shares the pole at the central frequency \eqref{eq:Wronskian-pole} with $C^\mathrm{up}$, unless it is removed by an accidental zero of the spin-flipped reflection coefficient.
By \eqref{eq:central-frequency-regular-solution}, $\sfconj B^{\rm ref}(\omega_s)=d^{2s}e^{-2s\kappa_{\rm H}C_{\rm H}}B^{\rm inc}(\omega_s)$, so that the two accidental zeros are the same condition, which holds only if $\omega_s$ is a QNM frequency.
Thus, we obtain 
\begin{align} \label{eq:Cref-pole-zero}
C^\mathrm{ref}:\quad &\text{regular at }{}_s\omega^{(-)}_{mj}, \notag\\
&\text{simple poles at }{}_s\omega^{(+)}_{mj}
\text{ and at }\omega_s.
\end{align}

The above pole structure of $C^\mathrm{up}$ and $C^\mathrm{ref}$ can also be directly read off from the MST expressions of $\bar C^\mathrm{up}$ and $\bar C^\mathrm{ref}$ in Appendix~\ref{app:mst}, the coefficients in the MST normalization, with $C^{\rm up/ref}=\bar C^{\rm up/ref}/\bar C^{\rm trans}$, as the transmission coefficient $\bar C^\mathrm{trans}$ is regular at the Matsubara frequencies for generic parameters.
In the notation of Appendix~\ref{app:mst}, $\mathcal O_H^\nu$ in \eqref{eq:def-barCup} contains the factor
\begin{align}
\mathcal O_H^\nu \propto
\frac{1}{\sin 2\pi i\ve_+}
\frac{\Gamma(1-s-2i\ve_+)}{\Gamma(1+s+2i\ve_+)},
\end{align}
whereas the matching coefficient contains
\begin{align}
K_\nu\propto \Gamma(1-s-2i\ve_+),
\end{align}
where $\ve_+\coloneqq k/(2\kappa_\mathrm{H})$.
Therefore, the gamma-function pole in $\mathcal O_H^\nu$ cancels in the ratio $\mathcal O_H^\nu/K_\nu$, but the sine factor remains.
At the frequencies ${}_s\omega^{(-)}_{mj}$, this produces a simple pole in $C^\mathrm{up}$.
The same sine factor also gives the pole at the central frequency \eqref{eq:Wronskian-pole}.
At the frequencies ${}_s\omega^{(+)}_{mj}$, the zero of $1/\Gamma(1+s+2i\ve_+)$ cancels the pole from $1/\sin 2\pi i\ve_+$, and $C^\mathrm{up}$ is regular for generic parameters.
Thus, we obtain \eqref{eq:Cup-pole-zero}.
The same conclusion follows from the $\nu\to-\nu-1$ terms, since they contain the same Matsubara factors.

On the other hand, in \eqref{eq:def-barCref},
\begin{align}
\mathcal I_H^\nu \propto \frac{1}{\sin 2\pi i\ve_+},
\end{align}
and hence $\mathcal I_H^\nu/K_\nu$ contains the factor
\begin{align}
\frac{1}{\sin 2\pi i\ve_+\,\Gamma(1-s-2i\ve_+)}.
\end{align}
The zero of $1/\Gamma(1-s-2i\ve_+)$ cancels the sine pole on ${}_s\omega^{(-)}_{mj}$, while no such cancellation occurs on ${}_s\omega^{(+)}_{mj}$.
The sine factor also gives the same pole at the central frequency \eqref{eq:Wronskian-pole}, in agreement with \eqref{eq:Cref-Bref-relation}.
Therefore, we obtain \eqref{eq:Cref-pole-zero} for generic values of the remaining parameters.
Again, the same conclusion follows from the $\nu\to-\nu-1$ terms.

The Matsubara pole-zero structure of $G^\mathrm{in}$ and $G^\mathrm{out}$ in \eqref{eq:Ginout} is most simply seen by factoring out the common piece $R^\mathrm{in}(r_<)/B^\mathrm{inc}$.
Since both $R^\mathrm{in}$ and $B^\mathrm{inc}$ have simple poles at ${}_s\omega^{(-)}_{mj}$, this common factor is regular there for generic parameters.
On the upper sequence, the ratio is regular if $R^\mathrm{in}$ and $B^\mathrm{inc}$ are regular and $B^\mathrm{inc}\ne0$; a zero of the denominator requires separate analysis.
Thus, the Matsubara poles of the two horizon components $G^\mathrm{in}$ and $G^\mathrm{out}$ are determined by the remaining factors $C^\mathrm{ref} R^\mathrm{in}(r_>)$ and $C^\mathrm{up} R^\mathrm{out}(r_>)$, respectively, up to factors that are regular at the Matsubara frequencies.

For $G^\mathrm{in}$, $C^\mathrm{ref}$ is regular at ${}_s\omega^{(-)}_{mj}$ and has simple poles at ${}_s\omega^{(+)}_{mj}$, while $R^\mathrm{in}$ has simple poles at ${}_s\omega^{(-)}_{mj}$ and is regular at ${}_s\omega^{(+)}_{mj}$.
Therefore, $G^\mathrm{in}$ generically has simple poles on both Matsubara sequences, and has a sectoral pole at the central frequency \eqref{eq:Wronskian-pole} through $C^\mathrm{ref}$, unless the corresponding coefficient residue vanishes accidentally.
One can also perform a similar analysis for $G^\mathrm{out}$, from the structure of $C^\mathrm{up}$ and $R^\mathrm{out}$.

Therefore, the generic Matsubara pole-zero structure of the horizon-decomposed Green's function is summarized as
\begin{align} \label{eq:Ginout-pole-zero}
G^\mathrm{in}, \ G^\mathrm{out}:\quad &\text{simple poles at }{}_s\omega^{(\pm)}_{mj}
\text{ and at }\omega_s.
\end{align}
In this sense, the horizon in/out decomposition distributes the two Matsubara sequences between the horizon connection coefficients and the horizon-adapted homogeneous solutions.
This is in sharp contrast with the up/down decomposition, where the explicit Matsubara poles in the connection coefficients cancel in $B^\mathrm{ref}/B^\mathrm{inc}$.

The Matsubara poles discussed above, on the two sequences ${}_s\omega^{(\pm)}_{mj}$ in \eqref{eq:MM} and at the central frequency $\omega_s$ in \eqref{eq:Wronskian-pole}, are sectoral poles of the horizon-resolved pieces.
At fixed finite radii where the full Green's function is holomorphic, these poles cancel in the sum of the two components, since the exact identity \eqref{eq:Rupdecomp} implies $G^\mathrm{in}+G^\mathrm{out}=G$; Sec.~\ref{sec:exact-cancellation} gives sufficient conditions.
We have also verified this cancellation numerically for representative finite-radius configurations, specified in Appendix~\ref{sec:finite-residue-checks}.
This is consistent with the cancellation of the explicit Matsubara factors discussed in Paper~I; it does not exclude a singularity of the full kernel coinciding with a Matsubara frequency.

The corresponding residues are obtained by isolating the simple sine pole.
Let
\begin{align}
\widehat{\mathcal O}_H^\nu \coloneqq  \sin(2\pi i\ve_+)\mathcal O_H^\nu,
\qquad 
\widehat{\mathcal I}_H^\nu \coloneqq  \sin(2\pi i\ve_+)\mathcal I_H^\nu.
\end{align}
The combinations needed below are $\widehat{\mathcal O}_H^\nu/K_\nu$ on the lower sequence and $\widehat{\mathcal I}_H^\nu/K_\nu$ on the upper sequence (and their $\nu\to-\nu-1$ partners).
These have finite limits for generic parameters; $\widehat{\mathcal O}_H^\nu$ itself still contains the lower-sequence gamma-function poles, which cancel against those of $K_\nu$.
Since $\ve_+=k/(2\kappa_\mathrm{H})$, one has
\begin{align}
\res_{\omega={}_s\omega^{(\pm)}_{mj}}
\frac{1}{\sin(2\pi i\ve_+)}
&=\frac{i\kappa_\mathrm{H}}{\pi}(-1)^{-s\mp j}.
\label{eq:sine-residue}
\end{align}
It follows that
\begin{widetext}
\begin{align}
\res_{\omega={}_s\omega^{(-)}_{mj}} C^\mathrm{up}
&=
\frac{i\kappa_\mathrm{H}}{\pi}
\left.
\frac{(-1)^{-s+j}e^{-\pi(\ve+is)}}{\bar C^\mathrm{trans}\sin2\pi\nu}
\left[
 e^{-i\pi\nu}\sin\pi(\nu-s+i\ve)\frac{\widehat{\mathcal O}_H^\nu}{K_\nu}
-i\sin\pi(\nu+s-i\ve)\frac{\widehat{\mathcal O}_H^{-\nu-1}}{K_{-\nu-1}}
\right]
\right|_{\omega={}_s\omega^{(-)}_{mj}},
\label{eq:Cup-MM-residue}
\\
\res_{\omega={}_s\omega^{(+)}_{mj}} C^\mathrm{ref}
&=
\frac{i\kappa_\mathrm{H}}{\pi}
\left.
\frac{(-1)^{-s-j}e^{-\pi(\ve+is)}}{\bar C^\mathrm{trans}\sin2\pi\nu}
\left[
 e^{-i\pi\nu}\sin\pi(\nu-s+i\ve)\frac{\widehat{\mathcal I}_H^\nu}{K_\nu}
-i\sin\pi(\nu+s-i\ve)\frac{\widehat{\mathcal I}_H^{-\nu-1}}{K_{-\nu-1}}
\right]
\right|_{\omega={}_s\omega^{(+)}_{mj}}.
\label{eq:Cref-MM-residue}
\end{align}
\end{widetext}

The residues of $G^\mathrm{in}$ and $G^\mathrm{out}$ are then obtained by multiplying these expressions by the remaining regular factors, or by using the residues of $R^\mathrm{in}$ and $R^\mathrm{out}$ inherited from Paper~I on the complementary sequence.
Defining the common regular factor
\begin{align}
\mathcal{H}(r,r')\coloneqq \Delta^s(r') \frac{R^\mathrm{in}(r_<)}{2i\omega B^\mathrm{inc}},
\end{align}
we obtain, for generic parameters,
\begin{align}
\res_{\omega={}_s\omega^{(-)}_{mj}}G^\mathrm{in}
&=
\left.
\mathcal{H}(r,r')C^\mathrm{ref}
\right|_{\omega={}_s\omega^{(-)}_{mj}}
\res_{\omega={}_s\omega^{(-)}_{mj}}R^\mathrm{in}(r_>),
\\
\res_{\omega={}_s\omega^{(+)}_{mj}}G^\mathrm{in}
&=
\left.
\mathcal{H}(r,r')R^\mathrm{in}(r_>)
\right|_{\omega={}_s\omega^{(+)}_{mj}}
\res_{\omega={}_s\omega^{(+)}_{mj}}C^\mathrm{ref}, \label{eq:Gin-upper-MM-residue} \\
\res_{\omega={}_s\omega^{(-)}_{mj}}G^\mathrm{out}
&=
\left.
\mathcal{H}(r,r')R^\mathrm{out}(r_>)
\right|_{\omega={}_s\omega^{(-)}_{mj}}
\res_{\omega={}_s\omega^{(-)}_{mj}}C^\mathrm{up},\label{eq:Gout-lower-MM-residue}
\\
\res_{\omega={}_s\omega^{(+)}_{mj}}G^\mathrm{out}
&=
\left.
\mathcal{H}(r,r')C^\mathrm{up}
\right|_{\omega={}_s\omega^{(+)}_{mj}}
\res_{\omega={}_s\omega^{(+)}_{mj}}R^\mathrm{out}(r_>),
\label{eq:GinGout-MM-residue}
\end{align}
where residues for $R^\mathrm{in}$ and $R^\mathrm{out}$ are given in Paper~I.
We shall also see an equivalent representation of \eqref{eq:Gout-lower-MM-residue} and \eqref{eq:GinGout-MM-residue} in terms of Frobenius series, which provides a direct finite-recurrence evaluation of the residues [see \eqref{eq:main-residue-factorization}].

\subsection{Zero-frequency pole}
\label{sec:zero-frequency}

We summarize the zero-frequency orders of the connection coefficients, homogeneous solutions, and Green's function components for all physical integer spins $s=0,\pm1,\pm2$ and $\ell\ge|s|$.
Paper~I analyzed the low-frequency scaling for $s\ne0$ without separately treating the horizon resonance at $ma=0$.
Here, we retain its nonresonant orders for $ma\ne0$, resolve that resonance, and include the scalar case $s=0$. 
The case distinctions arise from the horizon normalization and the horizon-basis Wronskian at zero frequency.
For $ma\ne0$, the two horizon indices have a nonzero imaginary separation, so no positive-order Frobenius denominator vanishes at $\omega=0$.
For $s\ne0$ and $ma=0$, their separation is the positive integer $|s|$; the nonzero obstruction derived in \eqref{eq:zero-frequency-spin-obstruction} produces a frequency pole in the smaller-index solution, which must be extracted before taking its static limit.
For $s=0$, neither horizon solution has such a pole, even when $ma=0$ and the indices coincide.
However, at $s=0$, $ma=0$ the horizon Wronskian in \eqref{eq:boundary-Wronskians-in-out} vanishes, so the individual horizon Green-function components require a separate limit.
These distinctions do not change the power $R^{\rm up}=\order{\omega^{s-\ell}}$; they determine how horizon-normalized solutions and connection coefficients enter the Green function.

The limits below are taken on a fixed low-frequency branch, at fixed nonextremal parameters and fixed exterior radii; they are not uniform limits toward the horizon or extremality.
For $s=0$ and for $s\ne0$, $ma=0$, the orders below are derived in Appendix~\ref{app:scalar-exception}, which also gives their nonzero leading coefficients; for $s\ne0$, $ma\ne0$, they are those of Paper~I.

To include the horizon resonance at $ma=0$ in the same formulas as the other cases, we define
\begin{equation}
 \eta_s=\begin{cases}1,&s>0\ \text{and}\ ma=0,\\0,&\text{otherwise}.\end{cases}
 \label{eq:zero-frequency-eta}
\end{equation}
The infinity amplitudes of the ingoing solution then obey
\begin{equation}
\begin{split}
 B^{\rm inc}&=\order{\omega^{s-\ell-1-\eta_s}},\\
 B^{\rm ref}&=\order{\omega^{-s-\ell-1-\eta_s}}.
\end{split}
\label{eq:B-low-frequency-orders}
\end{equation}
The common factor $\omega^{-\eta_s}$ comes from the horizon normalization of $R^{\rm in}$.
The generic nonzero-spin powers agree with Paper~I; for $s>0$, $ma=0$, both exponents in its Eq.~(C17) require the additional $-1$.
The leading coefficients for this case and for the scalar case are given in \eqref{eq:resonant-B-leading} and \eqref{eq:scalar-static-amplitudes}, respectively.

The spin-flipped counterparts of \eqref{eq:B-low-frequency-orders} are
\begin{align}
\begin{aligned}
 \sfconj{B}^{\rm inc}&=\order{\omega^{-s-\ell-1-\eta_{-s}}},\\
 \sfconj{B}^{\rm ref}&=\order{\omega^{s-\ell-1-\eta_{-s}}}.
\end{aligned}
 \label{eq:BincBref-spinflip-low-frequency-order}
\end{align}
Using the Wronskian identities \eqref{eq:Cup-Binc-relation} and \eqref{eq:Cref-Bref-relation}, the horizon connection coefficients can be written in the following exhaustive form:
\begin{align}
\begin{aligned}
 C^{\rm up}&=\begin{cases}
 \order{\omega^{s-\ell}},&ma\ne0\ \text{or}\ s<0,\\
 \order{\omega^{s-\ell-1}},&ma=0,\ s\ge0,
 \end{cases}
 \\
 C^{\rm ref}&=\begin{cases}
 \order{\omega^{s-\ell}},&ma\ne0\ \text{or}\ s>0,\\
 \order{\omega^{s-\ell-1}},&ma=0,\ s\le0.
 \end{cases}
\end{aligned}
 \label{eq:CupCref-zero-order}
\end{align}
For $s\ne0$, the Wronskian factor is nonzero at the origin, so the additional inverse power comes from $\eta_s$ for $C^{\rm up}$ and $\eta_{-s}$ for $C^{\rm ref}$.
For $s=0$, $ma=0$, it instead comes from the vanishing Wronskian factor $k=\omega$, and occurs in both coefficients; see Appendix~\ref{app:low-connection}.
Thus, for $s=-2$ and $ma=0$, the pole orders of $C^{\rm up}$ and $C^{\rm ref}$ are $\ell+2$ and $\ell+3$, respectively; at $ma\ne0$ both are $\ell+2$.

At fixed exterior radii, all four homogeneous solutions have the orders
\begin{equation}
\begin{split}
 R^{\rm in}&=\order{\omega^{-\eta_s}},\qquad
 R^{\rm out}=\order{\omega^{-\eta_{-s}}},\\
 R^{\rm up}&=\order{\omega^{s-\ell}},\qquad
 R^{\rm down}=\order{\omega^{-s-\ell}}.
\end{split}
\label{eq:R-low-frequency-orders}
\end{equation}
For $ma\ne0$ or $s=0$, both horizon solutions are regular at the origin.
For $ma=0$ and $s\ne0$, the nonzero Frobenius obstruction \eqref{eq:zero-frequency-spin-obstruction} gives a simple pole of $R^{\rm in}$ for $s>0$ and of $R^{\rm out}$ for $s<0$; the other horizon solution remains regular.
The corresponding infinity limits are given in \eqref{eq:resonant-infinity-limits}.

The final orders of the Green's function components are simpler and hold for all the spins specified above:
\begin{align}
\begin{aligned}
 G^{\rm up},\ G^{\rm down}&=\order{\omega^{-2\ell-1}},
 \\
 G^{\rm in},\ G^{\rm out}&=\begin{cases}
 \order{1},&ma\ne0,\\
 \order{\omega^{-1}},&ma=0.
 \end{cases}
\end{aligned}
 \label{eq:G-up-down-out-in-zero-frequency}
\end{align}
The singular terms cancel in either decomposition, giving the same finite full Green's function in every case:
\begin{equation}
 G=G^{\rm up}+G^{\rm down}=G^{\rm in}+G^{\rm out}=\order{1}.
 \label{eq:G-full-zero-frequency}
\end{equation}
Here, regularity refers to the absence of a divergent pole term, and does not exclude branch-point nonanalyticity.
For $s=0$, the finite horizon-sector limits at $ma\ne0$ and the opposite pole coefficients at $ma=0$ are given in \eqref{eq:scalar-static-sector-finite} and \eqref{eq:scalar-static-sector-poles}.
For $s\ne0$, $ma=0$, the finite static kernel is given in \eqref{eq:resonant-static-Green}.

These results follow from the cancellation of the common horizon-normalization factor in the Green kernel.
In the up/down decomposition, $B^{\rm ref}/B^{\rm inc}=\order{\omega^{-2s}}$ remains unchanged even when $\eta_s=1$.
In the in/out decomposition, the common factor satisfies
\begin{equation}
 \frac{R^{\rm in}(r_<)}{2i\omega B^{\rm inc}}=\order{\omega^{\ell-s}}
 \label{eq:common-zero-frequency-factor}
\end{equation}
for every case, and multiplies $C^{\rm ref}R^{\rm in}(r_>)$ or $C^{\rm up}R^{\rm out}(r_>)$, respectively.
For $s\ne0$, $ma=0$, the identity $\eta_s+\eta_{-s}=1$ gives a simple pole in each horizon sector; for $s=0$, $ma=0$, the extra inverse power instead comes from the scalar Wronskian factor.
The nonzero static Wronskians established in Appendix~\ref{app:scalar-exception} ensure the finite full kernel and hence the cancellation of these opposite pole terms.

Combining the pole-zero structure inherited from Paper~I with the new horizon-connection results derived above gives the summary shown in Fig.~\ref{fig:pole-structure-inout} for the representative case $(s,\ell,m)=(-2,2,2)$ and $a/M=0.7$.
The coefficient $C^\mathrm{up}$ has QNM zeros inherited from the zeros of $B^\mathrm{inc}$, Matsubara poles on ${}_s\omega^{(-)}_{mj}$, $\omega_s$, and, for the nonzero-spin example shown in the figure, a zero-frequency pole.
The coefficient $C^\mathrm{ref}$ has Matsubara poles on ${}_s\omega^{(+)}_{mj}$, including the superradiant-bound member $k=0$ for $(s,\ell,m)=(-2,2,2)$, together with the same pole at the central frequency and a zero-frequency pole, but it has no QNM pole or zero for generic parameters.

The component $G^\mathrm{in}$ has poles on all Matsubara frequencies ${}_s\omega_{mn}$, and retains the QNM poles from the common factor $1/B^\mathrm{inc}$.
By contrast, $G^\mathrm{out}$ has poles on all ${}_s\omega_{mn}$, but it has no QNM pole because the QNM zero of $C^\mathrm{up}$ cancels the zero of $B^\mathrm{inc}$ in the prefactor $C^\mathrm{up}/B^\mathrm{inc}$.
For the nonzero-spin case shown in the figure, the zero-frequency singularities of $C^\mathrm{up}$ and $C^\mathrm{ref}$ are canceled by the common Green-function factor, so neither $G^\mathrm{in}$ nor $G^\mathrm{out}$ has a zero-frequency pole.

\section{Origin of the spin-dependent Matsubara shift}
\label{sec:TeukolskyRW}

The Matsubara frequencies~\eqref{eq:MM} in the Teukolsky formalism depend explicitly on the spin weight $s$.
At first sight this may look different from the Matsubara structure in the Regge--Wheeler (RW) formulation of Schwarzschild perturbations (see Paper~I and Appendix~\ref{app:RWmst}).
In this section, we compare the Teukolsky and RW descriptions in the Schwarzschild limit, and clarify the origin of this difference in the Matsubara mode structure.
The point is that the spin-dependent shift is not a difference in the horizon temperature, but a difference in the local radial variable used to represent the perturbation.
The relevant local result is the Fuchs--Frobenius theory of a regular singular point~\cite{Fuchs:1865,Fuchs:1866,Frobenius:1873}; modern accounts include Refs.~\cite{Olver:1997:ASF,Coddington:1955,NIST:DLMF}, and see also Appendix~\ref{app:horizon-Frobenius}.

For $a=0$, the horizon surface gravity is $\kappa_\mathrm{H}=1/(4M)$.
Near the horizon, $r_*=r+2M\ln(r/2M-1)$ implies
\begin{align} \label{eq:horizon-asymptotics}
e^{\mp i\omega r_*} \propto (r-2M)^{\mp i\omega/(2\kappa_\mathrm{H})}, 
\end{align}
with a regular factor that is nonzero at $r=2M$.
In other words, the canonical RW ingoing and outgoing waves have the local Frobenius indices or characteristic exponents
\begin{align}
\rho^\mathrm{in/out}_\mathrm{RW}=\mp\frac{i\omega}{2\kappa_\mathrm{H}}.
\label{eq:RW-local-indices}
\end{align}
There is no spin-weight prefactor in these local behaviors.
Consequently, the corresponding local Matsubara sequence is not shifted by $s$; in the notation of Appendix~\ref{app:RWmst}, the canonical RW sequences are 
\begin{align}\label{eq:RW-MM}
\omega_{\mathrm{RW},j}^{(\pm)}=\pm i (j+1)\kappa_\mathrm{H}, \qquad (j=0,1,2,\ldots).
\end{align}

The RW formulation has no nonzero counterpart of the pole at the Teukolsky central frequency, since the Wronskian of the two RW horizon waves, proportional to $2i\omega$, has no factor $\omega-\omega_s$ (Appendix~\ref{app:RWmst}).

By contrast, the Teukolsky radial functions are normalized at the horizon as in \eqref{eq:Rinasymp} and \eqref{eq:Routasymp}: 
\begin{align}
R^\mathrm{in}\to \Delta^{-s}e^{-ik r_*},
\qquad
R^\mathrm{out}\to e^{+ik r_*}.
\label{eq:Teuk-horizon}
\end{align}
Since $\Delta\propto r-r_+$ and $e^{\mp ikr_*}\propto (r-r_+)^{\mp ik/(2\kappa_\mathrm{H})}$ near the horizon, the local indices of the Teukolsky ingoing and outgoing solutions are
\begin{align}
\rho^\mathrm{in}_\mathrm{T}
&=-s-\frac{ik}{2\kappa_\mathrm{H}},
&
\rho^\mathrm{out}_\mathrm{T}
&=+\frac{ik}{2\kappa_\mathrm{H}}.
\label{eq:Teuk-local-indices-Kerr}
\end{align}
At $\omega=\omega_s$, the two indices in \eqref{eq:Teuk-local-indices-Kerr} coincide at $-s/2$, explaining the horizon-basis degeneracy in \eqref{eq:boundary-Wronskians-in-out}.

Therefore, for $a=0$, where $k=\omega$, the Teukolsky ingoing solution differs from the canonical RW ingoing wave by the local-index shift $-s$.
For the gravitational variable with $s=-2$, this is the familiar $+2$ shift, ${}_{-2}R^\mathrm{in}\to \Delta^2 e^{-i\omega r_*}$.

This shift can be understood directly from the Chandrasekhar transformation.
For $s=-2$, the Chandrasekhar transformation from the RW master function $X$ to the Teukolsky radial function with $a=0$ can be written as~\cite{1975RSPSA.343..289C,Sasaki:2003xr}
\begin{align}
{}_{-2}R
=\frac{\Delta}{c_0}
\left(\frac{\dd}{\dd r_*}+i\omega\right)
\frac{r^2}{\Delta}
\left(\frac{\dd}{\dd r_*}+i\omega\right)
(rX).
\label{eq:Chandra-near-horizon-schematic}
\end{align}
Here, $c_0=(\ell -1)\ell(\ell +1)(\ell +2)-12iM\omega$, and this form of the transformation assumes $c_0\ne0$.

The operator $\dd/\dd r_*+i\omega$ annihilates the leading part of a pure ingoing wave:
\begin{align}
\left(\frac{\dd}{\dd r_*}+i\omega\right)e^{-i\omega r_*}=0.
\end{align}
When it acts on a regular function multiplying $e^{-i\omega r_*}$, the first nonvanishing term is suppressed by $\dd r/\dd r_*=\Delta/r^2$.
Thus, each cancellation supplies one power of $\Delta$ in the near-horizon expansion.
Taking into account the explicit factors in \eqref{eq:Chandra-near-horizon-schematic}, one obtains
\begin{align}
X^\mathrm{in}\sim e^{-i\omega r_*}
\quad\Longrightarrow\quad
{}_{-2}R^\mathrm{in}\sim \Delta^2 e^{-i\omega r_*}.
\end{align}

On the other hand, for an outgoing wave,
\begin{align}
\left(\frac{\dd}{\dd r_*}+i\omega\right)e^{+i\omega r_*}=2i\omega e^{+i\omega r_*},
\end{align}
so the leading outgoing behavior is not annihilated.
The same transformation then gives
\begin{align}
X^\mathrm{out}\sim e^{+i\omega r_*}
\quad\Longrightarrow\quad
{}_{-2}R^\mathrm{out}\sim e^{+i\omega r_*},
\end{align}
in agreement with \eqref{eq:Teuk-horizon} for $a=0$.

These correspondences hold for generic $\omega$.
Carrying out both derivatives in \eqref{eq:Chandra-near-horizon-schematic}, the leading coefficient of the image of $X^\mathrm{out}$ is $-8M^2\omega(4M\omega+i)/c_0$, which vanishes at $\omega=0$ and at $\omega=-i\kappa_\mathrm{H}$.
The latter is the $j=0$ point of the lower RW sequence \eqref{eq:RW-MM} and, for $s=-2$, the Teukolsky point $n=-1$ of the upper sequence; there the image of $X^\mathrm{out}$ starts with the exponent of $R^\mathrm{in}$ and is proportional to $R^\mathrm{in}$.
Conversely, the leading coefficient of the image of $X^\mathrm{in}$ has poles at the first two lower RW points, $\omega=-i\kappa_\mathrm{H}$ and $-2i\kappa_\mathrm{H}$, which for $s=-2$ are the Teukolsky points $n=-1$ and $n=-2$, the latter being the central frequency; there $X^\mathrm{in}$ has poles, whereas $R^\mathrm{in}$ is regular.
This provides a simple local explanation of why the Teukolsky and RW variables assign different Frobenius indices to the same physical horizon behavior.

We now make explicit how the confluent-Heun construction relates this local-index shift to the Matsubara frequencies.
Following the notations used in Paper~I, for Kerr, we denote $z=(r-r_-)/(r_+-r_-)$, so that the outer horizon is $z=1$, and write the radial function as $R=z^{\nu_1}(z-1)^{\nu_2}e^{\nu_3z}\psi(z)$.
The two local solutions of the resulting confluent Heun equation at $z=1$ have the schematic form
\begin{align}
\label{eq:HeunC-horizon-solutions}
\begin{split}
\psi_\mathrm{in}
&=\mathcal N_\mathrm{in} \HeunC(\ldots,\updelta,\ldots;1-z), \\
\psi_\mathrm{out}
&=\mathcal N_\mathrm{out} (1-z)^{1-\updelta}\HeunC(\ldots,2-\updelta,\ldots;1-z),
\end{split}
\end{align}
where the third parameter ($\updelta$ or $2-\updelta$) displayed in each $\HeunC$ is its local Frobenius parameter; the omitted Heun parameters and the normalization constants $\mathcal N_\mathrm{in/out}$ are regular for the present argument.
The exact expressions can be found in Paper~I.

For the standard local $\HeunC$ normalization, the coefficients of its power series, which follow from a three-term recurrence, have poles as functions of the third parameter where this parameter is a nonpositive integer.
Thus, $\psi_\mathrm{in}$ has poles at $\updelta=-j$, whereas $\psi_\mathrm{out}$ has poles at $2-\updelta=-j$, as derived explicitly in Paper~I.
For the Teukolsky equation, these parameters can be expressed as
\begin{align}
\label{eq:delta-expression}
\begin{split}
\updelta
&=1-s-\frac{ik}{\kappa_\mathrm{H}}, \\
2-\updelta
&=1+s+\frac{ik}{\kappa_\mathrm{H}}.
\end{split}
\end{align}

To express the Heun pole conditions $\updelta=-j$ and $2-\updelta=-j$ geometrically, we use the local indices of the Teukolsky horizon solutions in \eqref{eq:Teuk-local-indices-Kerr}.
For the standard confluent Heun equation, the local indices of $\psi$ at $z=1$ are $0$ and $1-\updelta$~\cite{ronveaux1995heun}.
The prefactor $(z-1)^{\nu_2}$ in the radial transformation shifts both indices by the same amount.
With the in/out assignment in \eqref{eq:HeunC-horizon-solutions}, this gives
\begin{align}
\rho^\mathrm{in}_\mathrm{T}=\nu_2,
\qquad
\rho^\mathrm{out}_\mathrm{T}=\nu_2+1-\updelta,
\label{eq:HeunC-to-Teuk-local-indices}
\end{align}
where $\nu_2=-s-ik/(2\kappa_\mathrm{H})$.
This is consistent with the local indices in \eqref{eq:Teuk-local-indices-Kerr}.
Hence, the Heun parameters are related to the Teukolsky local indices by
\begin{align}
\label{eq:delta-local-index-difference}
\begin{split}
\updelta
&=1+\rho^\mathrm{in}_\mathrm{T}-\rho^\mathrm{out}_\mathrm{T}, \\
2-\updelta
&=1+\rho^\mathrm{out}_\mathrm{T}-\rho^\mathrm{in}_\mathrm{T}.
\end{split}
\end{align}
Thus, the two Heun pole conditions are precisely the two possible Frobenius resonance conditions,
\begin{align}
\label{eq:Matsubara-Frobenius-resonance}
\begin{split}
\rho^\mathrm{in}_\mathrm{T}-\rho^\mathrm{out}_\mathrm{T}&=-(j+1), \\
\rho^\mathrm{out}_\mathrm{T}-\rho^\mathrm{in}_\mathrm{T}&=-(j+1),
\end{split}
\end{align}
with $j=0,1,2,\ldots$.

At these frequencies the difference of the two horizon exponents is a nonzero integer.
This resonance statement follows from the general local theory of a regular singular point.
The stronger statement that the selected $\HeunC$ solutions, and hence the fixed-sector connection coefficients, have simple poles there uses the specific confluent-Heun coefficient recurrence reviewed in Paper~I; it is not inferred from Frobenius theory alone.
Solving \eqref{eq:Matsubara-Frobenius-resonance} precisely gives \eqref{eq:MM}, which is the spin-dependent Matsubara sequence of the Teukolsky equation.

For the canonical RW variable, the corresponding exponents are instead those of \eqref{eq:RW-local-indices}, whose difference has no $-s$ term.
The same resonance condition then yields the unshifted lattice $\omega=\pm i(j+1)\kappa_\mathrm{H}$ in \eqref{eq:RW-MM}.
Hence, the Teukolsky shift in Matsubara frequencies is exactly the shift in the difference of the local Frobenius indices produced by the factor $\Delta^{-s}$, rather than a change of horizon temperature or boundary condition.
The locations of poles of individual homogeneous solutions and connection coefficients are consequently representation dependent; the full Green's functions are related only after the Chandrasekhar transformation and their respective normalizations are included.

\section{Exact residues and cancellation}
\label{sec:time}

The pole structure in Sec.~\ref{sec:pole} identifies the singularities of the horizon-resolved Green's functions.
We now give a finite-recurrence representation of the Matsubara residues.
We then explain the cancellation of the residues in the full Green's function kernel.
This representation separates a local horizon coefficient from the two regular radial solutions and provides an independent way to evaluate the MST residues.
Throughout this section, the observer and source radii are fixed in the exterior; no near-horizon or large-index approximation is made.

Appendix~\ref{app:horizon-Frobenius} reviews the Frobenius method at the horizon, derives the residue identities in this section, such as \eqref{eq:radial-solution-residues} and \eqref{eq:main-obstruction}, and relates them to the formulae of Paper~I.
Their numerical validation is provided in Appendix~\ref{sec:finite-residue-checks}.

\subsection{Exact residue factorization}
\label{sec:exact-residue-factorization}

We write the radial arguments as $r_{\rm o}$ and $r_{\rm s}$ for the observer and source, with $r_>=\max(r_{\rm o},r_{\rm s})$ and $r_<=\min(r_{\rm o},r_{\rm s})$.
The spin and angular labels remain fixed and are suppressed when unambiguous.
At each Matsubara frequency $\omega_n$ of \eqref{eq:MM-lattice}, we define the residue of the horizon ``out'' component,
\begin{equation}
\mathcal R_n(r_\mathrm{o},r_\mathrm{s})
\coloneqq\res_{\omega=\omega_n}{}_sG_{\ell m}^{\mathrm{out}}(r_\mathrm{o},r_\mathrm{s}),
\label{eq:bare-MM-residues}
\end{equation}
on the upper sequence, $n>s$, at the central frequency, $n=s$, and on the lower sequence, $n<s$; in terms of the sequences \eqref{eq:MM}, $n=s\pm(j+1)$ with $j=0,1,2,\ldots$.
These residues refer to the radial kernel before multiplication by a source profile.
Where the full Green's function is holomorphic, the residues of the two horizon components are opposite, as shown in \eqref{eq:sector-opposite-residues} below, so that the residue of $G^{\rm in}$ at $\omega_n$ is $-\mathcal R_n$.

Let
\begin{equation}
 N=j+1=|n-s|,
 \label{eq:N-of-n}
\end{equation}
in terms of the sequence index of \eqref{eq:MM-lattice}.
At a Matsubara frequency $\omega_n$ with $n\ne s$, the two horizon exponents \eqref{eq:Teuk-local-indices-Kerr} are $-(N+s)/2$ and $(N-s)/2$.
The radial solution with the larger exponent is regular in frequency at $\omega_n$; it is $R^{\rm in}$ on the upper sequence and $R^{\rm out}$ on the lower sequence.
We denote it by
\begin{equation}
 R^{\rm reg}_n(r)\coloneqq
 \begin{cases}
 R^{\rm in}(\omega_n,r) & (n\ge s),\\
 R^{\rm out}(\omega_n,r) & (n<s),
 \end{cases}
 \label{eq:regular-solution}
\end{equation}
where the central frequency $n=s$, at which both solutions are regular, is included for later use.

The solution with the smaller exponent, $R^{\rm out}$ on the upper sequence and $R^{\rm in}$ on the lower sequence, has a simple pole at $\omega_n$.
Its residue was derived in Paper~I from the confluent Heun representation of the radial solutions [its Eqs.~(33) and (34)]: it is a coefficient determined by the recurrence of the confluent Heun series, multiplied by a confluent Heun function with shifted parameters.
That function is the regular solution at the same frequency, as shown in Appendix~\ref{app:horizon-Frobenius}, and in the present normalization the residues read
\begin{align}
 \res_{\omega=\omega_n}R^{\rm out}
 &=\frac{i\kappa_{\rm H}}{N}d^{2s}e^{-2n\kappa_{\rm H}C_{\rm H}}F_N^{(+)}R^{\rm in}_n &&(n>s),\notag\\
 \res_{\omega=\omega_n}R^{\rm in}
 &=-\frac{i\kappa_{\rm H}}{N}d^{-2s}e^{2n\kappa_{\rm H}C_{\rm H}}F_N^{(-)}R^{\rm out}_n &&(n<s),
 \label{eq:radial-solution-residues}
\end{align}
where $R^{\rm in}_n\coloneqq R^{\rm in}(\omega_n,r)$ and $R^{\rm out}_n\coloneqq R^{\rm out}(\omega_n,r)$.
Thus, the residue of the solution with the pole is proportional to the regular one, $R^{\rm reg}_n$ of \eqref{eq:regular-solution}.
Here, $C_\mathrm{H}$ is the constant \eqref{eq:CH-residue-normalization} of the tortoise coordinate at the horizon.

The coefficient $F_N^{(\pm)}$, which we call the \emph{Frobenius obstruction}, is the remainder at order $N-1$ of the three-term recurrence of the horizon series of the solution with the pole, given in \eqref{eq:main-obstruction} of Appendix~\ref{app:frobenius-obstruction}. 
It is related to $A_{N-1}$ of Paper~I [Eq.~\eqref{eq:obstruction-from-MS}] via $F_N^{(\pm)}=(-1)^{N+1}NA_{N-1}$, and can be computed from the determinant of an $N\times N$ tridiagonal matrix \eqref{eq:Frob-tridiagonal-determinant}.
Thus, $F_N^{(\pm)}$ is a polynomial of degree $N$ in the angular eigenvalue, with coefficients that depend only on $M$, $a$, $m$, $s$, and $n$.
The smaller-exponent series can be continued through order $N$ without a logarithmic term only if $F_N^{(\pm)}$ vanishes, hence the name; a nonzero obstruction produces the simple pole of that solution in frequency, and if it vanishes, the pole is removable.
Paper~I considered the generic case, in which it is nonzero.

The obstruction can vanish at special frequencies.
For example, for $s=-2$ and $a=0$, $F_N^{(+)}=0$ at the algebraically special frequency in the upper half-plane, $M\omega=i(\ell-1)\ell(\ell+1)(\ell+2)/12$, which is the Matsubara frequency with $n=(\ell-1)\ell(\ell+1)(\ell+2)/3$, as we have checked for $\ell=2$, $3$, and $4$ ($n=8$, $40$, and $120$), whereas $F_N^{(-)}$ is nonzero at the lower algebraically special frequency $-n$.
At this upper point the Teukolsky--Starobinsky constant $|\mathcal C_2|^2$ of \eqref{eq:Starobinsky-constants} also vanishes.
The regular solution follows from the same recurrence, and Appendix~\ref{app:numerics} describes its numerical evaluation.

Inserting \eqref{eq:radial-solution-residues} into $G^{\rm out}=\mathcal P R^{\rm out}(r_>)R^{\rm in}(r_<)$ of \eqref{eq:Ginout-2}, in which $\mathcal P$ is regular at $\omega_n\ne\omega_s$, gives the Green-function residues \eqref{eq:bare-MM-residues} on the two sequences exactly,
\begin{align}
\mathcal R_n(r_\mathrm{o},r_\mathrm{s})
&=\frac{i\kappa_{\rm H}}{N}\mathcal P(\omega_n,r_\mathrm{s})\,d^{2s}e^{-2n\kappa_{\rm H}C_{\rm H}}F_N^{(+)}\notag\\
&\quad\times R^{\rm in}_n(r_\mathrm o)R^{\rm in}_n(r_\mathrm s)\qquad(n>s),
\label{eq:Frobenius-to-Green-residue-R+} \\
\mathcal R_n(r_\mathrm{o},r_\mathrm{s})
&=-\frac{i\kappa_{\rm H}}{N}\mathcal P(\omega_n,r_\mathrm{s})\,d^{-2s}e^{2n\kappa_{\rm H}C_{\rm H}}F_N^{(-)}\notag\\
&\quad\times R^{\rm out}_n(r_\mathrm o)R^{\rm out}_n(r_\mathrm s)\qquad(n<s).
\label{eq:Frobenius-to-Green-residue-R-}
\end{align}
Both residues contain a product of two copies of the regular solution because the radial residue maps the solution with the smaller exponent to the one with the larger exponent.

At the central frequency, the two regular horizon solutions $R^{\rm in}$ and $R^{\rm out}$ are proportional, as in \eqref{eq:central-frequency-regular-solution}; the independent local solution has a logarithmic term, and the obstruction is not defined for $N=0$.
Both are regular there, and the pole of $G^{\rm out}$ in \eqref{eq:Ginout-2} comes from $\mathcal P$; its residue is $\Delta^s(r_{\rm s})R^{\rm out}(r_{\rm o})R^{\rm in}(r_{\rm s})/[2i(r_+^2+a^2)]$, which does not depend on the ordering of the two radii.

With $\omega_n-\omega_s=\pm iN\kappa_{\rm H}$ in $\mathcal P$ for $n\gtrless s$ and $R^{\rm reg}_n=R^{\rm in}(\omega_s,r)$ at $n=s$, by \eqref{eq:regular-solution}, the three cases read
\begin{equation}
 \begin{split}
 \mathcal R_n
 ={}&-\frac{i\Delta^s(r_{\rm s})}{2(r_+^2+a^2)}
 R^{\rm reg}_n(r_{\rm o})R^{\rm reg}_n(r_{\rm s})\\
 &\times\begin{cases}
 d^{2s}e^{-2n\kappa_{\rm H}C_{\rm H}}F_N^{(+)}/N^2 & (n>s),\\
 d^{2s}e^{-2n\kappa_{\rm H}C_{\rm H}} & (n=s),\\
 d^{-2s}e^{2n\kappa_{\rm H}C_{\rm H}}F_N^{(-)}/N^2 & (n<s).
 \end{cases}
 \end{split}
 \label{eq:main-residue-factorization}
\end{equation}
Each residue on the upper and lower sequences is thus the obstruction $F_N^{(\pm)}$ multiplied by two copies of the regular solution, and at the central frequency no obstruction appears.
This expression holds at fixed exterior radii for every finite $N$, without a near-horizon or large-index approximation.
Note that it does not depend on the additive constant of the tortoise coordinate: under $r_*\mapsto r_*+c_*$, $C_{\rm H}$ changes by $c_*$ and $R^{\rm reg}_n$ is multiplied by $e^{\pm n\kappa_{\rm H}c_*}$, so that these factors cancel in \eqref{eq:main-residue-factorization}.
If the obstruction vanishes and no other singularity is present, the candidate pole is removable and this residue is zero.

Equation~\eqref{eq:main-residue-factorization} is equivalent to the MST expressions \eqref{eq:Gout-lower-MM-residue} and \eqref{eq:GinGout-MM-residue}, with the same normalization and angular continuation.
It replaces the infinity connection coefficients by the local obstruction and regular horizon solutions.
Thus, a residue can be computed by the finite recurrence for $F_N^{(\pm)}$ and evaluation of the regular solution at the two radii $r_{\rm o}$ and $r_{\rm s}$, without taking a small frequency offset from the pole.
No large-$j$ limit or logarithmic-solution construction is required for this calculation.

The residue formulae \eqref{eq:Gin-upper-MM-residue}, \eqref{eq:Gout-lower-MM-residue}, and \eqref{eq:main-residue-factorization} apply to isolated simple poles, or their removable limits, under the generic conditions of Sec.~\ref{sec:matsubara-poles}.
Equation~\eqref{eq:main-residue-factorization} for $G^{\rm out}$ follows from \eqref{eq:radial-solution-residues} and the regularity of $\mathcal P$ alone; the assumption that the full kernel is holomorphic at the candidate frequency is needed only to obtain the residue of $G^{\rm in}$ as $-\mathcal R_n$ by \eqref{eq:sector-opposite-residues}.
Sufficient conditions, the cut prescription, and the zero-frequency exception are given in Sec.~\ref{sec:exact-cancellation}.

\subsection{Exact cancellation}
\label{sec:exact-cancellation}

At the Matsubara frequency $\omega_n$ in \eqref{eq:MM-lattice}, at least one of $G^\mathrm{in}$ and $G^\mathrm{out}$ has an isolated simple pole under the generic conditions of Sec.~\ref{sec:matsubara-poles}.
These are the frequencies of the upper and lower sequences, $n\ne s$, and the central frequency $\omega_s$ of \eqref{eq:Wronskian-pole}; the cancellation below applies where the full Green's function is holomorphic.
When $m\Omega_{\rm H}=0$, a nonzero Matsubara frequency on the negative imaginary axis lies on the conventional outgoing radial cut.
One must then specify a lateral continuation, or move the cut locally away from that point, before using a Laurent residue.
The holomorphy assumption below applies to that local continuation; it does not remove the cut discontinuity from the inverse transform.
The origin is a branch point and requires the separate low-frequency treatment of Sec.~\ref{sec:zero-frequency}.

We assume that the full kernel $G(\omega;r_{\rm o},r_{\rm s})$, rather than either horizon component separately, is holomorphic at $\omega_n$ for fixed exterior radii. This assumption can be checked through \eqref{eq:Green} and \eqref{eq:boundary-Wronskians-in-up}, by examining the quotient $R^{\rm in}/B^{\rm inc}$ together with the remaining factors.
Suppose that $\omega_n\ne0$, the angular eigenvalue and $R^{\rm up}$ are analytic on the chosen local continuation, and no other radial singularity is present.
At a Matsubara frequency of the upper sequence or at the central frequency, $R^{\rm in}$ is regular, so a finite nonzero $B^{\rm inc}$ suffices for the full kernel to be holomorphic.
At a genuine lower-sequence resonance, where the obstruction $F_N^{(-)}$ is nonzero, both $R^{\rm in}$ and $B^{\rm inc}$ have at most simple poles, and a nonzero residue of $B^{\rm inc}$ suffices: multiplication of their ratio by $\omega-\omega_n$ in numerator and denominator exhibits a holomorphic quotient.
For this lower-sequence condition, taking the residue of \eqref{eq:boundary-Wronskians-in-up} and using \eqref{eq:radial-solution-residues}, with $W[R^{\rm out},R^{\rm up}]=2i\omega\sfconj B^{\rm ref}$ from \eqref{eq:Routdecomp}, gives
\begin{align}
 \res_{\omega=\omega_n} B^{\rm inc}
 =-\frac{i\kappa_{\rm H}}{N}d^{-2s}e^{2n\kappa_{\rm H}C_{\rm H}}F_N^{(-)}\,\sfconj B^{\rm ref}(\omega_n)
 \label{eq:lower-Binc-residue-condition}
\end{align}
for $n<s$.
On the lower sequence, if $F_N^{(-)}=0$, the horizon pole of $R^{\rm in}$ is removable and, under the same nonzero-frequency and analyticity assumptions, \eqref{eq:boundary-Wronskians-in-up} also makes $B^{\rm inc}$ regular.
Then $B^{\rm inc}\ne0$ suffices for the full kernel to be holomorphic, without division by $F_N^{(-)}$.
In this removable case, $R^{\rm in}$, $R^{\rm out}$, and $\mathcal P$ are regular, so \eqref{eq:Ginout-2} makes $G^{\rm out}$ regular, and the holomorphy of the full kernel then makes $G^{\rm in}=G-G^{\rm out}$ in \eqref{eq:Ginout} regular as well; thus both sectoral residues vanish.

Under the preceding analyticity assumptions, sufficient conditions for full-kernel regularity are therefore
\begin{equation}
\begin{cases}
 B^{\rm inc}(\omega_n)\ne0,
 &n\ge s,\\
 \sfconj B^{\rm ref}(\omega_n)\ne0,
 &n<s,\ F_N^{(-)}\ne0,\\
 B^{\rm inc}(\omega_n)\ne0,
 &n<s,\ F_N^{(-)}=0.
\end{cases}
\label{eq:full-kernel-sufficient-conditions}
\end{equation}

These are sufficient conditions, not a classification of simultaneous zeros or other exceptional points.
In particular, a zero of $B^{\rm inc}$ at a Matsubara frequency of the upper sequence or at the central frequency, or a zero of $\sfconj B^{\rm ref}$ at a Matsubara frequency of the lower sequence with $F_N^{(-)}\ne0$, falls outside these conditions.
Such coincidences, including those involving a QNM, must be checked in the full kernel rather than inferred from the explicit Matsubara or horizon-Wronskian factors alone.
The algebraically special frequencies~\cite{Couch:1973zc,Wald:1973wwa,Chandrasekhar:1984mgh} provide an example of a zero of $\sfconj B^{\rm ref}$ at a Matsubara frequency of the lower sequence: there a QNM zero of $B^{\rm inc}$ meets such a frequency in the Schwarzschild limit and removes the Matsubara pole of $B^{\rm inc}$, the coincidence behind the pole skipping of Kerr QNMs near these frequencies~\cite{Kubota:2026hdv}.
As another example, for a point particle plunging into a Kerr black hole, the Matsubara zeros of $1/B^{\rm inc}$ cancel the source-induced horizon-mode poles when the ingoing solution is approximated by its leading near-horizon form~\cite{Kubota:2026qjh} (see also Ref.~\cite{Weller:2026wjh}).
This cancellation persists at all orders of the near-horizon expansion~\cite{Nakamoto:2026rah,DellaRocca:2026tvd}, although the higher-order coefficients of the ingoing solution carry the Matsubara poles of Paper~I.

If a component is regular at $\omega_n$, its residue there is zero.
At fixed radii, the exact connection identity \eqref{eq:Rupdecomp}, inserted into the Green's function \eqref{eq:Green}, gives the decomposition \eqref{eq:Ginout}.
At a sectoral pole at a Matsubara frequency $\omega_n$ where the full kernel is holomorphic, taking the residue of \eqref{eq:Ginout} gives $\res_{\omega=\omega_n}G^{\rm in}+\res_{\omega=\omega_n}G^{\rm out}=\res_{\omega=\omega_n}G=0$.
Thus, the exact analytic identities \eqref{eq:Rupdecomp} and \eqref{eq:Ginout}, together with the full-kernel regularity specified above, imply
\begin{align}
\res_{\omega=\omega_n}G^{\rm in}=-\res_{\omega=\omega_n}G^{\rm out}.
\label{eq:sector-opposite-residues}
\end{align}

A subtlety is that the residues of $G^{\rm in}$ in \eqref{eq:Ginout-2} arise differently in the three cases of \eqref{eq:main-residue-factorization}, although in each case they equal $-\mathcal R_n$.
The Wronskian identities \eqref{eq:Cup-Binc-relation} and \eqref{eq:Cref-Bref-relation}, together with \eqref{eq:Rupdecomp}, give
\begin{align}
 \frac{\sfconj B^{\rm ref}}{B^{\rm inc}}
 =-\frac{C^{\rm ref}}{C^{\rm up}},\qquad 
 \frac{R^{\rm up}}{C^{\rm up}}
 =R^{\rm out}-\frac{\sfconj B^{\rm ref}}{B^{\rm inc}}R^{\rm in}.
 \label{eq:ratio-residue-connection}
\end{align}
On the upper sequence, $\mathcal P$ and $R^{\rm in}$ are regular, and the pole comes from the ratio $\sfconj B^{\rm ref}/B^{\rm inc}$; since $R^{\rm up}/C^{\rm up}$ is also regular there, away from coincident singularities or zeros of $C^{\rm up}$, taking the residue of \eqref{eq:ratio-residue-connection} and using \eqref{eq:radial-solution-residues} gives
\begin{align}
 \res_{\omega=\omega_n}
 \frac{\sfconj B^{\rm ref}}{B^{\rm inc}}
 =\frac{i\kappa_{\rm H}}{N}d^{2s}e^{-2n\kappa_{\rm H}C_\mathrm{H}}F_N^{(+)}
 \qquad(n>s).
 \label{eq:B-ratio-upper-residue}
\end{align}
Since $\mathcal P$ and $R^{\rm in}$ are regular there, \eqref{eq:Ginout-2} and \eqref{eq:Frobenius-to-Green-residue-R+} then give $\res_{\omega=\omega_n}G^{\rm in}=-\mathcal R_n$ on the upper sequence.
At the central frequency, the pole comes from $\mathcal P$ and the ratio is regular.
Since $C^{\rm up}$ has a pole there while $R^{\rm up}$ is regular, \eqref{eq:ratio-residue-connection} gives
\begin{equation}
 \frac{\sfconj B^{\rm ref}(\omega_s)}{B^{\rm inc}(\omega_s)}\,R^{\rm in}(\omega_s,r)=R^{\rm out}(\omega_s,r),
 \label{eq:central-ratio}
\end{equation}
so that the residue of $G^{\rm in}$ is $-\Delta^s(r_{\rm s})R^{\rm out}(r_>)R^{\rm in}(r_<)/[2i(r_+^2+a^2)]=-\mathcal R_n$ at $n=s$.
On the lower sequence, under the condition \eqref{eq:lower-Binc-residue-condition} with $F_N^{(-)}\ne0$, the ratio instead has a zero: with $\delta\omega=\omega-\omega_n$,
\begin{align}
 \frac{\sfconj B^{\rm ref}}{B^{\rm inc}}
 =\delta\omega\,\frac{iN}{\kappa_{\rm H}F_N^{(-)}}d^{2s}e^{-2n\kappa_{\rm H}C_\mathrm{H}}
 +\order{\delta\omega^2}
 \qquad(n<s),
 \label{eq:B-ratio-lower-zero}
\end{align}
since in \eqref{eq:ratio-residue-connection} $C^{\rm up}$ has a simple pole whereas $R^{\rm up}$ is regular, so that the two terms on the right must cancel at order $\delta\omega^0$.
Since $\mathcal P$ is regular there, this zero reduces the double pole of $R^{\rm in}(r_>)R^{\rm in}(r_<)$ to a simple pole, whose residue is $-\mathcal R_n$.

The cancellation \eqref{eq:sector-opposite-residues} also constrains an inverse-transform interpretation.
Multiplication by the same factor $e^{-i\omega t}\mathcal S(\omega,r_{\rm s})$, with a source profile $\mathcal S$ holomorphic at the pole, preserves the opposite-residue relation.
Under a common admissible contour deformation across finitely many such poles, their contributions therefore cancel between the two sectors.
If an infinite-frequency limit is needed, both sectoral integrals must first use the same contour and frequency cutoff and be added before taking that limit.
A pole on the chosen path requires the same displacement or indentation for both sectors.
In particular, the upper Matsubara sequence is unbounded in the upper half-plane, so the individual sectors cannot be assigned separate retarded contours above all their poles.

These statements concern poles where the full kernel is regular.
At an isolated coincident pole where all three kernels are meromorphic, the general identity is instead $\res G^{\rm in}+\res G^{\rm out}=\res G$; it does not imply a vanishing sum.
At a branch point, an ordinary Laurent residue is not applicable.
They do not cancel a QNM pole of the full Green's function: for generic parameters, $G^{\rm out}$ is regular there and $G^{\rm in}$ carries the QNM residue, as described in Sec.~\ref{sec:pole}.
Likewise, sectoral poles in the upper half-plane do not imply an instability of the full response.
The finite-frequency identities do not establish an infinite Matsubara-sum representation of that response; its construction also requires convergence of the sum and control of angular reconstruction, cuts, and closing arcs, which is left for a separate investigation.

\section{Matsubara excitation factors}
\label{sec:mm-excitation}

Based on the exact Matsubara residues \eqref{eq:main-residue-factorization}, we now define the Matsubara excitation factors in the same normalization as the QNM excitation factors, and study their properties. 
As for $\omega_n$ in \eqref{eq:MM-lattice}, we label the Matsubara excitation factors by $n$, which orders the lattice points as the overtone index orders the QNMs; to avoid confusion, we write the QNM frequencies and mode functions with the full labels $\ell mn$.
Tabulated numerical datasets of the QNM and Matsubara excitation factors, computed with our Julia package \texttt{KerrSpectrum.jl}~\cite{KerrSpectrum}, are publicly available~\cite{motohashi_2024_12696857,motohashi_2026_24385291}.

\subsection{QNM excitation factors}
\label{ssec:qnm-excitation-factors}

Before considering the Matsubara excitation factors, let us revisit the definition of the QNM excitation factors, their properties, and their relation to the Green's function.
At a simple QNM frequency $\omega_{\ell mn}$, where $B^{\rm inc}(\omega_{\ell mn})=0$, its excitation factor is~\cite{Leaver:1986gd,Berti:2006wq}
\begin{align}
 B_{\ell mn}
 &=\left.\frac{B^{\rm ref}}{2\omega}
       \left(\frac{\dd B^{\rm inc}}{\dd\omega}\right)^{-1}\right|_{\omega_{\ell mn}}
 \notag\\
 &=\frac{1}{2\omega_{\ell mn}}\res_{\omega_{\ell mn}}
       \frac{B^{\rm ref}}{B^{\rm inc}}.
 \label{eq:qnm-excitation-factor}
\end{align}
The frequency derivative follows the chosen angular eigenvalue as a function of frequency, rather than holding $A$ fixed.

An alternative formula is~\cite{Motohashi:2024fwt}
\begin{align}
 B_{\ell mn}
 = \left.\frac{i(B^{\rm ref})^2}{2\omega\,\mathcal A_{\ell mn}^2}\right|_{\omega_{\ell mn}},
 \label{eq:qnm-excitation-factor-biorthogonal}
\end{align}
with the ``norm squared''
\begin{align}
\label{eq:qnm-norm-squared} &\mathcal A_{\ell mn}^{2} \coloneqq
\int_\mathcal{C} \dd{r_*} \frac{\partial U_{\ell mn}}{\partial\omega_{\ell mn}^2}\psi_{\ell mn}^2 \\
&\left.- \frac{\partial}{\partial \omega_{\ell mn'}^2}\left[ \psi'_{\ell mn}\psi_{\ell mn'} - \psi_{\ell mn}\psi'_{\ell mn'} \right]_{\partial\mathcal{C}} \right|_{\omega_{\ell mn'}=\omega_{\ell mn}}, \notag
\end{align}
based on the biorthogonal product for the Schr\"odinger form $\dd^2\psi/\dd r_*^2 + U\psi=0$ of the Teukolsky equation, where 
$\psi=\Delta^{s/2}(r^2+a^2)^{1/2}R^{\rm in}$, $r_*$ is the tortoise coordinate \eqref{eq:tortoise}, and
\begin{align}
 U={}&\frac{[K-is(r-M)]^2}{(r^2+a^2)^2}
 +\frac{\Delta}{(r^2+a^2)^2}\biggl[4is\omega r-s-\lambdabar\notag\\
 &+\frac{(2r^2-a^2)\Delta}{(r^2+a^2)^2}-\frac{2r(r-M)}{r^2+a^2}\biggr].
 \label{eq:schrodinger-potential}
\end{align}
Here, $U_{\ell mn}=U|_{\omega=\omega_{\ell mn}}$, $\psi_{\ell mn}$ is the QNM wave function, and the prime denotes the derivative with respect to $r_*$, and $\mathcal C$ is an integration contour in the complex $r_*$ plane with end points $\partial\mathcal C$.
The frequency derivative of $U$ includes that of the angular eigenvalue in $\lambdabar$.

In the surface term of \eqref{eq:qnm-norm-squared}, $\psi_{\ell mn'}$ at $\omega_{\ell mn'}$ is the solution that satisfies, at each end point of $\mathcal C$, the boundary condition imposed there: the ingoing condition at the end point on the horizon side and the outgoing condition at the end point on the side of infinity, so that the derivative is taken with these conditions held fixed.
If the same solution were used at both end points, the surface term would cancel the integral identically.

This formula was used in Ref.~\cite{Motohashi:2024fwt} to evaluate the excitation factors independently of \eqref{eq:qnm-excitation-factor}, with an appropriate choice of the complex contour $\mathcal{C}$, which allows the surface term to be dropped.
However, it still requires the frequency derivative of the effective potential $U$ in general.

Since $R^{\rm in}=B^{\rm ref}R^{\rm up}$ at a QNM frequency by \eqref{eq:Rindecomp}, the residue of \eqref{eq:Green} is
\begin{equation}
 \res_{\omega_{\ell mn}}G
 =-i\Delta^s(r_{\rm s})B_{\ell mn}
       \Phi_{\ell mn}(r_{\rm o})\Phi_{\ell mn}(r_{\rm s}),
 \label{eq:qnm-residue-factorization}
\end{equation}
where the mode function $\Phi_{\ell mn}=R^{\rm in}(\omega_{\ell mn},r)/B^{\rm ref}(\omega_{\ell mn})=R^{\rm up}(\omega_{\ell mn},r)$ has unit outgoing amplitude at infinity.
This identity fixes the factor of $i$, the source weight, and the radial normalization that we preserve for Matsubara modes.
It uses the same Teukolsky amplitudes as Ref.~\cite{Kubota:2025hjk}, without a Sasaki--Nakamura transformation or a conversion to strain.

\subsection{Matsubara excitation factors in the QNM normalization}
\label{ssec:matsubara-excitation-factors}

Let us define the Matsubara excitation factors.
A Matsubara frequency $\omega_n$ of \eqref{eq:MM-lattice} is generally not a zero of $B^{\rm inc}$, so substituting it into the derivative formula in \eqref{eq:qnm-excitation-factor} would not define its excitation factor.
The alternative formula \eqref{eq:qnm-excitation-factor-biorthogonal} does not apply either, since a Matsubara mode does not satisfy the QNM boundary conditions.
Moreover, $\omega_n$ is not a pole of the full kernel, so that \eqref{eq:qnm-residue-factorization} cannot be applied directly.

However, the Matsubara frequencies are poles of the horizon components of the Green's function, as shown in Sec.~\ref{sec:pole}.
It is then natural to define the Matsubara excitation factors from these components instead of the full kernel.
Indeed, the exact residues in \eqref{eq:main-residue-factorization} separate a source-independent coefficient from two radial functions.
Thus, we first define a horizon-normalized Matsubara excitation factor $\bar{\mathcal B}_n$ at every Matsubara frequency $\omega_n$ by the residue of the horizon ``out'' component, 
\begin{equation}
 \res_{\omega=\omega_n}G^{\rm out}(r_{\rm o},r_{\rm s})
 =-i\Delta^s(r_{\rm s})\bar{\mathcal B}_n
     R^{\rm reg}_n(r_{\rm o})R^{\rm reg}_n(r_{\rm s}),
 \label{eq:mm-excitation-definition-unnormalized}
\end{equation}
where $R^{\rm reg}_n$ is the solution \eqref{eq:regular-solution} that is regular in frequency at $\omega_n$.
Defining the excitation factors with $G^{\rm in}$ instead would only reverse their sign, by \eqref{eq:sector-opposite-residues}.

In the definition of $\bar{\mathcal B}_n$ in \eqref{eq:mm-excitation-definition-unnormalized}, $R^{\rm reg}_n$ is normalized at the horizon, where $R^{\rm in}\to\Delta^{-s}e^{-ikr_*}$ and $R^{\rm out}\to e^{ikr_*}$.
The QNM excitation factor $B_{\ell mn}$ in \eqref{eq:qnm-residue-factorization} refers instead to a mode function with unit outgoing amplitude at infinity.
To define the corresponding quantity at the Matsubara frequencies, we normalize $R^{\rm reg}_n$ in the same way at each $\omega_n$.
Equations~\eqref{eq:Rinasymp} and \eqref{eq:Routasymp} identify the amplitudes explicitly:
\begin{align}
 D_n&\coloneqq B^{\rm ref}(\omega_n),&
 \Phi_n(r)&\coloneqq\frac{R^{\rm in}(\omega_n,r)}{D_n}\qquad(n\ge s),\notag\\
 D_n&\coloneqq\sfconj B^{\rm inc}(\omega_n),&
 \Phi_n(r)&\coloneqq\frac{R^{\rm out}(\omega_n,r)}{D_n}\qquad(n<s).
 \label{eq:unit-outgoing-modes}
\end{align}
That is, $\Phi_n=R^{\rm reg}_n/D_n$.
Here, $D_n$ must be finite and nonzero; the spin-flip conjugation is the one already defined for the amplitudes in Sec.~\ref{sec:Teu}.
Where $\omega_n$ lies on the positive imaginary axis, i.e., for $n>0$ with $m=0$ or $a=0$, the amplitude $D_n=B^{\rm ref}(\omega_n)$ is discontinuous across the axis, as explained in Sec.~\ref{sec:excitation-spin}; we then take the limit from $\Re\omega>0$, and the other side gives the complex conjugate (Appendix~\ref{app:symmetry-m}).
The residue of $G^{\rm out}$ and $\bar{\mathcal B}_n$ are single-valued there.
Unlike a QNM, $\Phi_n$ generally also contains an incoming wave at infinity.
Unit outgoing amplitude is a normalization of that component, not an additional QNM boundary condition.

Using $\Phi_n$, we define the infinity-normalized Matsubara excitation factor $\mathcal B_n$ as
\begin{equation}
 \res_{\omega=\omega_n}G^{\rm out}(r_{\rm o},r_{\rm s})
 =-i\Delta^s(r_{\rm s})\mathcal B_n
     \Phi_n(r_{\rm o})\Phi_n(r_{\rm s}).
 \label{eq:mm-excitation-definition}
\end{equation}
This is the QNM relation \eqref{eq:qnm-residue-factorization}, with the full kernel $G$ replaced by its component $G^{\rm out}$, the QNM frequency $\omega_{\ell mn}$ by the Matsubara frequency $\omega_n$, and the QNM mode function $\Phi_{\ell mn}$ by the regular mode $\Phi_n$; the factor $-i$, the source weight $\Delta^s(r_{\rm s})$, and the unit-outgoing normalization are the same.
Comparison with \eqref{eq:mm-excitation-definition-unnormalized} gives 
\begin{equation}
\mathcal B_n=D_n^2\bar{\mathcal B}_n.
\label{eq:mm-excitation-relation}
\end{equation}

The two excitation factors describe the same residue with different normalizations of the mode function.
The horizon-normalized excitation factor $\bar{\mathcal B}_n$ involves only quantities at the horizon and follows from a finite recurrence, as shown in \eqref{eq:mm-excitation-exact} below, but it is not in the convention of the QNM excitation factors.
The excitation factor $\mathcal B_n$ is in that convention, so that it can be compared with $B_{\ell mn}$, and it refers to the wave at infinity; in turn, it contains the amplitude $D_n$, which depends on the connection between the horizon and infinity.

For $n\ge s$ the excitation factor follows directly from \eqref{eq:Ginout} as
\begin{align}
 \mathcal B_n
 &=-\frac{D_n^2}{2\omega_n}
       \res_{\omega_n}\frac{C^{\rm ref}}{B^{\rm inc}},
 \label{eq:mm-excitation-upper-ratio}
\end{align}
when $\omega_n\ne0$ and the first line of \eqref{eq:full-kernel-sufficient-conditions} holds.
This is the counterpart of the QNM formula \eqref{eq:qnm-excitation-factor}: the zero of $B^{\rm inc}$ at a QNM frequency is replaced by the zero of $B^{\rm inc}/C^{\rm ref}$ at $\omega_n$, which arises because $C^{\rm ref}$ has a simple pole there while $B^{\rm inc}(\omega_n)\ne0$, and the derivative again follows the angular eigenvalue as a function of frequency.
The lower residue instead originates in the pole of $R^{\rm in}$, so that $\mathcal B_n$ with $n<s$ is not given by the same connection-ratio residue; its expression is \eqref{eq:mm-excitation-exact} below.

Note that the excitation factors are dimensionful. 
QNM excitation factors $B_{\ell mn}$ have dimension $M^{2s}$~\cite{Lo:2025njp}, and the same applies to the Matsubara excitation factors $\mathcal B_n$.
For the Matsubara modes we use the dimensionless combination
\begin{equation}
 (2M)^{-2s}\mathcal B_n,
 \label{eq:mm-excitation-dimensionless}
\end{equation}
which is the numerical value of $\mathcal B_n$ in units $2M=1$, the convention of Ref.~\cite{Kubota:2025hjk} for $B_{\ell mn}$.
The tortoise coordinate \eqref{eq:tortoise} scales with $M$ at fixed $a/M$ and $r/M$, so that it introduces no further scale.

Comparing \eqref{eq:main-residue-factorization} with \eqref{eq:mm-excitation-definition-unnormalized} gives $\bar{\mathcal B}_n$, and $\mathcal B_n$ follows from \eqref{eq:mm-excitation-relation}.
Together with the central frequency treated below, the result is
\begin{equation}
 \mathcal B_n=\frac{1}{2(r_+^2+a^2)}
 \begin{cases}
 d^{2s}e^{-2n\kappa_{\rm H}C_{\rm H}}D_n^2F_N^{(+)}/N^2 & (n>s),\\
 d^{2s}e^{-2n\kappa_{\rm H}C_{\rm H}}D_n^2 & (n=s),\\
 d^{-2s}e^{2n\kappa_{\rm H}C_{\rm H}}D_n^2F_N^{(-)}/N^2 & (n<s),
 \end{cases}
 \label{eq:mm-excitation-exact}
\end{equation}
where we recall $N=|n-s|$ in \eqref{eq:N-of-n}, and $F_N^{(\pm)}$ is the obstruction \eqref{eq:main-obstruction} at $\omega_n$.
The horizon-normalized excitation factors $\bar{\mathcal B}_n=\mathcal B_n/D_n^2$ of \eqref{eq:mm-excitation-definition-unnormalized} are given by \eqref{eq:mm-excitation-exact} without the factors $D_n^2$; they involve only quantities defined at the horizon.

While the QNM excitation factors require a frequency derivative, no frequency derivative is required here: $F_N^{(\pm)}$ follows from the finite recurrence \eqref{eq:main-Frobenius-recurrence}, evaluated at the numerical angular eigenvalue.
The remaining $D_n$ are the infinity amplitudes of the regular radial solution, which can be obtained from the MST connection formulae~\cite{Mano:1996vt,Mano:1996mf,Sasaki:2003xr} collected in Appendix~\ref{app:mst}.
If $D_n=0$, the unit-outgoing convention is unavailable at that point, although the original Frobenius residue formula remains usable.

The central frequency $\omega_s$ of \eqref{eq:Wronskian-pole} is a simple pole of both $C^{\rm up}$ and $C^{\rm ref}$.
There the two horizon exponents coincide and $R^{\rm in}=d^{-2s}e^{2s\kappa_{\rm H}C_{\rm H}}R^{\rm out}$, as shown in Sec.~\ref{sec:exact-residue-factorization}, so that $\Phi_n$ at $n=s$ is also $R^{\rm out}$ normalized to unit outgoing amplitude.
The middle line of \eqref{eq:main-residue-factorization} then gives the middle line of \eqref{eq:mm-excitation-exact}, which involves no Frobenius obstruction, since the horizon series of $R^{\rm in}$ has no resonance at $\omega_s$.

The values of the excitation factors depend on the additive constant of the tortoise coordinate, which enters \eqref{eq:mm-excitation-exact} through $C_{\rm H}$ and through the amplitudes $D_n$ of the unit-outgoing normalization.
This constant must therefore be specified when excitation factors are compared or their growth with $|n|$ is discussed.
Under $r_*\mapsto r_*+c_*$, the unit-outgoing mode changes as $\Phi_n\mapsto e^{i\omega_nc_*}\Phi_n$, so
\begin{equation}
 \mathcal B_n\mapsto e^{-2i\omega_nc_*}\mathcal B_n,
 \label{eq:excitation-tortoise-shift}
\end{equation}
exactly as for the QNM excitation factors.
The product $\mathcal B_n\Phi_n(r_{\rm o})\Phi_n(r_{\rm s})$ in \eqref{eq:mm-excitation-definition} is invariant.
We fix the tortoise constant by the convention \eqref{eq:tortoise}.

\begin{figure*}[t]
 \centering
 \includegraphics[width=.96\textwidth]{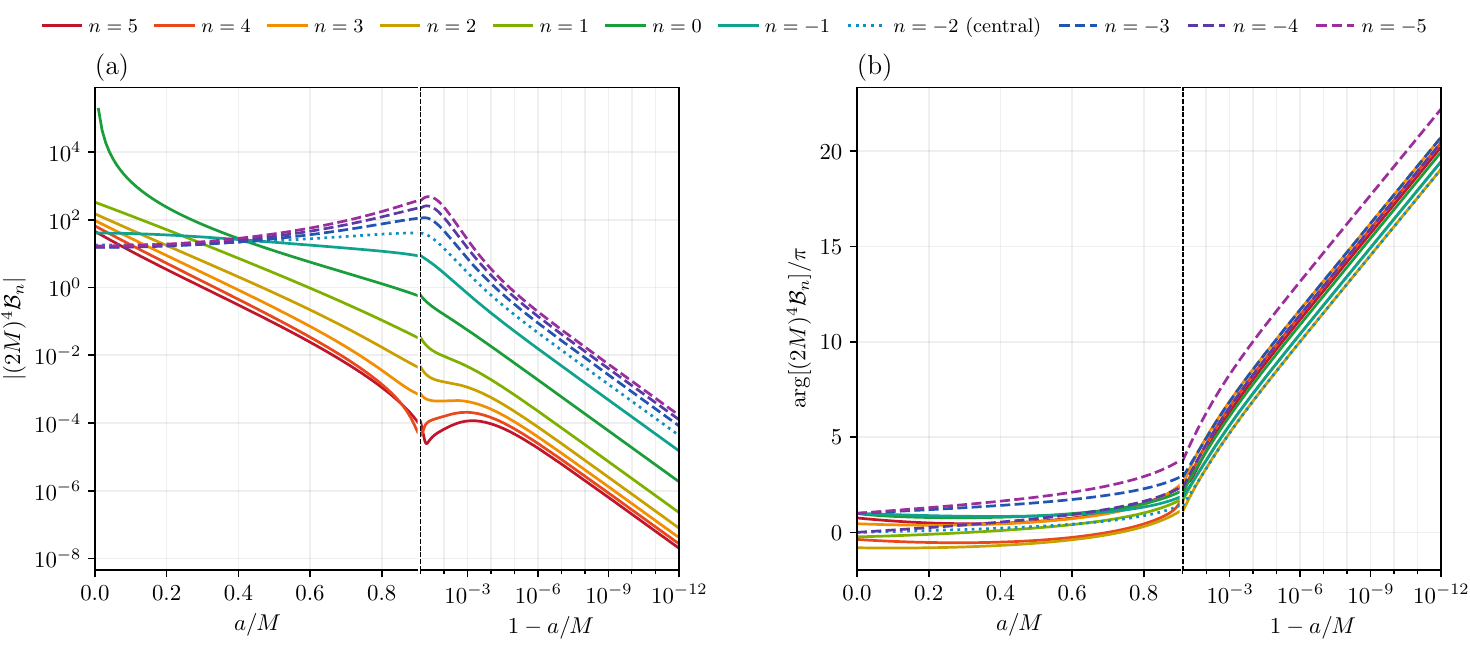}
 \caption{(a) Moduli and (b) phases of the Matsubara excitation factors \eqref{eq:mm-excitation-exact} for $s=-2$, $\ell=m=2$, and $-5\le n\le5$, as functions of the spin, with the tortoise coordinate \eqref{eq:tortoise}.
 Line styles and colors label $n$ as in Fig.~\ref{fig:mm-frequencies}.
 Here and in Fig.~\ref{fig:mm-excitation-plane}, straight segments join the values computed at 268 spins in $0\le a/M\le1-10^{-12}$ in the dataset \cite{motohashi_2026_24385291}.
 For each panel, the left part shows the range $0\le a/M\le0.9$ against $a/M$ and the right part the range $10^{-12}\le1-a/M\le0.1$ against $1-a/M$ on a logarithmic scale, decreasing to the right, with a common vertical axis.
 The phases are continued continuously in $a/M$ from their principal values at the smallest spin shown.
 Beyond $a/M=1-10^{-6}$, where one spin per decade is computed, the multiple of $2\pi$ is the one closest to the linear extrapolation in $\ln(1-a/M)$ from the two preceding spins; the phases chosen in this way deviate from that extrapolation by at most $0.03$\,rad, far below $\pi$.
 The excitation factor with $n=0$ is shown for $a/M\ge0.01$; it diverges as $(M/a)^2$ for $a\to0$ (see Appendix~\ref{app:excitation-symmetries}).}
 \label{fig:mm-excitation-spin}
\end{figure*}

\subsection{Spin dependence of the Matsubara excitation factors}
\label{sec:excitation-spin}

We now evaluate the Matsubara excitation factors \eqref{eq:mm-excitation-exact} for $s=-2$ and $\ell=m=2$ at the eleven lattice points $-5\le n\le5$, as functions of the spin in $0\le a/M\le 1-10^{-12}$.
For $s=-2$, the upper sequence consists of the points $n\ge-1$: $\omega_{-1}$ lies in the lower half-plane and $\omega_0=m\Omega_{\rm H}$ is real.
The central frequency is $n=-2$, and the lower sequence consists of $n\le-3$.
All results below refer to the dimensionless combination \eqref{eq:mm-excitation-dimensionless}, that is, to $(2M)^4\mathcal B_n$, with the tortoise coordinate \eqref{eq:tortoise}.

The amplitudes $D_n$ follow from the MST connection formulae~\cite{Mano:1996vt,Mano:1996mf,Sasaki:2003xr} and the obstruction $F_N^{(\pm)}$ from the recurrence \eqref{eq:main-Frobenius-recurrence}.
Every value was computed with two settings, which agree to 55 digits or better, and a direct integration of the radial equation reproduces a subset of the values to all 50 digits; Appendix~\ref{app:excitation-numerics} describes the computation and these checks.

Tables of $2M\omega_n$, $A$, $\nu$, and $(2M)^{-2s}\mathcal B_n$ for $s=0$, $-1$, and $-2$, $|s|\le\ell\le5$, $0\le m\le\ell$, and $-5\le n\le5$ on the 268 spins of Fig.~\ref{fig:mm-excitation-spin} are available as a public dataset~\cite{motohashi_2026_24385291}.
The Matsubara excitation factors for $m<0$ and for $s>0$ follow from those computed here by complex conjugation and by the Teukolsky--Starobinsky identities~\cite{Teukolsky:1974yv,Starobinsky:1974,Chandrasekhar:1985kt}, respectively (see Appendix~\ref{app:excitation-symmetries} for more details),
\begin{align}
 {}_s\mathcal B_{\ell,-m,n}&=\left({}_s\mathcal B_{\ell mn}\right)^*,
 \label{eq:mm-excitation-conj}\\
 {}_{|s|}\mathcal B_n&=\frac{|\mathcal C_{|s|}|^2}{(2\omega_n)^{4|s|}}\,{}_{-|s|}\mathcal B_n,
 \label{eq:mm-excitation-TS}
\end{align}
where the labels of $\mathcal B_n$ are written explicitly in the first relation, and $|\mathcal C_{|s|}|^2$ is the squared modulus of the Starobinsky constant, Eq.~\eqref{eq:Starobinsky-constants}, evaluated at $\omega_n$.
The first relation maps the Matsubara frequencies of $m$ to those of $-m$ with the same $n$; the second relates the spin weights $\pm|s|$ at the same frequency, at which the same $n$ can belong to different sequences.
Both hold in the same form for the QNM excitation factors \eqref{eq:qnm-excitation-factor}.

The excitation factor at the real frequency $\omega_0=m\Omega_{\rm H}$ with $m\ne0$ scales as $(M/a)^{2(\ell+s+1)}$ in the Schwarzschild limit, and thus diverges for every mode, since $\ell\ge|s|$.
The points with $\omega_n=0$, that is, $n=0$ at $a=0$ and $n=0$ with $m=0$ at every spin, are not included in the dataset.
This divergence is that of the amplitude $D_0=B^{\rm ref}(\omega_0)$ of the normalization at infinity for $\omega_0\to0$; the horizon-normalized excitation factor $\bar{\mathcal B}_0$ and the residue of $G^{\rm out}$ have finite limits.
Appendix~\ref{app:excitation-symmetries} derives these relations and discusses this limit.

\begin{figure*}[t]
 \centering
 \includegraphics[width=.75\textwidth]{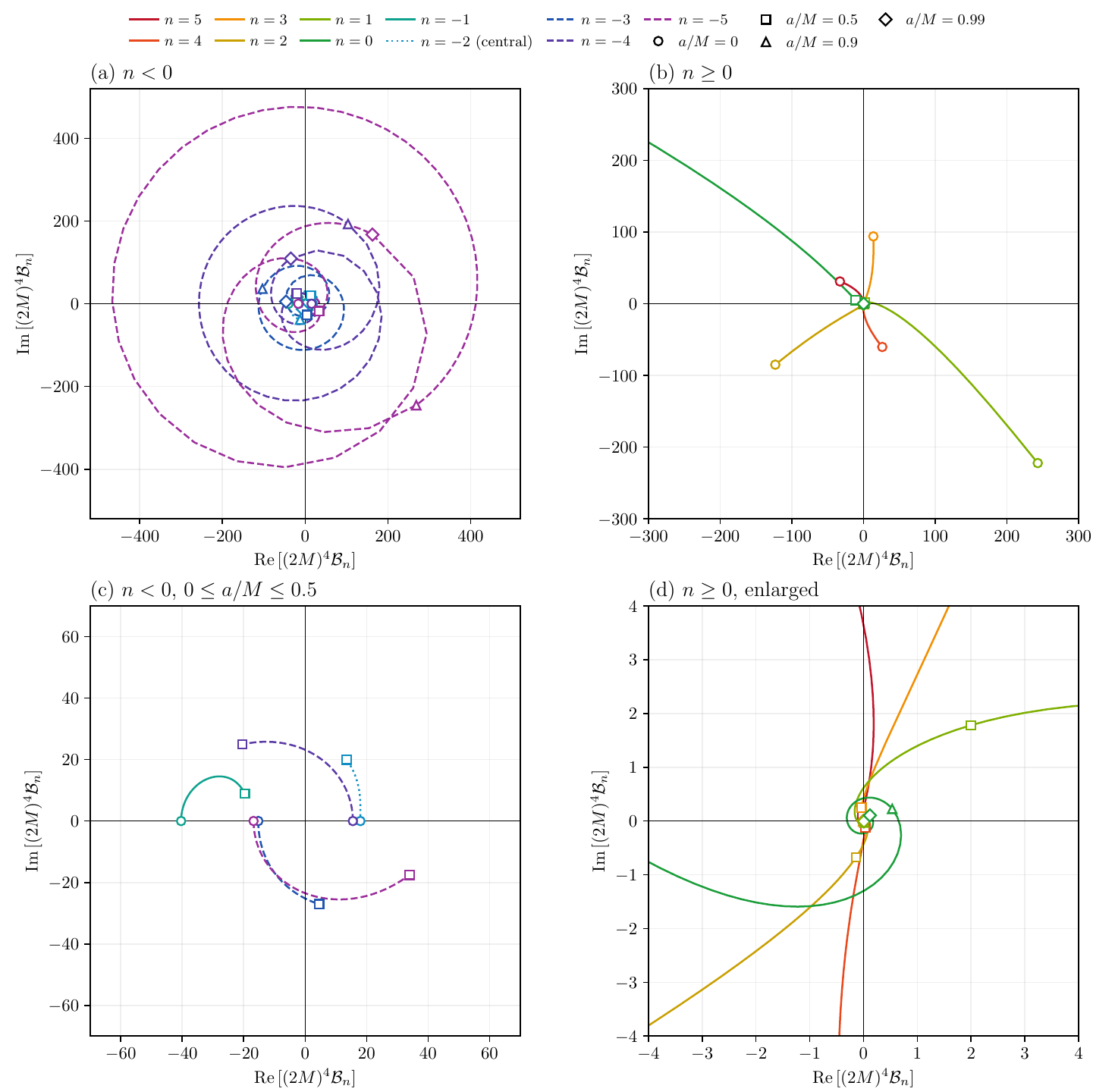}
 \caption{Trajectories of the Matsubara excitation factors of Fig.~\ref{fig:mm-excitation-spin} in the complex plane, for $0\le a/M\le1-10^{-12}$.
 (a) Excitation factors with $n<0$; (b) excitation factors with $n\ge0$; (c) enlargement of (a) for $0\le a/M\le0.5$, where the excitation factors start from real values at $a=0$; (d) enlargement of (b) near the origin, where the trajectories approach logarithmic spirals.
 Line styles, colors, and symbols as in Figs.~\ref{fig:mm-frequencies}--\ref{fig:mm-excitation-spin}.
 Toward extremality all trajectories spiral counterclockwise into the origin; those with $n\le s$ first move outward and turn inward near $a/M\simeq0.9$.
 }
 \label{fig:mm-excitation-plane}
\end{figure*}

Figure~\ref{fig:mm-excitation-spin} shows the moduli and phases and Fig.~\ref{fig:mm-excitation-plane} the trajectories in the complex plane.
The Matsubara excitation factors with $n<0$ and $n\ge 0$ behave in a qualitatively different way with the spin.
At $a=0$ the excitation factors with $n<0$ are real, as explained below, with the signs $(-1)^n$ and moduli between 15 and 41.
On the lower sequence ($n\leq -3$) $|\mathcal B_n|$ increases with $|n|$ at every spin computed.
With increasing spin the lower excitation factors grow, by factors of 7.5, 17, and 29 for $n=-3$, $-4$, and $-5$, up to maxima at $a/M\simeq0.93$--$0.95$, and then decrease steeply toward extremality; the excitation factor at the central frequency behaves similarly, with a maximum 2.3 times its Schwarzschild value at $a/M\simeq0.89$.

The upper excitation factors ($n\geq -1$) decrease with the spin up to $a/M=0.9$: $|\mathcal B_{-1}|$ by a factor of 5, and $|\mathcal B_n|$ with $1\le n\le5$ by about four to six orders of magnitude.
For $n=3$, $4$, and $5$ the moduli then pass through local minima, at $a/M\simeq0.98$, $0.91$, and $0.94$, respectively, and through local maxima at $1-a/M$ between $6\times10^{-4}$ and $4\times10^{-3}$, before they join the common decrease toward extremality.
These are the structures seen near the junction of the two parts of Fig.~\ref{fig:mm-excitation-spin}(a).
As explained above, $|\mathcal B_0|$ diverges for $a\to0$ only through the normalization $D_0$ at infinity, which does not imply that the contribution of the Matsubara mode with $n=0$ diverges.
A caveat is that the ordering of the moduli in $n$ depends on the constant in the tortoise coordinate, through the geometric factor in \eqref{eq:excitation-tortoise-shift}, so the above arguments are based on the conventional choice \eqref{eq:tortoise}.

As described above, the Schwarzschild limit distinguishes the signs of $n$.
At $a=0$ the Matsubara frequencies $\omega_n=in\kappa_{\rm H}$ are purely imaginary, the radial equation \eqref{eq:Frob-polynomial-radial} has real coefficients, and the regular solution and $F_N^{(\pm)}$ are real.
For $\Im\omega<0$ the outgoing wave is the dominant one on the real axis, so that its coefficient is real as well.
This is why the excitation factors with $n<0$ are real at $a=0$, as shown in Fig.~\ref{fig:mm-excitation-plane}(c).
For $n\ge1$ the frequencies lie on the positive imaginary axis, where the outgoing wave is the subdominant one.
Its coefficient $B^{\rm ref}$ in \eqref{eq:Rindecomp} is discontinuous there, because $R^{\rm down}$ has a cut on the positive imaginary axis.
This cut is the image, under the spin-flip conjugation $R^{\rm down}=\Delta^{-s}\sfconj R^{\rm up}$, of the outgoing radial cut of $R^{\rm up}$ on the negative imaginary axis.
At $a=0$ the excitation factors with $n\ge1$ therefore take different values on the two sides of this axis.
The values shown at $a=0$ in Fig.~\ref{fig:mm-excitation-plane}(b) are those on the side $\Re\omega>0$, which the excitation factors with $m=2$ approach continuously for $a\to0^+$; they are not real, and the values on the other side are their complex conjugates.

The phases vary slowly at small spin and increase toward extremality throughout the range computed: between $a/M=0.9$ and $1-10^{-12}$ each excitation factor winds around the origin between 8.8 and 9.4 times, so that the trajectories in Fig.~\ref{fig:mm-excitation-plane} are spirals.
This spiraling structure with increasing and decreasing moduli is the same as that seen in the QNM excitation factors~\cite{Motohashi:2024fwt}.

\subsection{Near-extremal behavior}
\label{sec:excitation-extremal}

In the extremal limit $a/M\to 1$, or $\kappa_{\rm H}\to0$, all Matsubara frequencies accumulate at $m\Omega_{\rm H}$, as shown in Fig.~\ref{fig:mm-frequencies}.
The near-extremal behavior of both the QNM and the Matsubara excitation factors is governed by the exponent $\delta$ of the radial solutions in the near-extremal matching region~\cite{Yang:2013uba}, 
\begin{equation}
\delta^2=7m^2/4-(s+1/2)^2-{}_sA_{\ell m}(m/2),
\label{eq:delta-extremal}
\end{equation}
which applies to every $s$, $\ell$, and $m$, with the angular eigenvalue evaluated at $a\omega=m/2$.
For $s=-2$ and $\ell=m=2$, $\delta\simeq2.0509$.
The sign of $\delta^2$ depends on the mode: in the eikonal approximation of Ref.~\cite{Yang:2013uba}, it is negative for $m/(\ell+1/2)\lesssim0.74$, which is also the condition for the existence of QNMs that remain damped in the extremal limit~\cite{Yang:2013uba}; for small $\ell$ this criterion is approximate, and $(s,\ell,m)=(-1,1,1)$ and $(-2,5,4)$, with $m/(\ell+1/2)\simeq0.67$ and $0.73$, have $\delta^2>0$.
Among the 44 modes with $m\ne0$ of the Matsubara dataset~\cite{motohashi_2026_24385291}, $\delta^2>0$ for the modes with $\ell=m$, except $(s,\ell,m)=(0,1,1)$, and for $(-2,5,4)$, and $\delta^2<0$ for the other 30 modes.

We first recall the known behavior of the QNM excitation factors.
For the QNMs that become zero-damped modes in the extremal limit, the matched asymptotic expansion of Ref.~\cite{Yang:2013uba} gives analytically, at leading order in $1-a/M$, the factor $\sqrt{1-a/M}\,e^{-i\delta\ln(1-a/M)}$ times an overtone-dependent coefficient; for $\delta^2<0$, the zero-damped modes correspond to $\delta\to+i|\delta|$, so that this factor gives an additional suppression $(1-a/M)^{|\delta|}$.
Thus,
\begin{equation}
B_{\ell mn}\propto
 \begin{cases}
 (1-a/M)^{1/2-i\delta} & (\delta^2>0),\\
 (1-a/M)^{1/2+|\delta|} & (\delta^2<0),
 \end{cases}
 \label{eq:qnm-excitation-extremal}
\end{equation}
with $\delta>0$ in the first line, and the excitation factors of the zero-damped QNMs vanish toward extremality for either sign of $\delta^2$.
Correspondingly, in the QNM dataset~\cite{motohashi_2024_12696857}, over the decade $10^{-6}\le1-a/M\le10^{-5}$, the logarithmic slopes of the moduli lie between $0.50$ and $0.60$ for the seven such overtones with $\ell=m=2$ and $n\le7$, i.e., except $n=5$, which does not become a zero-damped mode, for which $\delta^2>0$, and between $2.46$ and $2.55$ for $(\ell,m)=(2,1)$ and between $2.47$ and $2.70$ for $(\ell,m)=(3,2)$, with $s=-2$, for which $\delta^2<0$; the latter have decreased from the preceding decade toward $1/2+|\delta|\simeq2.42$ and $2.37$, respectively.

We now turn to the Matsubara excitation factors computed here.
With the dataset~\cite{motohashi_2026_24385291}, we numerically compute the two slopes:
\begin{align}
p_1\coloneqq \frac{\dd\ln|\mathcal B_n|}{\dd\ln(1-a/M)}, \qquad
p_2\coloneqq \frac{\dd\arg\mathcal B_n}{\dd\ln(1-a/M)}.
\end{align}
Over the last decade computed, $10^{-12}\le1-a/M\le10^{-11}$, for the eleven excitation factors with $s=-2$ and $\ell=m=2$, 
we find that $p_1\simeq 1/2$ and $p_2\simeq -\delta$ with $\order{10^{-4}}$ errors.
The numerical results thus suggest 
$\mathcal B_n\propto(1-a/M)^{1/2-i\delta}$, that is, $\mathcal B_n\propto\kappa_{\rm H}^{1-2i\delta}$, in the extremal limit.
For this mode the moduli thus vanish in proportion to $\kappa_{\rm H}$, the spacing of the Matsubara frequencies, all of which become real in the extremal limit.
This is the same power law as for the zero-damped QNMs with $\delta^2>0$.
The Matsubara modes with $\delta^2>0$ approach the power law found above, more slowly for smaller $\delta$: over the last decade computed, $p_1$ and $p_2$ are within $4\times10^{-2}$ of $1/2$ and $-\delta$ for the 13 modes with $\delta\ge0.9$, whereas for $(-1,1,1)$, with $\delta\simeq0.38$, they still differ from these values by up to $0.25$.
This slow approach is consistent with a subleading term in the near-extremal radial solutions: if $\mathcal B_n\propto\eta(c_+\eta^{-i\delta}+c_-\eta^{i\delta})^2$ with $\eta\propto(1-a/M)^{1/2}$, the leading term is $\eta^{1-2i\delta}$ and the relative correction $2(c_-/c_+)\eta^{2i\delta}$ modulates $p_1$ and $p_2$ log-periodically in $\ln(1-a/M)$, with period $2\pi/\delta$.
For $(0,2,2)$, with $\delta\simeq0.95$, $\mathcal B_n(1-a/M)^{-1/2+i\delta}$ still varies by about 6\% per decade, and a fit of this form over $1-a/M\le10^{-5}$ gives $|c_-/c_+|$ between $2\times10^{-4}$ and $2\times10^{-2}$ for $-5\le n\le5$; for $(-1,1,1)$, the fitted ratio reaches about $0.4$.

For $\delta^2<0$, however, the Matsubara excitation factors behave differently from those of the QNMs.
In the Matsubara dataset~\cite{motohashi_2026_24385291}, the modes with $m>0$ and $\delta^2<0$ follow the same power law with $\delta$ replaced by $-i|\delta|$, that is, $|\mathcal B_n|\propto(1-a/M)^{1/2-|\delta|}$, within $10^{-2}$ in the exponent over the last decade computed; since $|\delta|>1/2$ for all of them, their excitation factors grow toward extremality.
This growth refers to the normalization of $\Phi_n$ at infinity: by \eqref{eq:mm-excitation-relation}, $\mathcal B_n=D_n^2\bar{\mathcal B}_n$, and only the product $\mathcal B_n\Phi_n(r_{\rm o})\Phi_n(r_{\rm s})$ in \eqref{eq:mm-excitation-definition} is independent of the normalization, so that the growth of $\mathcal B_n$ alone does not imply a growing residue at fixed radii.
For $m=0$, all Matsubara frequencies tend to zero in the extremal limit, and $\delta^2=-(\ell+1/2)^2$.
Over the last decade computed, the moduli of the excitation factors of all 15 modes with $m=0$ in the dataset diverge as $|\mathcal B_n|\propto(1-a/M)^{-(2\ell+s+1)}$ for $|n|\le\ell$ and as $(1-a/M)^{-(2\ell+s+1/2)}$ for $|n|\ge\ell+1$, within $2\times10^{-4}$ in the exponent; we have found these exponents numerically and have not derived them.

Combining these cases, the numerical results thus suggest, for $m>0$ and $a/M\to1$,
\begin{equation}
\mathcal B_n\propto
 \begin{cases}
 (1-a/M)^{1/2-i\delta}\propto\kappa_{\rm H}^{1-2i\delta} & (\delta^2>0),\\
 (1-a/M)^{1/2-|\delta|}\propto\kappa_{\rm H}^{1-2|\delta|} & (\delta^2<0),
 \end{cases}
 \label{eq:mm-excitation-extremal}
\end{equation}
with $\delta>0$ in the first line,
although we have not derived this behavior analytically.
The exponents in \eqref{eq:mm-excitation-extremal} are effective exponents over the computed range, $1-a/M\ge10^{-12}$; for $m<0$, the corresponding behavior follows from \eqref{eq:mm-excitation-conj}.
The QNM and Matsubara power laws \eqref{eq:qnm-excitation-extremal} and \eqref{eq:mm-excitation-extremal} coincide for $\delta^2>0$, whereas for $\delta^2<0$ the sign of $|\delta|$ in the exponent is reversed: the excitation factors of the zero-damped QNMs vanish, while the Matsubara excitation factors grow.
For the QNMs, this vanishing is consistent with the expectation that, since the damping rate of a zero-damped QNM tends to zero, a nonzero excitation factor would leave a perturbation that persists without decay, which would signal an instability of the black hole.
Unlike a QNM, a Matsubara mode cancels in the full Green's function, so that its excitation factor need not vanish when its frequency becomes real.

The horizon-normalized excitation factors $\bar{\mathcal B}_n$, in contrast, have a closed form in this limit.
The subdiagonal elements of the tridiagonal matrix that gives $F_N^{(\pm)}$ are proportional to $d$ and vanish for $a\to M$, and its diagonal elements become $(p+1/2\pm s\pm im)^2+\delta^2$ with $p=0,\ldots,N-1$, so that for either sign of $\delta^2$
\begin{equation}
 F_N^{(\pm)}\to\frac{(\tfrac12\pm s\pm im-i\delta)_N\,(\tfrac12\pm s\pm im+i\delta)_N}{[(N-1)!]^2},
 \label{eq:obstruction-extremal}
\end{equation}
where $(z)_N=\Gamma(z+N)/\Gamma(z)$.
With the tabulated angular eigenvalues, the obstructions at $1-a/M=10^{-12}$ differ from \eqref{eq:obstruction-extremal} by at most $2\times10^{-5}$ in relative terms in the 23 cases tested, and the difference is proportional to $d$.
Since $e^{\mp2n\kappa_{\rm H}C_{\rm H}}\to1$ as $\kappa_{\rm H}\to0$, Eq.~\eqref{eq:mm-excitation-exact} then gives the behavior of $\bar{\mathcal B}_n$, which we distinguish according to whether the limit \eqref{eq:obstruction-extremal} is nonzero.
For $m\ne0$, every factor $(p+1/2\pm s\pm im)^2+\delta^2$ of \eqref{eq:obstruction-extremal} has a nonzero imaginary part, $\pm2m(p+1/2\pm s)$, since $\delta^2$ is real, so that the limit is nonzero.
For $m=0$, where $\delta^2=-(\ell+1/2)^2$, the factor with $p=p_0\coloneqq\ell\mp s$ vanishes, and it is included in \eqref{eq:obstruction-extremal} if $p_0\le N-1$, that is, if $|n|\ge\ell+1$.

Where the limit \eqref{eq:obstruction-extremal} is nonzero,
\begin{equation}
\begin{gathered}
\bar{\mathcal B}_n\propto
 \begin{cases}
 (1-a/M)^{s} & (n\ge s),\\
 (1-a/M)^{-s} & (n<s),
 \end{cases}\\
 (m\ne0,\ \text{or}\ m=0\ \text{and}\ |n|\le\ell).
\end{gathered}
 \label{eq:mm-horizon-normalized-excitation-extremal}
\end{equation}
The difference between \eqref{eq:mm-excitation-extremal} and \eqref{eq:mm-horizon-normalized-excitation-extremal} originates from the exponents of the asymptotic amplitudes, $D_n^2\propto(1-a/M)^{1/2\mp s-i\delta}$ for $\delta^2>0$, with the upper and lower sign for $n\ge s$ and $n<s$, which we also confirm numerically within $\order{10^{-4}}$ for the eleven excitation factors with $s=-2$ and $\ell=m=2$ over the last decade computed.

Where the limit \eqref{eq:obstruction-extremal} vanishes, i.e., for $m=0$ and $|n|\ge\ell+1$, the first-order term in $d$ of the diagonal element with $p=p_0$ gives
\begin{equation}
 F_N^{(\pm)}\simeq-\frac{|n|d}{2M}\,\frac{(2\ell+1)\prod_{p\ne p_0}\bigl[(p+\tfrac12\pm s)^2-(\ell+\tfrac12)^2\bigr]}{[(N-1)!]^2},
 \label{eq:obstruction-extremal-m0}
\end{equation}
with $0\le p\le N-1$, which agrees with the obstructions at $1-a/M=10^{-12}$ within $2\times10^{-5}$ in relative terms for all 62 such points of the dataset.
Since $d\propto(1-a/M)^{1/2}$, the horizon-normalized excitation factors at these points behave as
\begin{equation}
\begin{gathered}
\bar{\mathcal B}_n\propto
 \begin{cases}
 (1-a/M)^{s+1/2} & (n\ge s),\\
 (1-a/M)^{-s+1/2} & (n<s),
 \end{cases}\\
 (m=0\ \text{and}\ |n|\ge\ell+1),
\end{gathered}
 \label{eq:mm-horizon-normalized-excitation-extremal-m0}
\end{equation}
which differs from \eqref{eq:mm-horizon-normalized-excitation-extremal} by the factor $(1-a/M)^{1/2}$.

\section{Conclusion}
\label{sec:con}

We have analyzed the Matsubara modes of Kerr black holes in the horizon in/out decomposition of the Green's function for the radial Teukolsky equation.
The Matsubara factors that cancel from the explicit coefficient of the infinity up/down decomposition instead appear in the horizon connection coefficients and homogeneous solutions: at nonzero frequency and under generic conditions, $C^\mathrm{up}$ and $C^\mathrm{ref}$ generically have poles on the lower and upper Matsubara sequences, $\omega_n=m\Omega_\mathrm{H}+in\kappa_\mathrm{H}$ with $n<s$ and $n>s$, respectively, and both sequences enter each component $G^\mathrm{in}$ and $G^\mathrm{out}$.
The degeneracy of the horizon basis gives a further pole at the central Matsubara frequency $\omega_s$, whose origin is distinct from the horizon resonances on the two sequences.

Under the regularity conditions of Sec.~\ref{sec:exact-cancellation}, using the residues of the radial solutions obtained in Paper~I, we have derived closed-form expressions \eqref{eq:main-residue-factorization} for the residues of the horizon components at every Matsubara frequency.
As for a QNM, each residue is a coefficient independent of the radii multiplied by two copies of the regular horizon solution and the source weight $\Delta^s(r_{\rm s})$.
Where the full finite-radius Green's function is holomorphic, the residues of the two components are exactly opposite, \eqref{eq:sector-opposite-residues}, and this cancellation is preserved by a common holomorphic source factor; a coincident singularity of the full kernel is outside this claim.

We have then defined the Matsubara excitation factors in the same normalization used for QNMs, which follow from the finite recurrence and the asymptotic amplitudes at infinity of the regular horizon solutions, without a frequency derivative.
We evaluated them with \texttt{KerrSpectrum.jl}~\cite{KerrSpectrum} using the MST formalism.
Tables for $s=0$, $-1$, and $-2$ with $\ell\le5$ are publicly available~\cite{motohashi_2026_24385291}.
The dataset provides reference values for independent computations of the Matsubara excitation factors and the input for studying the contributions of Matsubara modes to the response.
Toward extremality, the computed excitation factors with $m>0$ approach over the computed range the effective power laws \eqref{eq:mm-excitation-extremal} set by the near-extremal exponent $\delta$ of the radial solutions: for $\delta^2>0$ their moduli vanish in proportion to $\kappa_{\rm H}$, as for the QNMs that become zero-damped modes, whereas for $\delta^2<0$ they grow, in the normalization at infinity.
The horizon-normalized excitation factors follow in closed form from the limit \eqref{eq:obstruction-extremal} of the Frobenius obstructions, or from its first-order term \eqref{eq:obstruction-extremal-m0} where that limit vanishes, so that these exponents are those of the amplitudes $D_n$ at infinity, whose near-extremal behavior remains to be derived analytically.

We have also clarified that the spin-dependent shift of the Teukolsky Matsubara sequences has a local origin in the horizon Frobenius indices.
In the Schwarzschild limit, the Chandrasekhar transformation relates these indices to those of the Regge--Wheeler variable through spin-dependent powers of $\Delta$.
This connects the upper and lower Matsubara sequences ${}_s\omega_{mj}^{(\pm)} = m \Omega_\mathrm{H} + i [s \pm (j+1)] \kappa_\mathrm{H}$ and the central frequency $\omega_s$ of the Teukolsky formalism to the unshifted sequences $\omega_{\mathrm{RW},j}^{(\pm)}=\pm i(j+1)\kappa_\mathrm{H}$ and the central frequency at the origin of the Regge--Wheeler formalism.

Zero frequency requires a separate analysis.
For $ma\ne0$, the low-frequency powers of the connection coefficients cancel against the common Green-function factor, leaving finite horizon-sector kernels.
For $ma=0$, each sector has a simple zero-frequency pole term: for $s=0$ it comes from the vanishing horizon Wronskian, whereas for $s=\pm1,\pm2$ it comes from a nonzero Frobenius obstruction at the coincident Matsubara point.
The pole terms cancel in the full finite-radius kernel; this does not exclude its zero-frequency branch cut.

These results provide the finite-frequency ingredients for investigating a Matsubara representation of the Kerr response, without near-horizon, slow-rotation, or large-index approximations.
Convergence of an infinite residue sum is a separate large-index problem, and reconstruction of the causal response also requires the angular sum and the remaining contour contributions.
We address these topics in future work.

\acknowledgments
The author thanks Emanuele Berti, David Pere\~niguez, and Yuto Suichi for useful discussion.
This work was supported in part by JSPS KAKENHI Grant Nos.~JP22K03639 and JP26K21813.
The author acknowledges access to Anthropic models through the Claude Team plan for Scientists and to OpenAI models through the ChatGPT for Academic Researchers program.
Claude and ChatGPT were used to assist with literature searches, symbolic calculations, numerical implementation, and manuscript preparation.
The author formulated the research questions, directed the analysis, critically reviewed and revised the AI-assisted calculations and manuscript, and takes full responsibility for the content of this paper.

\section*{Data Availability}
The data that support the findings of this article are openly available~\cite{motohashi_2024_12696857,motohashi_2026_24385291}.
The code used to compute them, \texttt{KerrSpectrum.jl}, is openly available on GitHub and archived on Zenodo~\cite{KerrSpectrum}.

\appendix
\renewcommand{\theequation}{\Alph{section}.\arabic{equation}}
\begin{widetext}

\section{Teukolsky MST formalism}
\label{app:mst}

To make the paper self-contained, in this appendix, we summarize the MST results relevant to the Matsubara and zero-frequency pole structures.
Our Julia package \texttt{KerrSpectrum.jl}~\cite{KerrSpectrum}, used for the numerical computations in this paper, follows the notation of this appendix and computes its principal quantities, such as the renormalized angular momentum $\nu$ and the asymptotic amplitudes of the radial solutions.
We define the series and matching coefficients before extracting the horizon amplitudes; the low-frequency limits are treated in Appendix~\ref{app:scalar-exception}.
For a thorough description of the MST method, we refer the reader to Refs.~\cite{Mano:1996mf,Mano:1996gn,Mano:1996vt,Sasaki:2003xr}.
The series, the matching coefficients, and the amplitudes of the ingoing solution at infinity are those summarized in Appendix~C of Paper~I; we repeat them to fix the notation and then derive the amplitudes of the up solution at the horizon, which are needed for the horizon decomposition.

We use the notation
\be \label{eq:MSTnotation}
\begin{split}
\ve=2M\omega,\quad
\chi=\frac{a}{M},\quad
\kappa=\sqrt{1-\chi^2},\quad
\tau=\frac{\ve-m\chi}{\kappa},\quad
\ve_+=\frac{\ve+\tau}{2}, \quad
\hat z=\omega(r-r_-), \quad 
\hat z-\ve\kappa=\omega(r-r_+). 
\end{split}
\ee
We denote the original normalization employed in the literature by barred quantities:
\begin{align} 
{}_s\bar{R}^\mathrm{in}_{\ell m}(r) &\to
\begin{cases}
{}_s\bar{B}^\mathrm{trans}_{\ell m}\Delta^{-s}e^{-ik r_*}, & (r\to r_+), \\
{}_s\bar{B}^\mathrm{ref}_{\ell m}r^{-1-2s}e^{i\omega r_*} + {}_s\bar{B}^\mathrm{inc}_{\ell m}r^{-1}e^{-i\omega r_*}, & (r\to \infty),
\end{cases} \\
{}_s\bar{R}^\mathrm{up}_{\ell m}(r) &\to
\begin{cases}
{}_s\bar{C}^\mathrm{up}_{\ell m}e^{ik r_*} + {}_s\bar{C}^\mathrm{ref}_{\ell m}\Delta^{-s}e^{-ik r_*}, & (r\to r_+), \\
{}_s\bar{C}^\mathrm{trans}_{\ell m}r^{-1-2s}e^{i\omega r_*}, & (r\to \infty).
\end{cases}
\label{eq:Rinupasymp-bar}
\end{align}
The unbarred homogeneous solution and coefficients used in \eqref{eq:Rinasymp} and \eqref{eq:Rupasymp} in the main text are normalized to unit transmission at horizon or infinity, and are therefore
\begin{align}
\label{eq:Rin-norm} {}_s{R}^\mathrm{in}_{\ell m}&=\frac{{}_s\bar{R}^\mathrm{in}_{\ell m}(r)}{{}_s\bar{B}^\mathrm{trans}_{\ell m}}, & 
{}_sB^\mathrm{inc}_{\ell m}&=\frac{{}_s\bar{B}^\mathrm{inc}_{\ell m}}{{}_s\bar{B}^\mathrm{trans}_{\ell m}}, &
{}_sB^\mathrm{ref}_{\ell m}&=\frac{{}_s\bar{B}^\mathrm{ref}_{\ell m}}{{}_s\bar{B}^\mathrm{trans}_{\ell m}}, \\
\label{eq:Rup-norm} {}_s{R}^\mathrm{up}_{\ell m}&=\frac{{}_s\bar{R}^\mathrm{up}_{\ell m}(r)}{{}_s\bar{C}^\mathrm{trans}_{\ell m}}, & 
{}_sC^\mathrm{up}_{\ell m}&=\frac{{}_s\bar{C}^\mathrm{up}_{\ell m}}{{}_s\bar{C}^\mathrm{trans}_{\ell m}}, &
{}_sC^\mathrm{ref}_{\ell m}&=\frac{{}_s\bar{C}^\mathrm{ref}_{\ell m}}{{}_s\bar{C}^\mathrm{trans}_{\ell m}}.
\end{align}
The asymptotic amplitudes are given by
\begin{align}
\label{eq:def-barBtrans} {}_s\bar{B}^\mathrm{trans}_{\ell m}
&=
\left(\frac{\ve\kappa}{\omega}\right)^{2s}
e^{i\kappa\ve_+(1+\frac{2\ln\kappa}{1+\kappa})}
\sum_{n=-\infty}^{\infty} a_n^\nu , \\
{}_s\bar{B}^\mathrm{inc}_{\ell m}
&=\omega^{-1}
\left[
K_\nu
- i e^{-i\pi\nu}
\frac{\sin \pi(\nu-s+i\ve)}{\sin \pi(\nu+s-i\ve)}
K_{-\nu-1}
\right]
A_+^\nu e^{-i(\ve\ln\ve - \frac{1-\kappa}{2}\ve)},
\\
{}_s\bar{B}^\mathrm{ref}_{\ell m}
&=\omega^{-1-2s}
\left[
K_\nu + i e^{i\pi\nu} K_{-\nu-1}
\right]
A_-^\nu e^{i(\ve\ln\ve - \frac{1-\kappa}{2}\ve)}, \\
\label{eq:def-barCtrans} {}_s\bar{C}^\mathrm{trans}_{\ell m}
&= \omega^{-1-2s} A_-^\nu e^{i(\ve\ln\ve - \frac{1-\kappa}{2}\ve)}, \\
\label{eq:def-barCup} {}_s\bar{C}^\mathrm{up}_{\ell m}
&=
\frac{e^{-\pi\ve-i\pi s}}{\sin 2\pi\nu}
\left[
e^{-i\pi\nu}\sin\pi(\nu-s+i\ve)\frac{\mathcal O_H^\nu}{K_\nu}
-i\sin\pi(\nu+s-i\ve)\frac{\mathcal O_H^{-\nu-1}}{K_{-\nu-1}}
\right], \\
\label{eq:def-barCref} {}_s\bar{C}^\mathrm{ref}_{\ell m}
&=
\frac{e^{-\pi\ve-i\pi s}}{\sin 2\pi\nu}
\left[
e^{-i\pi\nu}\sin\pi(\nu-s+i\ve)\frac{\mathcal I_H^\nu}{K_\nu}
-i\sin\pi(\nu+s-i\ve)\frac{\mathcal I_H^{-\nu-1}}{K_{-\nu-1}}
\right],
\end{align}
where
\begin{align}\label{eq:Knu}
K_\nu
&=
e^{i\ve\kappa}(2\ve\kappa)^{s-\nu-\mathsf N}2^{-s} i^{\mathsf N}
\frac{\Gamma(1-s-2i\ve_+)\Gamma(\mathsf N+2\nu+2)}
{\Gamma(\mathsf N+\nu+1-s+i\ve)\Gamma(\mathsf N+\nu+1+i\tau)\Gamma(\mathsf N+\nu+1+s+i\ve)}
\notag\\
&\quad\times
\left[
\sum_{n=\mathsf N}^{\infty}
\frac{(-1)^n\Gamma(n+\mathsf N+2\nu+1)}{(n-\mathsf N)!}
\frac{\Gamma(n+\nu+1+s+i\ve)}{\Gamma(n+\nu+1-s-i\ve)}
\frac{\Gamma(n+\nu+1+i\tau)}{\Gamma(n+\nu+1-i\tau)}
a_n^\nu
\right]
\notag\\
&\quad\times
\left[
\sum_{n=-\infty}^{\mathsf N}
\frac{(-1)^n}{(\mathsf N-n)!(\mathsf N+2\nu+2)_n}
\frac{(\nu+1+s-i\ve)_n}{(\nu+1-s+i\ve)_n}
a_n^\nu
\right]^{-1}, \\
\mathcal O_H^\nu
&=
e^{-i\kappa\ve_+(1+\frac{2\ln\kappa}{1+\kappa})}
\frac{\sin\pi(\nu+i\ve)\sin\pi(\nu+i\tau)}
{\sin 2\pi\nu\,\sin 2\pi i\ve_+}
\frac{\Gamma(1-s-2i\ve_+)}{\Gamma(1+s+2i\ve_+)}
\sum_{n=-\infty}^{\infty}
\frac{\Gamma(n+\nu+1+s+i\ve)}{\Gamma(n+\nu+1-s-i\ve)}
\frac{\Gamma(n+\nu+1+i\tau)}{\Gamma(n+\nu+1-i\tau)}
a_n^\nu,
\\
\label{eq:def-IH} \mathcal I_H^\nu
&=
-e^{i\kappa\ve_+(1+\frac{2\ln\kappa}{1+\kappa})}\left(\frac{\ve\kappa}{\omega}\right)^{2s}
\frac{\sin\pi(\nu-i\ve)\sin\pi(\nu-i\tau)}
{\sin 2\pi\nu\,\sin 2\pi i\ve_+}
\sum_{n=-\infty}^{\infty}a_n^\nu,
\end{align}
and 
\begin{align}
A_+^\nu
&=
e^{-\frac{\pi}{2}\ve}
e^{\frac{i \pi}{2}(\nu+1-s)}
2^{-1+s-i\ve}
\frac{\Gamma(\nu+1-s+i\ve)}{\Gamma(\nu+1+s-i\ve)}
\sum_{n=-\infty}^{\infty} a_n^\nu,
\label{eq:Aplus-MST-app}
\\
A_-^\nu
&=
2^{-1-s+i\ve}
e^{-\frac{i \pi}{2}(\nu+1+s)}
e^{-\frac{\pi}{2}\ve}
\sum_{n=-\infty}^{\infty}
(-1)^n
\frac{(\nu+1+s-i\ve)_n}{(\nu+1-s+i\ve)_n}
a_n^\nu .
\label{eq:Aminus-MST-app}
\end{align}
$a_n^\nu$ satisfy the three-term recurrence relation
\be \label{eq:anu_rec} \alpha_n^\nu a_{n+1}^\nu + \beta_n^\nu a_n^\nu + \gamma_n^\nu a_{n-1}^\nu=0 , \ee
with
\begin{align}\begin{split}
\alpha_n^\nu &= \frac{i\ve\kappa(n+\nu+1+s+i\ve)(n+\nu+1+s-i\ve)(n+\nu+1+i\tau)}{(n+\nu+1)(2n+2\nu+3)}, \\
\beta_n^\nu &= -\lambdabar-s(s+1)+(n+\nu)(n+\nu+1)+\ve^2+\ve(\ve-m\chi)+\frac{\ve(\ve-m\chi)(s^2+\ve^2)}{(n+\nu)(n+\nu+1)}, \\
\gamma_n^\nu &= -\frac{i\ve\kappa(n+\nu-s+i\ve)(n+\nu-s-i\ve)(n+\nu-i\tau)}{(n+\nu)(2n+2\nu-1)}.
\end{split}\end{align}
Here, $\nu$ is the renormalized angular momentum, chosen so that the recurrence admits a single coefficient sequence minimal as both $n\to+\infty$ and $n\to-\infty$~\cite{Sasaki:2003xr}.
The integer $\mathsf N$ appearing in \eqref{eq:Knu} is the arbitrary MST matching integer.
The full matching coefficient is independent of this choice, although individual factors in the expression are not.
In the following analysis, we are therefore free to fix this integer, and we take $\mathsf N=0$ for convenience.
While ${}_s\bar{C}^\mathrm{up}_{\ell m}$ in \eqref{eq:def-barCup} and ${}_s\bar{C}^\mathrm{ref}_{\ell m}$ in \eqref{eq:def-barCref} are not explicitly given in \cite{Sasaki:2003xr}, they follow directly from the same MST connection data.

The MST method uses two pairs of series solutions adapted to the two singular regions of the radial Teukolsky equation.
The pair $R_0^\nu$ and $R_0^{-\nu-1}$ is written in terms of hypergeometric functions and is naturally adapted to the near-horizon region, whereas the pair $R_C^\nu$ and $R_C^{-\nu-1}$ is written in terms of Coulomb wave functions and is naturally adapted to the large-$r$ region.
The superscripts $\nu$ and $-\nu-1$ label the two MST series representations, each with the minimal-solution coefficients of the recurrence evaluated at the corresponding renormalized angular momentum.
They should not be confused with the physical in/out/up/down solutions: each MST basis element is, in general, a linear combination of ingoing and outgoing waves at the corresponding boundary.
The physical boundary conditions are imposed only after forming suitable linear combinations of these basis elements.

Specifically, we introduce the Coulomb-series solution
\begin{align}\label{eq:RCnu}
R_C^\nu
&= e^{-i\hat z}2^\nu\hat z^{\nu+i\ve_+}(\hat z-\ve\kappa)^{-s-i\ve_+}
\sum_{n=-\infty}^{\infty}\sum_{j=0}^{\infty}\mathsf D_{n,j}\hat z^{n+j},\\
\mathsf D_{n,j}
&=
\frac{(-1)^n(2i)^{n+j}}{j!}
\frac{\Gamma(n+\nu+1-s+i\ve+j)}{\Gamma(2n+2\nu+2+j)}
\frac{(\nu+1+s-i\ve)_n}{(\nu+1-s+i\ve)_n}
a_n^\nu .
\end{align}
The prefactor in \eqref{eq:RCnu} is equivalent to that in Ref.~\cite{Sasaki:2003xr}, Eq.~(162), with the branches fixed as follows.
For real exterior radii and subextremal parameters, $\hat z/(\ve\kappa)-1=(r-r_+)/(r_+-r_-)>0$, independently of $\omega$.
Starting at positive real $\omega$ and continuing the frequency-dependent powers along the same path therefore gives
\begin{equation}
 (\ve\kappa)^{-s-i\ve_+}
 \left(\frac{\hat z}{\ve\kappa}-1\right)^{-s-i\ve_+}
 =(\hat z-\ve\kappa)^{-s-i\ve_+}.
 \label{eq:MST-prefactor-branches}
\end{equation}
The corresponding logarithms differ only by the real logarithm of $(r-r_+)/(r_+-r_-)$, so this replacement introduces no additional phase or change of normalization.
The same combined radial factor occurs in Ref.~\cite{Casals:2016soq}, Eqs.~(21) and (23).
If $r$ is also continued into the complex plane, the powers in \eqref{eq:MST-prefactor-branches} must inherit these branches rather than be assigned independent principal values.
We also introduce the analytically continued hypergeometric solution
\begin{align}\label{eq:R0nu}
R_0^\nu
&=
e^{i\ve\kappa}e^{-i\hat z}
(\ve\kappa)^{-\nu-i\ve_+}
\hat z^{\nu+i\ve_+}
\left(\frac{\hat z}{\ve\kappa}-1\right)^{-s-i\ve_+}
\sum_{k=-\infty}^{\infty}\sum_{n=k}^{\infty}
\mathsf C_{n,n-k}\hat z^{k},\\
\mathsf C_{n,j}
&=
\frac{\Gamma(1-s-2i\ve_+)\Gamma(2n+2\nu+1)}
{\Gamma(n+\nu+1-i\tau)\Gamma(n+\nu+1-s-i\ve)}
\frac{(-n-\nu-i\tau)_j(-n-\nu-s-i\ve)_j}
{(-2n-2\nu)_j j!}
(\ve\kappa)^{-n+j}a_n^\nu .
\label{eq:Cnj}
\end{align}
$R_0^\nu$ is proportional to $R_C^\nu$ in the common domain of convergence:
\begin{align}
R_0^\nu=K_\nu R_C^\nu.
\label{eq:MST-K-connection}
\end{align}
The incoming solution is then written as
\begin{align}
{}_s\bar R^\mathrm{in}_{\ell m}=K_\nu R_C^\nu+K_{-\nu-1}R_C^{-\nu-1}
=R_0^\nu+R_0^{-\nu-1},
\label{eq:Rin-MST-connection}
\end{align}
up to the conventional overall normalization already included in the asymptotic amplitudes above.
This is the usual direction in which the MST formulas for ${}_s\bar{B}^\mathrm{inc}_{\ell m}$ and ${}_s\bar{B}^\mathrm{ref}_{\ell m}$ are derived: one expands the Coulomb basis at infinity, and the coefficients $K_\nu$ and $K_{-\nu-1}$ appear in the numerator.

To obtain the ``up'' solution, we instead invert the same connection problem.
At infinity the two Coulomb solutions behave as
\begin{align}
\begin{pmatrix}
R_C^\nu \\
R_C^{-\nu-1}
\end{pmatrix}
\to
\begin{pmatrix}
\mathcal I_C^\nu & \mathcal O_C^\nu \\
\mathcal I_C^{-\nu-1} & \mathcal O_C^{-\nu-1}
\end{pmatrix}
\begin{pmatrix}
r^{-1}e^{-i\omega r_*} \\
r^{-1-2s}e^{i\omega r_*}
\end{pmatrix},
\qquad (r\to\infty).
\label{eq:Coulomb-infinity-matrix}
\end{align}
To keep the absolute normalization as well as the relative connection coefficients, expand the Coulomb functions into their incoming and outgoing Tricomi solutions, using Ref.~\cite{Sasaki:2003xr}, Eqs.~(150)--(158).
Their large-argument behavior $U(a,b,z)\sim z^{-a}$ gives $A_+^\nu\hat z^{-1}e^{-i(\hat z+\ve\ln\hat z)}$ and $A_-^\nu\hat z^{-1-2s}e^{i(\hat z+\ve\ln\hat z)}$.
Since $\hat z=\omega(r-r_-)$ and \eqref{eq:tortoise} implies
$\hat z+\ve\ln\hat z=\omega r_*+\ve\ln\ve-\omega r_-+o(1)$, the four coefficients in \eqref{eq:Coulomb-infinity-matrix} are
\begin{equation}
\begin{aligned}
\mathcal I_C^\nu
 &=\omega^{-1}A_+^\nu e^{-i[\ve\ln\ve-(1-\kappa)\ve/2]}, &
\mathcal O_C^\nu
 &=\omega^{-1-2s}A_-^\nu e^{i[\ve\ln\ve-(1-\kappa)\ve/2]},\\
\mathcal I_C^{-\nu-1}
 &=-i e^{-i\pi\nu}\frac{\sin\pi(\nu-s+i\ve)}{\sin\pi(\nu+s-i\ve)}
 \omega^{-1}A_+^\nu e^{-i[\ve\ln\ve-(1-\kappa)\ve/2]}, &
\mathcal O_C^{-\nu-1}
 &=i e^{i\pi\nu}\omega^{-1-2s}A_-^\nu e^{i[\ve\ln\ve-(1-\kappa)\ve/2]}.
\end{aligned}
\label{eq:ICOC-nu}
\end{equation}
Here, $A_\pm^\nu$ are the full sums in \eqref{eq:Aplus-MST-app} and \eqref{eq:Aminus-MST-app}, not adjustable normalization constants.
The second row follows by replacing $\nu\to-\nu-1$, relabeling $n\to-n$, using $a_{-n}^{-\nu-1}=a_n^\nu$, and applying the gamma reflection identity.
These expressions are first fixed for positive real frequency and then analytically continued on the chosen logarithmic sheet.
In particular, $\mathcal O_C^\nu=\bar C^{\rm trans}$ in \eqref{eq:def-barCtrans}.
For imposing the outgoing condition, it is useful to separate the two ratios:
\begin{align}
\frac{\mathcal I_C^{-\nu-1}}{\mathcal I_C^\nu}
 &=-i e^{-i\pi\nu}\frac{\sin\pi(\nu-s+i\ve)}{\sin\pi(\nu+s-i\ve)}, &
\frac{\mathcal O_C^{-\nu-1}}{\mathcal O_C^\nu}
 &=i e^{i\pi\nu}.
\label{eq:ICOC-ratios}
\end{align}
At zeros of a denominator, these relations are understood in cross-multiplied form and by continuation of the full solutions.

The linear combination with no incoming wave at infinity is therefore
\begin{align}
{}_s\bar R^\mathrm{up}_{\ell m}
&=
\frac{e^{-\pi(\ve+is)}}{\sin2\pi\nu}
\left[
\frac{e^{-i\pi\nu}\sin\pi(\nu-s+i\ve)}{K_\nu}R_0^\nu
-i\frac{\sin\pi(\nu+s-i\ve)}{K_{-\nu-1}}R_0^{-\nu-1}
\right].
\label{eq:Rup-MST-matrix}
\end{align}
The incoming coefficient vanishes by the first ratio in \eqref{eq:ICOC-ratios}.
The second ratio fixes the outgoing normalization: the coefficient of $\mathcal O_C^\nu$ is one, by the trigonometric identity
\begin{equation}
 e^{-i\pi\nu}\sin\pi(\nu-s+i\ve)
 +e^{i\pi\nu}\sin\pi(\nu+s-i\ve)
 =e^{i\pi(s-i\ve)}\sin2\pi\nu.
\end{equation}
Thus, \eqref{eq:Rup-MST-matrix} has exactly the outgoing amplitude \eqref{eq:def-barCtrans}.
This is the second column of the inverse connection matrix from the infinity in/out basis to the MST pair $(R_0^\nu,R_0^{-\nu-1})$.
The near-horizon asymptotics of the two analytically continued hypergeometric solutions are
\begin{align}
\begin{pmatrix}
R_0^\nu \\
R_0^{-\nu-1}
\end{pmatrix}
\to
\begin{pmatrix}
\mathcal I_H^\nu & \mathcal O_H^\nu \\
\mathcal I_H^{-\nu-1} & \mathcal O_H^{-\nu-1}
\end{pmatrix}
\begin{pmatrix}
\Delta^{-s}e^{-ikr_*} \\
e^{ikr_*}
\end{pmatrix},
\qquad (r\to r_+).
\label{eq:R0-horizon-asymp}
\end{align}
Substituting \eqref{eq:R0-horizon-asymp} into \eqref{eq:Rup-MST-matrix}
immediately yields ${}_s\bar{C}^\mathrm{up}_{\ell m}$ and ${}_s\bar{C}^\mathrm{ref}_{\ell m}$ displayed above.
This derivation makes clear why the up-solution amplitudes contain $1/K_\nu$ and $1/K_{-\nu-1}$, whereas the in-solution amplitudes contain $K_\nu$ and $K_{-\nu-1}$.
It also fixes the assignment of the horizon coefficients: $\mathcal O_H$ multiplies the outgoing horizon wave and therefore enters $\bar C^\mathrm{up}$, whereas $\mathcal I_H$ multiplies the ingoing horizon wave and therefore enters $\bar C^\mathrm{ref}$.
With $a_{-n}^{-\nu-1}=a_n^\nu$, the coefficients satisfy $\mathcal I_H^\nu+\mathcal I_H^{-\nu-1}=\bar B^\mathrm{trans}$ and $\mathcal O_H^\nu+\mathcal O_H^{-\nu-1}=0$, as required by \eqref{eq:Rin-MST-connection}; the factor $(\ve\kappa/\omega)^{2s}=d^{2s}$ in \eqref{eq:def-barBtrans} and \eqref{eq:def-IH} arises from $\Delta^{-s}\simeq d^{-2s}x^{-s}$ at the horizon.

Equivalently, $\bar R^\mathrm{up}$ can be written in terms of the Tricomi function as
\begin{align}
\bar R^\mathrm{up}
&=
2^\nu e^{-\pi\ve} e^{-i\pi(\nu+1+s)}
e^{i\hat z}\hat z^{\nu+i\ve_+}(\hat z-\ve\kappa)^{-s-i\ve_+} \notag\\
&\quad\times\sum_{n=-\infty}^{\infty}
\frac{(\nu+1+s-i\ve)_n}{(\nu+1-s+i\ve)_n}
a_n^\nu (2i\hat z)^n
U\!\left(n+\nu+1+s-i\ve,\,2n+2\nu+2,\,-2i\hat z\right).
\label{eq:MST-up}
\end{align}

\section{Frobenius method at the horizon and radial residues}
\label{app:horizon-Frobenius}

The residues of $R^{\rm in}$ and $R^{\rm out}$ at the Matsubara frequencies were derived in Paper~I from the confluent Heun representation of the radial solutions [its Eqs.~(33) and (34), and its Appendix~B\,1].
In this appendix, we write those residues in the present horizon normalization, in which each of them is proportional to the other horizon solution, with a coefficient that we call the Frobenius obstruction.
Section~\ref{sec:exact-residue-factorization} inserts them into the in/out decomposition.

\subsection{Residues in the confluent Heun representation}

Let us briefly review the residue of radial function in terms of the confluent Heun function~\cite{Motohashi:2026mbn}.
In doing so, we write the radial function as $R=z^{\nu_1}(z-1)^{\nu_2}e^{\nu_3z}\psi(z)$ with $z=1+x$, $x=(r-r_+)/d$, and $d=r_+-r_-$, as recalled in Sec.~\ref{sec:TeukolskyRW}, so that $\psi$ obeys a confluent Heun equation with parameters $\mathrm{q}$, $\upalpha$, $\upgamma$, $\updelta$, and $\upepsilon$ [its Eqs.~(20)--(25)].
The two horizon solutions are [its Eqs.~(26), (A10), and (A11)]
\begin{align}
 \psi_{\rm in}&=\mathcal N_{\rm in}\HeunC(\mathrm{q}-\upalpha,-\upalpha,\updelta,\upgamma,-\upepsilon;1-z),\notag\\
 \psi_{\rm out}&=\mathcal N_{\rm out}(1-z)^{1-\updelta}\HeunC\bigl(\mathrm{q}-\upalpha+(\upgamma+\upepsilon)(\updelta-1),-\upalpha+(\updelta-1)\upepsilon,2-\updelta,\upgamma,-\upepsilon;1-z\bigr),
 \label{eq:MS-local-solutions}
\end{align}
where $\updelta=1+\rho^{\rm in}-\rho^{\rm out}$, as in \eqref{eq:delta-local-index-difference}, and the normalization constants of its Eq.~(27) satisfy
\begin{equation}
 \frac{\mathcal N_{\rm in}}{\mathcal N_{\rm out}}=d^{-2s}e^{-2ikC_{\rm H}}e^{i\pi(1-\updelta)}.
 \label{eq:MS-normalization-ratio}
\end{equation}
The local confluent Heun function is defined by the series [its Eqs.~(A2)--(A4)]
\begin{align}
 &\HeunC(\mathrm{q},\upalpha,\upgamma,\updelta,\upepsilon;z)=\sum_{p\ge0}c_pz^p,\qquad c_{-1}=0,\quad c_0=1,\notag\\
 &\mathrm{f}_pc_{p+1}+\mathrm{g}_pc_p+\mathrm{h}_pc_{p-1}=0,\notag\\
 &\mathrm{f}_p=-(p+1)(p+\upgamma),\qquad \mathrm{g}_p=p(p-\upepsilon+\upgamma+\updelta-1)-\mathrm{q},\qquad \mathrm{h}_p=(p-1)\upepsilon+\upalpha.
 \label{eq:MS-HeunC-recurrence}
\end{align}
At $\upgamma=-j$ with $j=0,1,2,\ldots$, the coefficient $\mathrm{f}_{j}$ vanishes, and the coefficients $c_p$ with $p\ge j+1$ generically have simple poles.
Paper~I shows that the residue is again a confluent Heun function [its Eqs.~(B2) and (B12)],
\begin{align}
 \lim_{\upgamma\to-j}(\upgamma+j)\HeunC(\mathrm{q},\upalpha,\upgamma,\updelta,\upepsilon;z)
 &=A_{j}\,z^{j+1}\HeunC\bigl(\mathrm{q}+(j+1)(\upepsilon-\updelta),\upalpha+(j+1)\upepsilon,j+2,\updelta,\upepsilon;z\bigr),\notag\\
 A_{j}(\mathrm{q},\upalpha,\updelta,\upepsilon)&=\left.\frac{\mathrm{g}_{j}c_{j}+\mathrm{h}_{j}c_{j-1}}{j+1}\right|_{\upgamma=-j},
 \label{eq:MS-HeunC-residue}
\end{align}%
and applies this formula to \eqref{eq:MS-local-solutions}: $\psi_{\rm in}$ has simple poles at $\updelta=-j$, that is, at ${}_s\omega^{(-)}_{mj}$, and $\psi_{\rm out}$ at $2-\updelta=-j$, that is, at ${}_s\omega^{(+)}_{mj}$, with $j=0,1,2,\ldots$.
With $N=j+1$, \eqref{eq:MS-HeunC-residue} gives
\begin{align}
 \lim_{\updelta\to-j}(\updelta+j)\,\frac{\psi_{\rm in}}{\mathcal N_{\rm in}}
 &=A_j(\mathrm{q}-\upalpha,-\upalpha,\upgamma,-\upepsilon)\,(1-z)^N\HeunC\bigl(\mathrm{q}-\upalpha-N(\upgamma+\upepsilon),-\upalpha-N\upepsilon,N+1,\upgamma,-\upepsilon;1-z\bigr),\notag\\
 \lim_{\updelta\to N+1}(N+1-\updelta)\,\frac{\psi_{\rm out}}{\mathcal N_{\rm out}}
 &=A_j\bigl(\mathrm{q}-\upalpha+N(\upgamma+\upepsilon),-\upalpha+N\upepsilon,\upgamma,-\upepsilon\bigr)\HeunC(\mathrm{q}-\upalpha,-\upalpha,N+1,\upgamma,-\upepsilon;1-z).
 \label{eq:MS-psi-residues}
\end{align}
The functions on the right-hand sides are $\psi_{\rm out}/\mathcal N_{\rm out}$ at $\updelta=-j$ and $\psi_{\rm in}/\mathcal N_{\rm in}$ at $\updelta=N+1$, respectively, so that each residue is proportional to the other horizon solution at the same frequency.
Since $\dd\omega/\dd\updelta=i\kappa_{\rm H}$, these give the residues of $R^{\rm in}$ and $R^{\rm out}$ in frequency [its Eqs.~(33), (34), (B13), and (B14)].

\subsection{Frobenius obstruction and residues of the horizon solutions}
\label{app:frobenius-obstruction}

\subsubsection{Frobenius series at the horizon}
\label{app:frobenius-series}

We first recall the elements of the Frobenius method that are used below~\cite{Coddington:1955,Olver:1997:ASF}.
In terms of $x=(r-r_+)/d$, for which $\Delta=x(1+x)d^2$, the radial equation \eqref{eq:Frob-polynomial-radial} divided by $d^2$ reads
\begin{equation}
 x^2(1+x)^2\frac{\dd^2R}{\dd x^2}+(s+1)\,x(1+x)(1+2x)\frac{\dd R}{\dd x}+Q(x)R=0,
 \label{eq:radial-x}
\end{equation}
where $Q(x)$, the bracket in \eqref{eq:Frob-polynomial-radial} divided by $d^2$, is a polynomial of degree four in $x$ with
$Q(0)=(k/2\kappa_{\rm H})(k/2\kappa_{\rm H}-is)$, since $K(r_+)=(r_+^2+a^2)k$ and $r_+-M=d/2$.
After division by the leading coefficient, the coefficients of $\dd R/\dd x$ and $R$ have at most a simple and a double pole at $x=0$, so that the horizon is a regular singular point.
Substituting $R=x^\rho\sum_{p\ge0}c_px^p$ with $c_0\ne0$, the lowest power $x^\rho$ gives the indicial equation
\begin{equation}
 I(\rho)\coloneqq\rho(\rho-1)+(s+1)\rho+Q(0)=(\rho-\rho^{\rm in})(\rho-\rho^{\rm out})=0,
 \label{eq:indicial-polynomial}
\end{equation}
whose roots are the exponents $\rho^{\rm in}=-s-ik/(2\kappa_{\rm H})$ and $\rho^{\rm out}=ik/(2\kappa_{\rm H})$ of \eqref{eq:Teuk-local-indices-Kerr}; since $\Delta\propto x$ and $e^{\pm ikr_*}\propto x^{\pm ik/(2\kappa_{\rm H})}$ near the horizon, they are the exponents of the horizon behaviors in \eqref{eq:Rinasymp} and \eqref{eq:Routasymp}.
At order $x^{\rho+p}$, Eq.~\eqref{eq:radial-x} gives
\begin{equation}
 I(\rho+p)\,c_p=-\sum_{j=1}^{4}J_j(\rho+p-j)\,c_{p-j},
 \label{eq:plain-Frobenius-recurrence}
\end{equation}
with $c_p=0$ for $p<0$, $J_1(u)=2u(u-1)+3(s+1)u+Q_1$, $J_2(u)=u(u-1)+2(s+1)u+Q_2$, $J_3=Q_3$, and $J_4=Q_4$, where $Q(x)=\sum_{j=0}^4Q_jx^j$.

Each $c_p$ thus follows by division by $I(\rho+p)$, which we call the \emph{Frobenius denominator}.
For the root $\rho^A$, with $A\in\{{\rm in},{\rm out}\}$ and $\bar A$ the other one, $I(\rho^A+p)=p(p+\rho^A-\rho^{\bar A})$, which vanishes at a positive $p$ only if $\rho^{\bar A}-\rho^A$ is a positive integer.
If $\rho^{\bar A}-\rho^A=N>0$, the coefficients $c_1,\ldots,c_{N-1}$ of the series with $\rho=\rho^A$ are determined, but the left-hand side of \eqref{eq:plain-Frobenius-recurrence} vanishes at $p=N$, so that the series exists only if the right-hand side vanishes as well; otherwise the second solution contains the series with $\rho=\rho^{\bar A}$ multiplied by $\ln x$~\cite{Coddington:1955,Olver:1997:ASF}.
For coinciding roots, $N=0$, the second solution always contains such a logarithm.
Below we keep the normalization $c_0=1$ and regard the coefficients as functions of $\omega$.
Then $I(\rho^A+N)$ has a simple zero in frequency at the resonance, so that $c_N$ has a simple pole there, instead of a logarithm, with the residue fixed by the right-hand side of \eqref{eq:plain-Frobenius-recurrence} at $p=N$; up to its sign, this is the Frobenius obstruction defined below.

\subsubsection{Horizon phase and three-term recurrence}
\label{app:horizon-phase}

The plain series $x^\rho\sum_pc_px^p$ is the general form of the Frobenius method, and its recurrence \eqref{eq:plain-Frobenius-recurrence} has five terms because $Q(x)$ is of degree four.
For the Teukolsky equation it is convenient to factor out also the behavior at the other singular points, through the phase $\vartheta$ defined by $\dd\vartheta/\dd r=K/\Delta$, that is, $\vartheta=\omega r_*-m\int a\,\dd r/\Delta$.
This is the phase of the geometric-optics, or WKB, solutions $e^{\pm i\vartheta}$ associated with the term $K^2/\Delta^2$ of \eqref{eq:Frob-polynomial-radial} divided by $\Delta^2$, which dominates at large $r$, so that factoring it out is suggested by the form of the equation, as in the reduction of the Teukolsky equation to the confluent Heun form in Paper~I.
It involves no approximation, however: since $K/\Delta=\omega+(k/2\kappa_{\rm H})/(r-r_+)-[K(r_-)/d]/(r-r_-)$, with the phase fixed by $\lim_{r\to r_+}[\vartheta-(k/2\kappa_{\rm H})\ln x]=kC_{\rm H}$, as $C_{\rm H}$ in \eqref{eq:CH-residue-normalization},
\begin{equation}
 e^{i\vartheta}=e^{ikC_{\rm H}}\,x^{\rho^{\rm out}}(1+x)^{-iK(r_-)/d}\,e^{i\omega xd},
 \label{eq:phase-factor}
\end{equation}
which is $x^{\rho^{\rm out}}$, the exponent of $R^{\rm out}$ at the horizon, multiplied by the power $(1+x)^{-iK(r_-)/d}$, with one of the two exponents at the inner horizon $x=-1$, and by the factor $e^{i\omega xd}\propto e^{i\omega r}$ of the outgoing behavior at the irregular singular point at infinity; the last two factors are analytic and nonzero at $x=0$.
A series $e^{i\vartheta}x^{\sigma}\sum_pc_px^p$ with $\sigma=\rho^A-\rho^{\rm out}$ is therefore still a Frobenius series with the exponent $\rho^A$, with the same denominators $I(\rho^A+p)$ and the same resonances, but its coefficients obey a three-term recurrence, that of the confluent Heun equation of Paper~I.
The two normalized series, $x^{\rho^A}\sum_pc_px^p$ and $e^{-ikC_{\rm H}}e^{i\vartheta}x^\sigma\sum_pc_px^p$ with $c_0=1$, differ by the factor $(1+x)^{-iK(r_-)/d}e^{i\omega xd}$, which is regular in $\omega$ and equal to unity at $x=0$; their coefficients $c_N$ therefore have the same residue at a resonance, and the obstruction defined below from the three-term recurrence equals minus the right-hand side of \eqref{eq:plain-Frobenius-recurrence} at $p=N$, $\sum_{j=1}^{4}J_j(\rho^A+N-j)\,c_{N-j}$.

We now rewrite \eqref{eq:MS-psi-residues} in terms of the horizon solutions $R^{\rm in}$ and $R^{\rm out}$ and the Frobenius obstruction, in the form used in the main text.
As in Paper~I, we factor out $e^{i\vartheta}$ of \eqref{eq:phase-factor} and write the solutions normalized at the horizon in \eqref{eq:Rinasymp} and \eqref{eq:Routasymp} as
\begin{equation}
\begin{aligned}
 R^{\rm in}&=d^{-2s}e^{-2ikC_{\rm H}}e^{i\vartheta}x^{\sigma_{\rm in}}\sum_{p=0}^\infty c_p^{\rm in}x^p,\qquad
 R^{\rm out}=e^{i\vartheta}\sum_{p=0}^\infty c_p^{\rm out}x^p,\\
 c_0^A&=1,\qquad
 \sigma_A\coloneqq\rho^A-\rho^{\rm out},
\end{aligned}
 \label{eq:main-horizon-series}
\end{equation}
so that, by \eqref{eq:phase-factor}, the leading terms reproduce the horizon normalization.
The prefactor $z^{\nu_1}(z-1)^{\nu_2}e^{\nu_3z}$ of Paper~I is proportional to $x^{\rho^{\rm in}-\rho^{\rm out}}e^{i\vartheta}$. 
Since $x=-(1-z)$, the coefficients of the Heun series in \eqref{eq:MS-local-solutions} are those of \eqref{eq:main-horizon-series} up to the sign $(-1)^p$.

Substitution into \eqref{eq:Frob-polynomial-radial} gives the three-term recurrence
\begin{equation}
\begin{aligned}
 &I(\rho^A+p+1)\,c_{p+1}^A+g(p+\sigma_A)\,c_p^A+h(p+\sigma_A)\,c_{p-1}^A=0,\\
 &I(\rho^A+p)=p(p+\rho^A-\rho^{\bar A}),\\
 &g(u)=u(u+2s+1)+2i\omega r_+(2u+2s+1)-\lambdabar,\\
 &h(u)=2i\omega d\,(u+2s),
 \label{eq:main-Frobenius-recurrence}
\end{aligned}
\end{equation}
where $c_{-1}^A=0$; this is the recurrence of the confluent Heun series of Paper~I in terms of the Teukolsky quantities.
For the two solutions, $I(\rho^{\rm out/in}+p)=p[p\pm(s+ik/\kappa_{\rm H})]$.
With $I$, $g$, and $h$ of \eqref{eq:main-Frobenius-recurrence}, the recurrence \eqref{eq:main-Frobenius-recurrence} is \eqref{eq:MS-HeunC-recurrence} written for the coefficients of $x^p=(-1)^p(1-z)^p$: $I(\rho^A+p+1)=-\mathrm{f}_p$, $g(p+\sigma_A)=\mathrm{g}_p$, and $h(p+\sigma_A)=-\mathrm{h}_p$, with the parameters of the corresponding function in \eqref{eq:MS-local-solutions}.

For nonresonant complex frequencies, $R^{\rm in/out}$ mean these normalized pure Frobenius solutions, continued meromorphically in frequency to resonance.
This prescription fixes the solutions even when a leading asymptotic condition alone would allow an arbitrary subdominant admixture.
The series converges locally for $|x|<1$, up to the nearest regular singularity at $x=-1$; outside that disk, the radial functions and the identities below mean their analytic continuation along the real exterior.
It differs from Leaver's Jaff\'e representation, which uses $(r-r_+)/(r-r_-)=x/(1+x)$ and additional asymptotic prefactors~\cite{Leaver:1985ax}.
In the QNM problem, the minimal-solution condition additionally enforces the outgoing condition at infinity; we impose no such condition and keep $\omega$ arbitrary until evaluating a Matsubara residue.

\subsubsection{Matsubara resonances, obstruction, and radial residues}
\label{app:frobenius-resonance}

At ${}_s\omega^{(+)}_{mj}$ for $A=\mathrm{out}$ and at ${}_s\omega^{(-)}_{mj}$ for $A=\mathrm{in}$, one has $I(\rho^A+p)=p(p-N)$, which vanishes at $p=N>0$, together with $\sigma_{\rm out}=0$ and $\sigma_{\rm in}=-N$; the other solution, $\bar A$, is regular there.
For the regular solution at $\omega_n$, i.e., $R^{\rm in}$ for $n>s$ and $R^{\rm out}$ for $n<s$, the denominator $I(\rho^{\bar A}+p+1)$ is $(p+1)(p+1+N)$, which does not vanish, so that the recurrence determines all coefficients of its horizon series, which starts as $x^{(N-s)/2}$ and converges for $|x|<1$; at other exterior radii the solution is continued by integrating \eqref{eq:Frob-polynomial-radial} from a point with $|x|<1$.
Here, $\sigma_{\rm in}=N$ for $n>s$ and $\sigma_{\rm out}=0$ for $n<s$; Appendix~\ref{app:numerics} describes its numerical evaluation.

For the solution with the pole at $\omega_n$, the coefficients $c_1^A,\ldots,c_{N-1}^A$ are still determined by the recurrence, since $I(\rho^A+1),\ldots,I(\rho^A+N-1)$ are nonzero.
We define the Frobenius obstruction as the remaining part of \eqref{eq:main-Frobenius-recurrence} at order $p=N-1$, $F_N^{(+)}$ for $A=\mathrm{out}$ at ${}_s\omega^{(+)}_{mj}$ and $F_N^{(-)}$ for $A=\mathrm{in}$ at ${}_s\omega^{(-)}_{mj}$,
\begin{equation}
\begin{aligned}
 F_N^{(+)}&\coloneqq\left. g(N-1)\,c_{N-1}^{\rm out}+h(N-1)\,c_{N-2}^{\rm out} \right|_{\omega=\omega_{n>s}},\\
 F_N^{(-)}&\coloneqq\left. g(-1)\,c_{N-1}^{\rm in}+h(-1)\,c_{N-2}^{\rm in} \right|_{\omega=\omega_{n<s}}.
 \label{eq:main-obstruction}
\end{aligned}
\end{equation}
It is a finite expression, obtained by $N-1$ steps of \eqref{eq:main-Frobenius-recurrence} starting from $c_0^A=1$, and it is evaluated on the same angular sheet as the radial solutions.
It is given by a determinant,
\begin{align}
 F_N^{(\pm)}&=\frac{\det\mathsf S_N^{(\pm)}}{[(N-1)!]^2},\notag\\
 (\mathsf S_N^{(\pm)})_{uv}&=
 \begin{cases}
 u(u-N),&v=u+1,\\
 g(u-1+\sigma_\pm),&v=u,\\
 h(u-1+\sigma_\pm),&v=u-1,\\
 0,&\text{otherwise},
 \end{cases}\qquad 1\leq u,v\leq N,
 \label{eq:Frob-tridiagonal-determinant}
\end{align}
with $\sigma_+=\sigma_{\rm out}=0$ and $\sigma_-=\sigma_{\rm in}=-N$.
These coefficients and $F_N^{(\pm)}$ are regular, assuming the angular eigenvalue is analytic there.
For example, $F_1^{(+)}=g(0)=2i(2s+1)\omega r_+-\lambdabar$ and $F_1^{(-)}=g(-1)=-2s-2i(1-2s)\omega r_+-\lambdabar$.
Since $\lambdabar$ enters only through the diagonal, $F_N^{(\pm)}$ is a polynomial of degree $N$ in the angular eigenvalue, with coefficients that depend only on $M$, $a$, $m$, $s$, and the Matsubara index.
This is an analytic finite expression conditional on the chosen angular eigenvalue, including the case $F_N^{(\pm)}=0$ where the candidate pole is removable.

The determinant in \eqref{eq:Frob-tridiagonal-determinant} is the counterpart of the one that locates the pole-skipping points of holographic Green's functions~\cite{Blake:2019otz}.
There, for a scalar field at the frequencies $\omega=-2\pi inT$, with temperature $T$ and a positive integer $n$, the logarithmic term of the horizon series is proportional to the determinant of an $n\times n$ matrix, which is a polynomial of degree $n$ in the squared wavenumber, and pole skipping occurs at its zeros.
Here, the angular eigenvalue takes the place of the squared wavenumber, and a zero of $F_N^{(\pm)}$ makes the candidate pole removable.

With the correspondence stated after \eqref{eq:main-Frobenius-recurrence}, the obstructions are related to the coefficients $A_{N-1}$ of \eqref{eq:MS-HeunC-residue} for the two horizon solutions by
\begin{align}
\begin{aligned}
 F_N^{(+)}&=(-1)^{N+1}N\,A_{N-1}\bigl(\mathrm{q}-\upalpha+N(\upgamma+\upepsilon),-\upalpha+N\upepsilon,\upgamma,-\upepsilon\bigr),\\
 F_N^{(-)}&=(-1)^{N+1}N\,A_{N-1}(\mathrm{q}-\upalpha,-\upalpha,\upgamma,-\upepsilon),
\end{aligned}
 \label{eq:obstruction-from-MS}
\end{align}
evaluated at ${}_s\omega^{(+)}_{mj}$ and ${}_s\omega^{(-)}_{mj}$, respectively.

In terms of the obstructions, we define
\begin{align}
\begin{aligned}
\xi_N^{(+)}\coloneqq
\frac{i\kappa_\mathrm{H}}{N}F_N^{(+)} \Big|_{\omega={}_s\omega^{(+)}_{mj}} , \qquad
\xi_N^{(-)}\coloneqq
-\frac{i\kappa_\mathrm{H}}{N}F_N^{(-)} \Big|_{\omega={}_s\omega^{(-)}_{mj}} .
\end{aligned}
\label{eq:Frobenius-residue-growth-in-out}
\end{align}
Since $I(\rho^A+N)$ has a simple zero in frequency, with $\dd I(\rho^{\rm out}+N)/\dd\omega=iN/\kappa_{\rm H}$ and $\dd I(\rho^{\rm in}+N)/\dd\omega=-iN/\kappa_{\rm H}$, the residue of $c_N^A=-F_N^{(\pm)}/I(\rho^A+N)$ is $\xi_N^{(\pm)}$.
At the resonance, $I(\rho^A+N+p+1)=I(\rho^{\bar A}+p+1)$, $g(N+p+\sigma_A)=g(p+\sigma_{\bar A})$, and $h(N+p+\sigma_A)=h(p+\sigma_{\bar A})$, so that the residues of $c_{N+p}^A$ obey the recurrence of $c_{p}^{\bar A}$ and equal $\xi_N^{(\pm)}c_{p}^{\bar A}$, whereas the coefficients of orders below $N$ are regular.
With \eqref{eq:main-horizon-series}, this gives
\begin{align}
 \res_{\omega={}_s\omega^{(-)}_{mj}}R^{\rm in}(r)
 ={}&\xi_N^{(-)}d^{-2s}e^{-2ikC_\mathrm{H}}
 R^{\rm out}(r)\Big|_{\omega={}_s\omega^{(-)}_{mj}},
 \label{eq:Rin-Frobenius-residue}\\
 \res_{\omega={}_s\omega^{(+)}_{mj}}R^{\rm out}(r)
 ={}&\xi_N^{(+)}d^{2s}e^{2ikC_\mathrm{H}}
 R^{\rm in}(r)\Big|_{\omega={}_s\omega^{(+)}_{mj}},
 \label{eq:Rout-Frobenius-residue}
\end{align}
which are \eqref{eq:radial-solution-residues}.
Thus, the residue of the solution with the smaller horizon exponent is proportional to the solution with the larger one, which is regular at that frequency.
The residues \eqref{eq:MS-psi-residues} of Paper~I give the same result through \eqref{eq:obstruction-from-MS} and \eqref{eq:MS-normalization-ratio}, in which $e^{\pm i\pi(1-\updelta)}=(-1)^N$ at either frequency.
These identities include the removable case $\xi_N^{(\pm)}=0$, in which all the residues vanish.

\section{Low-frequency scaling, scalar limits, and horizon resonances}
\label{app:scalar-exception}

The MST formulae of Appendix~\ref{app:mst} are common to arbitrary spin weight.
This appendix derives the zero-frequency orders summarized in Sec.~\ref{sec:zero-frequency} for $s=0$ with arbitrary $ma$ and for $s\ne0$ with $ma=0$; for $s\ne0$, $ma\ne0$, we retain the nonresonant orders of Paper~I.
Appendix~\ref{app:low-static} sets up the static equation, Appendix~\ref{app:low-horizon} derives the horizon solutions in \eqref{eq:R-low-frequency-orders}, Appendix~\ref{app:low-far} the infinity solutions in \eqref{eq:R-low-frequency-orders} and the amplitudes \eqref{eq:B-low-frequency-orders}, Appendix~\ref{app:low-connection} the connection coefficients \eqref{eq:CupCref-zero-order}, and Appendix~\ref{app:low-green} the Green's functions \eqref{eq:G-up-down-out-in-zero-frequency} and \eqref{eq:G-full-zero-frequency}; Appendix~\ref{app:low-mst} comments on the low-frequency expansion of the MST coefficients.

\subsection{Static equation and matching strategy}
\label{app:low-static}

We derive the low-frequency limits for $s=0$ with arbitrary $ma$, and for $s\ne0$ with $ma=0$, by matching horizon-normalized static profiles to the far-region waves.
We first determine whether the horizon normalization has a regular limit or a frequency pole, then use the same far-region equation and Wronskian identities to obtain the amplitudes and Green's functions in both cases.
We keep $|a|<M$ and $(\ell,m)$ fixed, use the angular branch connected to the spherical eigenvalue, and take $M\omega\to0$ on a fixed logarithmic sheet.
The radial limits hold on compact subsets of $r>r_+$.

Write $d=r_+-r_-$, $x=(r-r_+)/d$, and $\tau_0=-2ma/d$.
At zero frequency, $K=-ma=\tau_0d/2$ and $\lambdabar=\ell(\ell+1)-s(s+1)$, so the radial equation~\eqref{eq:Frob-polynomial-radial} becomes
\begin{equation}
 x(1+x)\frac{\dd^2H}{\dd x^2}+(s+1)(1+2x)\frac{\dd H}{\dd x}
 +\left[\frac{\tau_0^2-2is\tau_0(1+2x)}{4x(1+x)}-\ell(\ell+1)+s(s+1)\right]H=0.
 \label{eq:common-static-equation}
\end{equation}
Here, $H(x)$ denotes a solution of the exactly zero-frequency radial equation, before imposing any boundary normalization. It need not equal $R^{\rm in}(0,r)$: when the normalized ingoing solution has a frequency pole, the relevant static profile is its residue, as specified by \eqref{eq:common-static-profile} below.
For $s=0$ its derivative terms combine into $\frac{\dd}{\dd x}[x(1+x)\frac{\dd H}{\dd x}]$; for $ma=0$ the rational potential term vanishes.
The horizon indices are $\rho^{\rm in}=-s-i\tau_0/2$ and $\rho^{\rm out}=i\tau_0/2$ [see \eqref{eq:Teuk-local-indices-Kerr}].
The substitution
\begin{equation}
 H=x^{-s-i\tau_0/2}(1+x)^{-s+i\tau_0/2}y(x)
\end{equation}
reduces \eqref{eq:common-static-equation} to
\begin{equation}
 x(1+x)\frac{\dd^2 y}{\dd x^2}+[1-s-i\tau_0+(2-2s)x]\frac{\dd y}{\dd x}
 -(\ell+s)(\ell-s+1)y=0.
 \label{eq:common-static-hypergeometric}
\end{equation}
Thus, its solution with $y(0)=1$, when the defining series is nonsingular, is ${}_2F_1(-\ell-s,\ell-s+1;1-s-i\tau_0;-x)$.
For positive integer $s$ and $ma=0$ the third parameter is a nonpositive integer: the frequency-dependent horizon solution must be regularized before its static profile is selected.

To retain the horizon normalization in both cases, define
\begin{equation}
 H_s(r)=\lim_{\omega\to0}\omega^{\eta_s}R^{\rm in}(\omega,r),
 \qquad \text{and} \qquad H_s(r)\sim\mathcal A_s r^{\ell-s}\quad(r\to\infty),
 \label{eq:common-static-profile}
\end{equation}
with $\eta_s$ from \eqref{eq:zero-frequency-eta}.
The quantities $H_s$ and $\mathcal A_s$ denote a regular limit for $\eta_s=0$ and a residue profile for $\eta_s=1$.
We now fix them from the horizon condition; the growing coefficient $\mathcal A_s$ will supply the input for the common far-region matching.

\subsection{Horizon-normalized static profiles}
\label{app:low-horizon}

First, for $s=0$, the positive-order ingoing Frobenius denominators are $p(p-i\tau_0)$ [see Appendix~\ref{app:frobenius-obstruction}].
This denominator can also be read directly from \eqref{eq:common-static-equation}: substituting $H=x^\rho\sum_{p\ge0}c_px^p$ gives the indicial polynomial $I(\rho)=\rho^2+\tau_0^2/4$, and the coefficient of $c_p$ is $I(\rho+p)=p(p+2\rho)$ at an indicial root. For the ingoing root $\rho=-i\tau_0/2$, this is $p(p-i\tau_0)$, independently of how many lower-order terms appear in the recurrence.
Since $\tau_0$ is real, none of these denominators vanishes for $p\ge1$, even at the repeated-index point $ma=0$.
The normalized ingoing solution consequently has a regular static limit, $H_0=R^{\rm in}(0,r)$.
Using the hypergeometric solution of \eqref{eq:common-static-hypergeometric} and the spin-flip relation \eqref{eq:Routin} gives the two horizon limits:
\begin{equation}
\begin{aligned}
 \lim_{\omega\to0}R^{\rm in}(\omega,r)&=R^{\rm in}(0,r)
 =e^{im\Omega_{\rm H}C_{\rm H}}
 \left(\frac{x}{1+x}\right)^{-i\tau_0/2}
 {}_2F_1(-\ell,\ell+1;1-i\tau_0;-x),\\
 \lim_{\omega\to0}R^{\rm out}(\omega,r)&=R^{\rm in}(0,r)^*
 =e^{-im\Omega_{\rm H}C_{\rm H}}
 \left(\frac{x}{1+x}\right)^{i\tau_0/2}
 {}_2F_1(-\ell,\ell+1;1+i\tau_0;-x).
\end{aligned}
 \label{eq:scalar-static-in}
\end{equation}
Here, $C_{\rm H}$ is the finite part of the tortoise coordinate defined in \eqref{eq:CH-residue-normalization}, and for $s=0$ the spin flip reduces to ordinary complex conjugation at zero frequency.
The hypergeometric polynomial terminates at degree $\ell$.
Its highest coefficient yields $\mathcal A_0=\mathcal A_{\ell m}^{\rm stat}$, with
\begin{equation}
 R^{\rm in}(0,r)\sim\mathcal A_{\ell m}^{\rm stat}r^\ell,\qquad
 \mathcal A_{\ell m}^{\rm stat}
 =e^{im\Omega_{\rm H}C_{\rm H}}
 \frac{(2\ell)!}{\ell!\,(1-i\tau_0)_\ell\,d^\ell}\ne0.
 \label{eq:scalar-static-growing}
\end{equation}
This coefficient is nonzero because none of the factors in the Pochhammer symbol $(1-i\tau_0)_\ell$ vanishes for real $\tau_0$.
Thus, the horizon-normalized static solution has a nonzero growing part for either value of $ma$.

Second, for $s\ne0$ and $ma=0$, put $q=|s|\in\{1,2\}$.
The static indices are $\rho^{\rm in}=-s$ and $\rho^{\rm out}=0$, and substituting $H=x^\rho\sum_{p\ge0}c_{p}x^{p}$ into \eqref{eq:common-static-equation} gives
\begin{equation}
 p(p+2\rho+s)c_{p}+
 \{(\rho+p-1)(\rho+p+2s)-\ell(\ell+1)+s(s+1)\}c_{p-1}=0.
 \label{eq:resonant-static-recurrence}
\end{equation}
For the smaller index, $\rho=-q$ if $s=q$ and $\rho=0$ if $s=-q$, the denominator is $I(\rho+p)=p(p+2\rho+s)=p(p-q)$.
For $1\le p\le q$, the coefficient of $c_{p-1}$ is respectively $p(p-1)-\ell(\ell+1)$ or $(q-p)(q-p+1)-\ell(\ell+1)$, neither of which vanishes for $\ell\ge q$.
Eliminating $c_1,\ldots,c_{q-1}$ from \eqref{eq:resonant-static-recurrence}, with $c_0=1$, gives the obstruction $F_q$ in the resonant equation $I(\rho+q)c_q+F_qc_0=0$:
\begin{equation}
 F_q=\begin{cases}
 -\ell(\ell+1),&q=1,\\
 (\ell-1)\ell(\ell+1)(\ell+2),&q=2,
 \end{cases}
 \qquad \ell\ge q.
 \label{eq:zero-frequency-spin-obstruction}
\end{equation}
Here, $I(\rho+q)=q(q-q)=0$, whereas $F_q$ is nonzero for every allowed multipole.
This is an obstruction to a pure smaller-index series at exactly zero frequency.
To recover the limit of the frequency-dependent solution, we must instead extract its pole before setting $\omega=0$.
For $s=q$, the horizon waves in \eqref{eq:Rinasymp} and \eqref{eq:Routasymp} give the indices $-q-i\omega/(2\kappa_{\rm H})$ and $i\omega/(2\kappa_{\rm H})$, hence
\begin{equation}
 I(\rho^{\rm in}+p)=p(p+\rho^{\rm in}-\rho^{\rm out})
 =p\left(p-q-\frac{i\omega}{\kappa_{\rm H}}\right),\qquad
 I(\rho^{\rm in}+q)=-\frac{iq\omega}{\kappa_{\rm H}}.
 \label{eq:resonant-denominator-frequency}
\end{equation}
The resonant recurrence equation is $I(\rho^{\rm in}+q)\,c_q(\omega)+F_q(\omega)=0$, with all preceding coefficients regular.
Its residue is $-F_q/\partial_\omega I(\rho^{\rm in}+q)=-i\kappa_{\rm H}F_q/q$.
Taking the residue of the radial equation shows that the residue profile solves \eqref{eq:common-static-equation}; its series begins at $x^{-q+q}=1$, the larger horizon index.
The leading horizon factor $d^{-2q}$ from \eqref{eq:Rinasymp} fixes its normalization.
For $s=-q$, the ingoing denominators are instead $p(p+q)$ at zero frequency, so $R^{\rm in}$ is regular and has the larger index $q$.

Both profiles, $s=\pm q$ with $ma=0$, can therefore be expressed as
\begin{align}
 \lim_{\omega\to0}{}_{-q}R^{\rm in} =[x(1+x)]^q d^{2q} w_{\ell q}(x), \qquad
 \lim_{\omega\to0}\omega{}_{+q}R^{\rm in} =-\frac{i\kappa_{\rm H}F_q}{q}\,d^{-2q}w_{\ell q}(x),
 \label{eq:resonant-static-H}
\end{align}
with the same polynomial
\begin{equation}
 w_{\ell q}(x)={}_2F_1(q-\ell,\ell+q+1;q+1;-x).
 \label{eq:resonant-static-polynomial}
\end{equation}
Indeed, for negative spin, substituting $H_{-q}=\Delta^qw_{\ell q}$ into \eqref{eq:common-static-equation} gives the hypergeometric equation for $w_{\ell q}$; $w_{\ell q}(0)=1$ and $\Delta=x(1+x)d^2$ fix the unit ingoing amplitude.
For positive spin, $w_{\ell q}$ is the regular larger-index solution of the same static equation with $s=q$, multiplied by the residue coefficient just obtained.
This derives the required frequency pole and its normalization locally; Appendix~\ref{app:horizon-Frobenius} gives the general nonzero-frequency resonance construction.
Applying \eqref{eq:Routin} then gives the complementary outgoing limits,
\begin{equation}
 \lim_{\omega\to0}{}_{+q}R^{\rm out}=w_{\ell q},\qquad
 \lim_{\omega\to0}\omega\,{}_{-q}R^{\rm out}
 =\frac{i\kappa_{\rm H}F_q}{q}[x(1+x)]^q w_{\ell q}(x),
 \label{eq:resonant-out-limits}
\end{equation}
so the leading ingoing and outgoing profiles are proportional at $ma=0$.
The pole belongs to $R^{\rm in}$ for $s>0$ and to $R^{\rm out}$ for $s<0$, in accord with \eqref{eq:zero-frequency-eta}.

The polynomial $w_{\ell q}$ has degree $\ell-q$ and leading coefficient $t_{\ell q}=(2\ell)!q!/[(\ell+q)!\ell!]$.
The growing coefficients in \eqref{eq:common-static-profile} are therefore
\begin{equation}
 \mathcal A_{-q}=t_{\ell q}d^{q-\ell},\qquad
 \mathcal A_{+q}=-\frac{i\kappa_{\rm H}F_q}{q}\,t_{\ell q}d^{-\ell-q}.
 \label{eq:resonant-static-growing}
\end{equation}
Both are nonzero for every allowed multipole and fixed nonextremal background.
These resonant limits require $|\omega|\ll\kappa_{\rm H}$ at fixed exterior radius and fixed $ma=0$.
For example, the unenhanced $x^{-q}$ term of the positive-spin ingoing solution competes with its $\omega^{-1}$ term when $x^q$ is comparable to $|\omega|/\kappa_{\rm H}$.
Taking $\omega\to0$ first at nonzero $ma$ does not resolve this horizon pole, so no uniform simultaneous $ma\to0$ limit is implied.
Equations \eqref{eq:scalar-static-in}, \eqref{eq:resonant-static-H}, and \eqref{eq:resonant-out-limits} establish the orders of $R^{\rm in}$ and $R^{\rm out}$ in \eqref{eq:R-low-frequency-orders} for $s=0$ and for $s\ne0$, $ma=0$: only the horizon solution of smaller index acquires a pole.

\subsection{Far-region matching and asymptotic amplitudes}
\label{app:low-far}

The coefficients $\mathcal A_s$ in \eqref{eq:scalar-static-growing} and \eqref{eq:resonant-static-growing} describe the growing powers of the static profiles, whereas $B^{\rm inc/ref}$ multiply oscillatory waves.
To connect them, we solve the leading far-region equation at fixed $z=\omega r$ as $M\omega\to0$.
For both cases considered here, i.e., $s=0$ or $ma=0$, the leading equation obtained from \eqref{eq:Frob-polynomial-radial} by setting $r=z/\omega$ and retaining the order-unity terms is 
\begin{align}
 z^2 \frac{\dd^2 f}{\dd z^2}+2(s+1)z\frac{\dd f}{\dd z}+[z^2+2isz-\ell(\ell+1)+s(s+1)]f=0,
\end{align}
and its solution normalized to $f(z)\sim z^{\ell-s}$ at small $z$ is
\begin{align}
 f(z)=z^{\ell-s}e^{-iz}{}_1F_1(\ell-s+1;2\ell+2;2iz).
 \label{eq:resonant-far-regular}
\end{align}
Its large-$z$ expansion is $f\sim a_{\rm in}z^{-1}e^{-iz}+a_{\rm out}z^{-1-2s}e^{iz}$, with
\begin{equation}
 a_{\rm in}=\frac{\Gamma(2\ell+2)}{\Gamma(\ell+s+1)}(-2i)^{-\ell+s-1},\qquad
 a_{\rm out}=\frac{\Gamma(2\ell+2)}{\Gamma(\ell-s+1)}(2i)^{-\ell-s-1}.
 \label{eq:resonant-far-amplitudes}
\end{equation}
To select the separate outgoing and ingoing waves of \eqref{eq:resonant-far-regular}, substitute $f=z^{\ell-s}e^{\pm iz}u(t)$ with $t=\mp2iz$, with the upper and lower signs, respectively.
The equation for $u$ is Kummer's equation,
\begin{equation}
 t\frac{\dd^2u}{\dd t^2}+(2\ell+2-t)\frac{\dd u}{\dd t}-(\ell+1\pm s)u=0.
 \label{eq:far-wave-Kummer}
\end{equation}
Choosing $u=U(\ell+1\pm s,2\ell+2,t)$, whose large-$t$ behavior is $t^{-\ell-1\mp s}$ on the continued wave branch, leaves the single exponential $e^{\pm iz}$.
Multiplication by $(\mp2i)^{\ell+1\pm s}$ fixes its coefficient in $z$ to unity.
Converting to the unit amplitudes in $r$ prescribed by \eqref{eq:Rupasymp} and \eqref{eq:Rdownasymp}, up to the Coulomb phase discussed below, gives
\begin{align}
 R^{\rm up}&\sim\omega^{2s+1}(-2i)^{\ell+s+1}z^{\ell-s}e^{iz}U(\ell+s+1,2\ell+2,-2iz),\notag\\
 R^{\rm down}&\sim\omega(2i)^{\ell-s+1}z^{\ell-s}e^{-iz}U(\ell-s+1,2\ell+2,2iz).
 \label{eq:common-far-infinity-waves}
\end{align}
The powers of $\omega$ convert unit wave amplitudes in $z$ to those in $r$.
For $s=0$ these reduce to the elementary spherical-Hankel forms
\begin{equation}
 R^{\rm up}\sim i^{\ell+1}\omega h_\ell^{(1)}(\omega r),\qquad
 R^{\rm down}\sim(-i)^{\ell+1}\omega h_\ell^{(2)}(\omega r),
 \label{eq:scalar-far-waves}
\end{equation}
where $h_\ell^{(1,2)}=j_\ell\pm iy_\ell$.
Their large-$z$ limits, $h_\ell^{(1)}\sim(-i)^{\ell+1}e^{iz}/z$ and $h_\ell^{(2)}\sim i^{\ell+1}e^{-iz}/z$, explicitly check the scalar normalization.

The waves in \eqref{eq:common-far-infinity-waves} use $e^{\pm i\omega r}$, while the exact boundary conditions \eqref{eq:Rupasymp} and \eqref{eq:Rdownasymp} use $e^{\pm i\omega r_*}$.
From \eqref{eq:tortoise} their asymptotic phase ratio is
\begin{equation}
 e^{\pm i\omega(r_*-r)}\sim
 (2M\omega)^{\mp i\ve}(\omega r)^{\pm i\ve},
 \qquad r\to\infty,\quad\ve=2M\omega,
 \label{eq:scalar-Coulomb-phase}
\end{equation}
with the upper/lower sign for the outgoing/ingoing wave.
The factor $(\omega r)^{\pm i\ve}$ supplies the Coulomb logarithmic phase, while $(2M\omega)^{\mp i\ve}$ converts its normalization to the chosen tortoise coordinate, as in \eqref{eq:ICOC-nu}.
Both tend to unity at fixed nonzero $z$ on the chosen sheet as $\omega\to0$, leaving the leading matching coefficients unchanged.
This does not discard subleading $\omega\ln\omega$ terms or make the leading far equation uniform as $r\to\infty$ at nonzero frequency.

Let $R^{\rm dec}_s$ be the solution of \eqref{eq:common-static-equation} normalized by $R^{\rm dec}_s\sim r^{-\ell-s-1}$ at infinity.
Matching the small-$z$ expansions of \eqref{eq:common-far-infinity-waves} in $M\ll r\ll|\omega|^{-1}$ selects this decaying static solution and gives the fixed-radius limits
\begin{align}
 R^{\rm up}&\sim d_{\rm up}\omega^{s-\ell}R^{\rm dec}_s(r),&
 d_{\rm up}&=(-2i)^{s-\ell}\frac{\Gamma(2\ell+1)}{\Gamma(\ell+s+1)},\notag\\
 R^{\rm down}&\sim d_{\rm down}\omega^{-s-\ell}R^{\rm dec}_s(r),&
 d_{\rm down}&=(2i)^{-s-\ell}\frac{\Gamma(2\ell+1)}{\Gamma(\ell-s+1)}.
 \label{eq:resonant-infinity-limits}
\end{align}
The growing term of each far solution is subleading in this matching; propagation to a fixed exterior radius then uses the static radial equation.
For example, $r/M=|M\omega|^{-\alpha}$ with $0<\alpha<1$ makes both $M/r$ and $|\omega r|$ small.
For $ma=0$ the decaying solution has the explicit form
\begin{equation}
 R^{\rm dec}_s(r)=d^{-\ell-s-1}x^{-\ell-s-1}
 {}_2F_1(\ell+s+1,\ell+1;2\ell+2;-x^{-1}).
 \label{eq:resonant-static-decaying}
\end{equation}
In the scalar case the coefficients reduce to $d_{\rm up}=i^\ell(2\ell-1)!!$ and $d_{\rm down}=(-i)^\ell(2\ell-1)!!$, so
\begin{equation}
 \lim_{\omega\to0}\omega^\ell R^{\rm up}(\omega,r)=i^\ell(2\ell-1)!!R^{\rm dec}_0(r),\qquad
 \lim_{\omega\to0}\omega^\ell R^{\rm down}(\omega,r)=(-i)^\ell(2\ell-1)!!R^{\rm dec}_0(r).
 \label{eq:scalar-static-up-down}
\end{equation}
Here, $(-1)!!=1$ includes $\ell=0$.
The scalar static equation has real coefficients, so $R^{\rm dec}_0$ is real; the conjugate coefficients in \eqref{eq:scalar-static-up-down} and the pair \eqref{eq:scalar-static-in} satisfy the spin-flip relations \eqref{eq:Rdownup} and \eqref{eq:Routin}.

The amplitudes now follow from the same Wronskian calculation in both cases.
Evaluating \eqref{eq:radial-Wronskian-definition} on the growing and decaying powers gives
\begin{equation}
 W[H_s,R^{\rm dec}_s]=-(2\ell+1)\mathcal A_s.
 \label{eq:common-static-Wronskian}
\end{equation}
Insert \eqref{eq:common-static-profile} and \eqref{eq:resonant-infinity-limits} into $W[R^{\rm in},R^{\rm up}]=2i\omega B^{\rm inc}$ and $W[R^{\rm in},R^{\rm down}]=-2i\omega B^{\rm ref}$.
The identities 
\begin{equation}
a_{\rm in}=-(2\ell+1)d_{\rm up}/(2i), \qquad 
a_{\rm out}=(2\ell+1)d_{\rm down}/(2i) 
\end{equation}
then yield
\begin{equation}
 B^{\rm inc}\sim\mathcal A_s a_{\rm in}\omega^{s-\ell-1-\eta_s},\qquad
 B^{\rm ref}\sim\mathcal A_s a_{\rm out}\omega^{-s-\ell-1-\eta_s},
 \qquad(s=0\ \text{or}\ ma=0).
 \label{eq:resonant-B-leading}
\end{equation}
The coefficients in \eqref{eq:resonant-far-amplitudes} are nonzero for $\ell\ge|s|$.
Equivalently, matching the growing profile gives $R^{\rm in}\sim\mathcal A_s\omega^{s-\ell-\eta_s}f(\omega r)$ in the overlap.
The phases are fixed first at positive real frequency and then continued on the chosen low-frequency sheet.
For $s=0$, the amplitude formula becomes
\begin{equation}
 \lim_{\omega\to0}\omega^{\ell+1}B^{\rm inc}
 =\frac{i^{\ell+1}(2\ell+1)!!}{2}\mathcal A_{\ell m}^{\rm stat},\qquad
 \lim_{\omega\to0}\omega^{\ell+1}B^{\rm ref}
 =\frac{(-i)^{\ell+1}(2\ell+1)!!}{2}\mathcal A_{\ell m}^{\rm stat}.
 \label{eq:scalar-static-amplitudes}
\end{equation}
Thus, the scalar case has nonzero leading amplitudes for either value of $ma$, while the nonzero-spin horizon resonance changes both powers through $\eta_s$ without changing the infinity-normalized limits.

The limits \eqref{eq:resonant-infinity-limits} give the orders of $R^{\rm up}$ and $R^{\rm down}$ in \eqref{eq:R-low-frequency-orders} for $s=0$ and for $ma=0$.
For nonzero spin with $ma\ne0$, we use $R^{\rm up}=\order{\omega^{s-\ell}}$ from Paper~I, Eq.~(C20).
The horizon resonance thus changes the normalization of $R^{\rm in}$ or $R^{\rm out}$, not the power of $R^{\rm up}$.

Combining the nonresonant nonzero-spin powers with the scalar and resonant results \eqref{eq:resonant-B-leading}, whose coefficients are nonzero by \eqref{eq:scalar-static-growing}, \eqref{eq:resonant-static-growing}, and \eqref{eq:resonant-far-amplitudes}, the infinity amplitudes have the unified orders \eqref{eq:B-low-frequency-orders}.
For $s<0$, $ma=0$, the infinity-amplitude powers therefore retain their nonresonant values despite the pole of $R^{\rm out}$.
For $s>0$, $ma=0$, both powers decrease by one because the amplitudes refer to the pole-bearing $R^{\rm in}$.

\subsection{Horizon connection coefficients}
\label{app:low-connection}

For the transmission-normalized horizon amplitudes, the low-frequency order is determined most directly by the Wronskian identities \eqref{eq:Cup-Binc-relation} and \eqref{eq:Cref-Bref-relation}.
The denominator has a nonzero zero-frequency limit for $s\ne0$, whereas for $s=0$ it distinguishes $ma\ne0$ from $ma=0$.
The spin flip in $C^{\rm ref}$ changes $\eta_s$ to $\eta_{-s}$, giving the orders \eqref{eq:CupCref-zero-order} in all the cases considered.
These two horizon amplitudes consequently have different orders for nonzero spin at $ma=0$, although their orders agree in the generic case.

\subsection{Static Green's functions and their components}
\label{app:low-green}

The full kernel has a common finite limit because the horizon-normalization factor $\omega^{-\eta_s}$ cancels between $R^{\rm in}$ and $B^{\rm inc}$.
Substituting \eqref{eq:common-static-profile}, \eqref{eq:resonant-infinity-limits}, and \eqref{eq:resonant-B-leading} into \eqref{eq:Green}, and using $d_{\rm up}/(2ia_{\rm in})=-1/(2\ell+1)$, gives
\begin{equation}
 \lim_{\omega\to0}G(\omega;r,r')=
 -\frac{\Delta^s(r')H_s(r_<)R^{\rm dec}_s(r_>)}{(2\ell+1)\mathcal A_s}.
 \label{eq:resonant-static-Green}
\end{equation}
The nonzero $\mathcal A_s$ makes \eqref{eq:common-static-Wronskian} nonvanishing.
This static kernel is selected by the frequency-dependent horizon normalization; choosing a separate logarithmic solution of the exactly static equation would change that boundary condition.
For $s=0$, $H_0=R^{\rm in}(0,r)$ and $R^{\rm dec}_0$ give explicitly
\begin{equation}
 \lim_{\omega\to0}G(\omega;r,r')
 =-\frac{R^{\rm in}(0,r_<)R^{\rm dec}_0(r_>)}{(2\ell+1)\mathcal A_{\ell m}^{\rm stat}}, \qquad(s=0).
 \label{eq:scalar-static-Green}
\end{equation}
The two infinity components, $G^{\rm up}$ and $G^{\rm down}$, nevertheless have opposite leading divergent terms.
Indeed, \eqref{eq:resonant-B-leading} gives $B^{\rm ref}/B^{\rm inc}\sim(a_{\rm out}/a_{\rm in})\omega^{-2s}$, and $(a_{\rm out}/a_{\rm in})d_{\rm up}+d_{\rm down}=0$.
Together with \eqref{eq:resonant-infinity-limits} in \eqref{eq:Gupdown}, this gives opposite terms of order $\omega^{-2\ell-1}$, independently of $\eta_s$.
In the scalar case their coefficients are
\begin{equation}
 \lim_{\omega\to0}\omega^{2\ell+1}G^{\rm up}(\omega;r,r')
 =-\lim_{\omega\to0}\omega^{2\ell+1}G^{\rm down}(\omega;r,r')
 =-\frac{[(2\ell-1)!!]^2}{2i}R^{\rm dec}_0(r)R^{\rm dec}_0(r'),
 \qquad(s=0).
 \label{eq:scalar-static-up-down-sectors}
\end{equation}
This holds for either value of $ma$; the full-kernel limit \eqref{eq:resonant-static-Green} establishes finiteness of the sum, not only cancellation of its leading terms.

For $s=0$ and $ma\ne0$, the individual horizon sectors, $G^{\rm in}$ and $G^{\rm out}$, also have explicit finite limits.
Equation~\eqref{eq:scalar-static-amplitudes} gives $\sfconj{B}^{\rm ref}/B^{\rm inc}\to(\mathcal A_{\ell m}^{\rm stat})^*/\mathcal A_{\ell m}^{\rm stat}$, while \eqref{eq:scalar-static-in} supplies the two horizon solutions.
Using $(r_+^2+a^2)m\Omega_{\rm H}=ma$ in \eqref{eq:mathcalP}, we obtain directly from \eqref{eq:Ginout-2}
\begin{equation}
\begin{aligned}
 \lim_{\omega\to0}G^{\rm in}(\omega;r,r')
 &=\frac{(\mathcal A_{\ell m}^{\rm stat})^*}{\mathcal A_{\ell m}^{\rm stat}}
 \frac{R^{\rm in}(0,r_>)R^{\rm in}(0,r_<)}{2ima},\\
 \lim_{\omega\to0}G^{\rm out}(\omega;r,r')
 &=-\frac{R^{\rm in}(0,r_>)^*R^{\rm in}(0,r_<)}{2ima},
\end{aligned}
\qquad(s=0,\ ma\ne0).
 \label{eq:scalar-static-sector-finite}
\end{equation}
Their sum agrees with \eqref{eq:scalar-static-Green}; neither sector has a $1/\omega$ pole at fixed nonzero $ma$.
The limit $ma\to0$ cannot be substituted into the separate expressions \eqref{eq:scalar-static-sector-finite}.

For $s=0$ and $ma=0$, \eqref{eq:scalar-static-in} reduces to $P_\ell(1+2x)$, with $P_\ell$ the Legendre polynomial.
Although \eqref{eq:Ginout-2} then contains the explicit factor $1/\omega$, its two pole coefficients are opposite:
\begin{equation}
 \lim_{\omega\to0}\omega G^{\rm in}(r,r')
 =-\lim_{\omega\to0}\omega G^{\rm out}(r,r')
 =-\frac{P_\ell(1+2x(r))P_\ell(1+2x(r'))}{2i(r_+^2+a^2)},\qquad(s=0,\ ma=0).
 \label{eq:scalar-static-sector-poles}
\end{equation}
This establishes their cancellation directly, without inferring it from a time-domain picture.

For $s\ne0$ and $ma=0$, the same infinity-sector result applies: $G^{\rm up/down}=\order{\omega^{-2\ell-1}}$ with a finite sum, as follows from \eqref{eq:resonant-infinity-limits}--\eqref{eq:resonant-B-leading} and \eqref{eq:resonant-static-Green}.
These orders agree with Paper~I, Eqs.~(45)--(46); the present derivation includes the horizon resonance without assuming that both horizon solutions are regular.
For the horizon components $G^{\rm in}$ and $G^{\rm out}$, the horizon factor $\mathcal P$ in \eqref{eq:mathcalP} is finite and nonzero at the origin.
Equations~\eqref{eq:resonant-static-H} and \eqref{eq:resonant-out-limits} put a single $1/\omega$ factor in the product $R^{\rm out}(r_>)R^{\rm in}(r_<)$ entering $G^{\rm out}$ in \eqref{eq:Ginout-2}.
Since the full kernel has the finite limit \eqref{eq:resonant-static-Green}, $G^{\rm in}=G-G^{\rm out}$ has the opposite pole coefficient.
Thus, the horizon components have cancelling simple poles in both scalar and nonzero-spin cases at $ma=0$, although the scalar pole originates in $\mathcal P$ and the nonzero-spin pole in a horizon solution.
Together with the nonresonant case of Paper~I, these limits establish \eqref{eq:G-up-down-out-in-zero-frequency} and \eqref{eq:G-full-zero-frequency}.

Direct numerical MST evaluations independently check the complex amplitude coefficients in \eqref{eq:scalar-static-amplitudes} and the limits \eqref{eq:scalar-static-in} and \eqref{eq:scalar-static-up-down}, including $\ell=0$, axisymmetric Kerr modes, both signs of $m$, and Schwarzschild modes.
The differences decrease as $\omega$ approaches zero; these finite-frequency differences are asymptotic corrections, not an error estimate for the exact MST calculation.

\subsection{Low-frequency expansion of the MST coefficients}
\label{app:low-mst}

Finally, we remark on the low-frequency behavior of the MST coefficients of Appendix~\ref{app:mst}, which the derivations above do not use.
The renormalized angular momentum $\nu$ satisfies
\be \label{eq:nu_w=0} \nu=\ell+\order{\ve^2}. \ee
From the recurrence relation~\eqref{eq:anu_rec}, we obtain the low-frequency scaling of $a_n$ as
\be a_n^\nu=\tilde\alpha_n\,\ve^{|n|}+ \order{\ve^{|n|+1}}, \ee
where the leading coefficient is given by~\cite{Motohashi:2026mbn}
\begin{align}
\tilde{\alpha}_n
= \begin{cases} 
\displaystyle \left(\frac{i\kappa}{2}\right)^n
\frac{(\ell+1-s)_n^2
\left(\ell+1+\frac{i m\chi}{\kappa}\right)_n}
{n!\,(\ell+1)_n\,(2\ell+2)_n\left(\ell+\frac12\right)_n},
& (n\ge 0), \\
\displaystyle \left(\frac{i\kappa}{2}\right)^{|n|}
\frac{(-\ell-s)_{|n|}^2
\left(-\ell+\frac{i m\chi}{\kappa}\right)_{|n|}}
{|n|!\,(-\ell)_{|n|}\,(-2\ell)_{|n|}\left(-\ell-\frac12\right)_{|n|}},
& (n\le -1).
\end{cases}
\label{eq:alpha_n_closed}
\end{align}

The leading formula \eqref{eq:alpha_n_closed} is sufficient for ordinary fixed-index power counting, but it is nonuniform in the resonant negative-index sector.
If one sets $\nu=\ell$ before taking the low-frequency limit, some Pochhammer factors in the negative-$n$ coefficients become singular or degenerate for $n\le -\ell-1$.
Therefore, we do not assign separate low-frequency orders to the raw MST normalization factors $A_-^\nu$, $\bar C^\mathrm{trans}$, or $\bar R^\mathrm{up}$ in this work.
Their uniform analytic treatment requires a resonant-sector expansion that is not needed for the normalized quantities entering the Green's function.

\section{Regge--Wheeler MST formalism}
\label{app:RWmst}

In this appendix, we summarize the horizon decomposition of the Regge--Wheeler (RW) MST solution in a form parallel to Appendix~\ref{app:mst}.  
The purpose is to compare the Matsubara pole structure of the canonical RW variable with that of the Teukolsky radial variable.  
Appendix~D of Paper~I identified the Matsubara frequencies of the RW ingoing solution and its amplitudes at infinity, and the low-frequency orders, in the RW MST formalism; here we add the horizon amplitudes of the RW ``up'' solution.  
We use the Schwarzschild notation of Refs.~\cite{Mano:1996mf,Casals:2012ng},
\begin{align}
\ve=2M\omega,
\qquad
\kappa_\mathrm{H}=\frac{1}{4M},
\qquad
\ve=\frac{\omega}{2\kappa_\mathrm{H}}.
\end{align}
We use the RW series to obtain the horizon amplitudes, identify their unshifted Matsubara lattice, and then examine the Wronskian and zero-frequency limit.

For definiteness, we denote by $\sigma$ the spin parameter entering the RW potential~\cite{Regge:1957td},
\begin{align}
\left[\frac{\dd^2}{\dd r_*^2}+\omega^2
-f\left(\frac{\ell(\ell+1)}{r^2}+\frac{2M(1-\sigma^2)}{r^3}\right)
\right]X=0,
\qquad
f=1-\frac{2M}{r}.
\end{align}
For gravitational perturbations, $\sigma=2$.
The canonical RW horizon waves are simply $e^{\mp i\omega r_*}$; there is no spin-weight prefactor analogous to $\Delta^{-s}$ in the Teukolsky radial function.

We denote by barred quantities the MST normalization before imposing unit transmission.  Thus
\begin{align}
\bar X^\mathrm{in}
&\to
\begin{cases}
\bar B^\mathrm{trans}_\mathrm{RW} e^{-i\omega r_*}, & r\to2M,\\
\bar B^\mathrm{ref}_\mathrm{RW} e^{i\omega r_*}
+\bar B^\mathrm{inc}_\mathrm{RW} e^{-i\omega r_*}, & r\to\infty,
\end{cases}
\\
\bar X^\mathrm{up}
&\to
\begin{cases}
\bar C^\mathrm{up}_\mathrm{RW} e^{i\omega r_*}
+\bar C^\mathrm{ref}_\mathrm{RW} e^{-i\omega r_*}, & r\to2M,\\
\bar C^\mathrm{trans}_\mathrm{RW}e^{i\omega r_*}, & r\to\infty.
\end{cases}
\label{eq:RW-barred-asymp}
\end{align}
The unbarred solutions and amplitudes are normalized to unit transmission at the horizon or infinity, as in \eqref{eq:Rin-norm} and \eqref{eq:Rup-norm}:
\begin{align}
 X^{\rm in}(r)&=\frac{\bar X^{\rm in}(r)}{\bar B^{\rm trans}_{\rm RW}}, &
 B^{\rm inc}_{\rm RW}&=\frac{\bar B^{\rm inc}_{\rm RW}}{\bar B^{\rm trans}_{\rm RW}}, &
 B^{\rm ref}_{\rm RW}&=\frac{\bar B^{\rm ref}_{\rm RW}}{\bar B^{\rm trans}_{\rm RW}},
 \label{eq:RW-Xin-norm}\\
 X^{\rm up}(r)&=\frac{\bar X^{\rm up}(r)}{\bar C^{\rm trans}_{\rm RW}}, &
 C^{\rm up}_{\rm RW}&=\frac{\bar C^{\rm up}_{\rm RW}}{\bar C^{\rm trans}_{\rm RW}}, &
 C^{\rm ref}_{\rm RW}&=\frac{\bar C^{\rm ref}_{\rm RW}}{\bar C^{\rm trans}_{\rm RW}}.
 \label{eq:RW-Xup-norm}
\end{align}
In particular, $X^{\rm in}\sim e^{-i\omega r_*}$ at the horizon and $X^{\rm up}\sim e^{i\omega r_*}$ at infinity.
The unit horizon-outgoing solution and unit infinity-ingoing solution are given by
\begin{align}
X^{\rm out}(\omega,r)=[X^{\rm in}(\omega^*,r)]^*,\qquad 
X^{\rm down}(\omega,r)=[X^{\rm up}(\omega^*,r)]^*.
\end{align}
These physical solutions are distinct from the MST basis elements $X_0^\nu$ and $X_C^\nu$ introduced below.

The RW MST formalism introduces two hypergeometric-type solutions $X_0^\nu$, $X_0^{-\nu-1}$ and two Coulomb-type solutions $X_C^\nu$, $X_C^{-\nu-1}$.  Their explicit series representations, recurrence relation, and the full matching coefficient are given in Refs.~\cite{Mano:1996mf,Casals:2012ng}.
We begin with the connection relation
\begin{align}
X_0^\nu=K_\nu^\mathrm{RW}X_C^\nu,
\qquad
X_0^{-\nu-1}=K_{-\nu-1}^\mathrm{RW}X_C^{-\nu-1}.
\label{eq:RW-K-connection}
\end{align}
As in the Teukolsky case, $\nu$ and $-\nu-1$ label MST series representations with their corresponding minimal-solution coefficients, rather than physical boundary conditions.

For the explicit series and amplitudes below we specialize to gravitational perturbations, $\sigma=2$; the local horizon-index argument also applies to the other RW potentials.
We fix the unrescaled series normalization of Ref.~\cite{Mano:1996mf}, Eqs.~(2.16) and (3.6).
Write $x_{\rm RW}=(r-2M)/(2M)$ and $z=\omega r=\ve(1+x_{\rm RW})$.
To distinguish the RW recurrence coefficients from the Teukolsky coefficients of Appendix~\ref{app:mst}, denote them by $b_n^\nu$, with $b_0^\nu=1$.
Then
\begin{align}
X_0^\nu
 &=e^{-i\ve(1+x_{\rm RW})}x_{\rm RW}^{-i\ve}
 (1+x_{\rm RW})^{\nu+1+i\ve}
 \sum_{n=-\infty}^{\infty}b_n^\nu
 \frac{\Gamma(-n-\nu-2-i\ve)\Gamma(2n+2\nu+1)}{\Gamma(n+\nu+3-i\ve)}
 (1+x_{\rm RW})^n\notag\\
 &\qquad\times{}_2F_1\left(-n-\nu-2-i\ve,-n-\nu+2-i\ve;-2n-2\nu;\frac1{1+x_{\rm RW}}\right),
 \label{eq:RW-X0-series}\\
X_C^\nu
 &=\left(1-\frac{\ve}{z}\right)^{-i\ve}
 \sum_{n=-\infty}^{\infty}i^n
 \frac{\Gamma(n+\nu-1-i\ve)\Gamma(n+\nu+1-i\ve)}
 {\Gamma(n+\nu+1+i\ve)\Gamma(n+\nu+3+i\ve)}b_n^\nu F_{n+\nu}(z),
 \label{eq:RW-XC-series}\\
F_q(z)&=e^{-iz}(2z)^qz\frac{\Gamma(q+1+i\ve)}{\Gamma(2q+2)}
 {}_1F_1(q+1+i\ve;2q+2;2iz).
\end{align}
The minimal sequence satisfies $\alpha_{n,\rm RW}^\nu b_{n+1}^\nu+\beta_{n,\rm RW}^\nu b_n^\nu+\gamma_{n,\rm RW}^\nu b_{n-1}^\nu=0$, where
\begin{align}
\alpha_{n,\rm RW}^\nu&=-\frac{i\ve(n+\nu-1+i\ve)(n+\nu-1-i\ve)(n+\nu+1-i\ve)}{(n+\nu+1)(2n+2\nu+3)},\notag\\
\beta_{n,\rm RW}^\nu&=(n+\nu)(n+\nu+1)-\ell(\ell+1)+2\ve^2+\frac{\ve^2(4+\ve^2)}{(n+\nu)(n+\nu+1)},\notag\\
\gamma_{n,\rm RW}^\nu&=\frac{i\ve(n+\nu+2+i\ve)(n+\nu+2-i\ve)(n+\nu+i\ve)}{(n+\nu)(2n+2\nu-1)}.
\label{eq:RW-recurrence}
\end{align}
Thus, $b_{-n}^{-\nu-1}=b_n^\nu$ in this normalization.
Comparing equal powers in \eqref{eq:RW-X0-series} and \eqref{eq:RW-XC-series} gives the full matching coefficient [Ref.~\cite{Mano:1996mf}, Eq.~(4.2)],
\begin{align}
K_\nu^{\rm RW}
 &=-\frac{\pi i^{\mathsf N}2^{-\nu-\mathsf N}\ve^{-\nu-\mathsf N-1}}
 {\sin\pi(\nu+i\ve)\Gamma(\mathsf N+\nu+1+i\ve)\Gamma(\mathsf N+\nu-1+i\ve)\Gamma(\mathsf N+\nu+3+i\ve)}
 \frac{\mathcal S_{K,+}^\nu}{\mathcal S_{K,-}^\nu},
 \label{eq:RW-K-explicit}\\
\mathcal S_{K,+}^\nu
 &=\sum_{n=\mathsf N}^{\infty}
 \frac{\Gamma(n+\nu-1+i\ve)\Gamma(n+\mathsf N+2\nu+1)}{(n-\mathsf N)!\Gamma(n+\nu+3-i\ve)}b_n^\nu,\notag\\
\mathcal S_{K,-}^\nu
 &=\sum_{n=-\infty}^{\mathsf N}
 \frac{\Gamma(n+\nu-1-i\ve)\Gamma(n+\nu+1-i\ve)b_n^\nu}
 {\Gamma(n+\nu+1+i\ve)\Gamma(n+\nu+3+i\ve)(\mathsf N-n)!\Gamma(n+\mathsf N+2\nu+2)}.
\end{align}
Here, $\mathsf N$ is an arbitrary matching integer; the complete result is independent of $\mathsf N$.
At a singular value of the MST parameters, the behavior of $K_\nu^{\rm RW}$ must be determined from the complete expression \eqref{eq:RW-K-explicit}, including both sums; it cannot be inferred from an isolated gamma factor.

We define the infinity connection coefficients of the Coulomb solutions \eqref{eq:RW-XC-series} by
\begin{equation}
\begin{pmatrix}X_C^\nu\\X_C^{-\nu-1}\end{pmatrix}
\to
\begin{pmatrix}
 \mathcal I_{C,\rm RW}^\nu & \mathcal O_{C,\rm RW}^\nu\\
 \mathcal I_{C,\rm RW}^{-\nu-1} & \mathcal O_{C,\rm RW}^{-\nu-1}
\end{pmatrix}
\begin{pmatrix}e^{-i\omega r_*}\\e^{i\omega r_*}\end{pmatrix},
\qquad r\to\infty.
\label{eq:RW-XC-infinity-asymp}
\end{equation}
As in Appendix~\ref{app:mst}, we take $\Re\omega>0$ with principal branches and continue analytically in $\omega$; for $\Re\omega<0$, the decomposition of ${}_1F_1$ below changes the phases $e^{\pm i\pi(\nu+1)/2}$, whereas the sine ratios in \eqref{eq:RW-ICOC-ratios} are unchanged.
Expanding ${}_1F_1$ into its two Tricomi functions and using $\omega r_*=z+\ve\ln(z/\ve-1)$ yields
\begin{align}
\mathcal I_{C,\rm RW}^\nu
 &=2^{-1-i\ve}e^{-\pi\ve/2+i\pi(\nu+1)/2}\ve^{-i\ve}
 \sum_{n=-\infty}^{\infty}(-1)^n
 \frac{\Gamma(n+\nu-1-i\ve)}{\Gamma(n+\nu+3+i\ve)}b_n^\nu,\notag\\
\mathcal O_{C,\rm RW}^\nu
 &=2^{-1+i\ve}e^{-\pi\ve/2-i\pi(\nu+1)/2}\ve^{i\ve}
 \sum_{n=-\infty}^{\infty}
 \frac{\Gamma(n+\nu-1-i\ve)\Gamma(n+\nu+1-i\ve)}
 {\Gamma(n+\nu+1+i\ve)\Gamma(n+\nu+3+i\ve)}b_n^\nu.
 \label{eq:RW-ICOC-explicit}
\end{align}
The partner coefficients are obtained by $\nu\to-\nu-1$.
Relabeling $n\to-n$ and applying the gamma reflection identity gives, specifically for the unrescaled series \eqref{eq:RW-XC-series},
\begin{align}
\frac{\mathcal I_{C,\rm RW}^{-\nu-1}}{\mathcal I_{C,\rm RW}^\nu}
 &=-i e^{-i\pi\nu}\frac{\sin\pi(\nu-i\ve)}{\sin\pi(\nu+i\ve)}, &
\frac{\mathcal O_{C,\rm RW}^{-\nu-1}}{\mathcal O_{C,\rm RW}^\nu}
 &=i e^{i\pi\nu}\left[\frac{\sin\pi(\nu-i\ve)}{\sin\pi(\nu+i\ve)}\right]^2.
 \label{eq:RW-ICOC-ratios}
\end{align}
A rescaling of either Coulomb series changes these ratios and inversely rescales its $K_\nu^{\rm RW}$; the two conventions must not be mixed.\footnote{Reference~\cite{Mano:1996mf} denotes the incoming and outgoing parts of $X_C^\nu$ by $X_{C-}^\nu$ and $X_{C+}^\nu$ [its Eqs.~(3.7), (3.9), and (3.10)], so that $\mathcal I_{C,\rm RW}^\nu$ and $\mathcal O_{C,\rm RW}^\nu$ are their amplitudes at infinity. With $\zeta_\nu\coloneqq\sin\pi(\nu-i\ve)/\sin\pi(\nu+i\ve)$, continuing the series (3.6) of Ref.~\cite{Mano:1996mf} to $-\nu-1$ gives $X_C^{-\nu-1}=-ie^{-i\pi\nu}\zeta_\nu X_{C-}^\nu+ie^{i\pi\nu}\zeta_\nu^2X_{C+}^\nu$, which is \eqref{eq:RW-ICOC-ratios}. Equation~(3.8) of Ref.~\cite{Mano:1996mf} has instead the coefficients $ie^{-i\pi(\nu+1)}\zeta_\nu^{-1}$ and $-ie^{i\pi(\nu+1)}$, i.e., both coefficients divided by $\zeta_\nu^2$. This is not a difference of convention: the sine ratios follow from the gamma reflection identity alone, independently of the branches of the confluent hypergeometric functions, and Eq.~(3.8) is inconsistent with Eq.~(3.6) and with $K_{-\nu-1}$ given by Eq.~(4.2) at $-\nu-1$ of Ref.~\cite{Mano:1996mf}. We therefore regard Eq.~(3.8) as a misprint. Equations~(4.3), (4.5), (4.6), and (4.8) of Ref.~\cite{Mano:1996mf} use Eq.~(3.8); they agree with ours after $K_{-\nu-1}\to\zeta_\nu^2K_{-\nu-1}$. In addition, the sums in its Eqs.~(4.5) and (4.6) should be those of its Eqs.~(6.11) and (6.12), which coincide with the sums in \eqref{eq:RW-ICOC-explicit}, and the right-hand side of its Eq.~(4.8) equals $X_{C+}^\nu$, without the gamma-function prefactor in its definition of $X_{\rm up}^\nu$. Our amplitudes refer to $e^{\mp i\omega r_*}$ rather than $e^{\mp iz}z^{\mp i\ve}$, which gives the factors $\ve^{\mp i\ve}$ in \eqref{eq:RW-ICOC-explicit}. We have checked \eqref{eq:RW-ICOC-ratios} and these corrections numerically, by evaluating both sides at finite $z$ and by flux conservation at real $\omega$.}

In this fixed series normalization, cancelling the incoming coefficient in \eqref{eq:RW-ICOC-ratios} gives
\begin{align}
\bar X^\mathrm{up}
&=
\mathcal N_\mathrm{RW}
\frac{\sin\pi(\nu+i\ve)}{\sin\pi(\nu-i\ve)}
\left[
\frac{X_0^\nu}{K_\nu^\mathrm{RW}}
-i e^{i\pi\nu}\frac{\sin\pi(\nu+i\ve)}{\sin\pi(\nu-i\ve)}
\frac{X_0^{-\nu-1}}{K_{-\nu-1}^\mathrm{RW}}
\right],
\label{eq:RW-Xup-MST}
\\
\mathcal N_\mathrm{RW}
&\coloneqq 
\left[
 e^{2i\pi\nu}
 +\frac{\sin\pi(\nu+i\ve)}{\sin\pi(\nu-i\ve)}
\right]^{-1}.
\end{align}
In the normalization \eqref{eq:RW-XC-series}, \eqref{eq:RW-ICOC-ratios} makes the incoming coefficient vanish and the outgoing coefficient equal to $\mathcal O_{C,\rm RW}^\nu$.
Thus, $\bar C^{\rm trans}_{\rm RW}=\mathcal O_{C,\rm RW}^\nu$, with no unspecified overall factor.

Near the horizon, we define the RW horizon connection coefficients by
\begin{align}
\begin{pmatrix}
X_0^\nu\\
X_0^{-\nu-1}
\end{pmatrix}
\to
\begin{pmatrix}
\mathcal I_{H,\mathrm{RW}}^\nu & \mathcal O_{H,\mathrm{RW}}^\nu\\
\mathcal I_{H,\mathrm{RW}}^{-\nu-1} & \mathcal O_{H,\mathrm{RW}}^{-\nu-1}
\end{pmatrix}
\begin{pmatrix}
e^{-i\omega r_*}\\
e^{i\omega r_*}
\end{pmatrix},
\qquad r\to2M .
\label{eq:RW-X0-horizon-asymp}
\end{align}
The horizon coefficients follow by continuing the hypergeometric function in \eqref{eq:RW-X0-series} from $t=(1+x_{\rm RW})^{-1}$ to $t=1$.
For its parameters $a=-q-2-i\ve$, $b=-q+2-i\ve$, and $c=-2q$, with $q\coloneqq n+\nu$, one has $c-a-b=2i\ve$.
The two connection terms have coefficients $\Gamma(c)\Gamma(c-a-b)/[\Gamma(c-a)\Gamma(c-b)]$ and $\Gamma(c)\Gamma(a+b-c)/[\Gamma(a)\Gamma(b)]$, multiplying $1$ and $(1-t)^{2i\ve}$, respectively.
Since $1-t=x_{\rm RW}/(1+x_{\rm RW})$ and $e^{\mp i\omega r_*}\sim e^{\mp i\ve}x_{\rm RW}^{\mp i\ve}$, this gives the absolute amplitudes
\begin{align}
\mathcal I_{H,\rm RW}^\nu
 &=\sum_{n=-\infty}^{\infty}
 \frac{\Gamma(-n-\nu-2-i\ve)\Gamma(2n+2\nu+1)\Gamma(-2n-2\nu)\Gamma(2i\ve)}
 {\Gamma(n+\nu+3-i\ve)\Gamma(-n-\nu+2+i\ve)\Gamma(-n-\nu-2+i\ve)}b_n^\nu,\notag\\
\mathcal O_{H,\rm RW}^\nu
 &=e^{-2i\ve}\sum_{n=-\infty}^{\infty}
 \frac{\Gamma(2n+2\nu+1)\Gamma(-2n-2\nu)\Gamma(-2i\ve)}
 {\Gamma(n+\nu+3-i\ve)\Gamma(-n-\nu+2-i\ve)}b_n^\nu.
 \label{eq:RW-IH-OH-explicit}
\end{align}
These formulas first hold for nonresonant parameters; at a degeneracy of the MST representation the complete combinations are continued before taking the limit.
One must not infer the pole structure from a single gamma factor while assuming that the remaining sum is regular.
As an independent characterization, if $X^{\rm in/out}$ are unit horizon waves and $W_*[u,v]\coloneqq u\,\dd v/\dd r_*-v\,\dd u/\dd r_*$ is the canonical $r_*$ Wronskian (with no additional power of $\Delta$), then
\begin{align}
 \mathcal I_{H,\rm RW}^\nu=\frac{W_*[X_0^\nu,X^{\rm out}]}{2i\omega}, \qquad
 \mathcal O_{H,\rm RW}^\nu=\frac{W_*[X^{\rm in},X_0^\nu]}{2i\omega},\qquad(\omega\ne0).
 \label{eq:RW-IH-OH-Wronskians}
\end{align}
This follows by inserting \eqref{eq:RW-X0-horizon-asymp} and using $W_*[X^{\rm in},X^{\rm out}]=2i\omega$.
The partner ratios can also be obtained directly from \eqref{eq:RW-IH-OH-explicit} by replacing $\nu\to-\nu-1$, relabeling $n\to-n$, and using $b_{-n}^{-\nu-1}=b_n^\nu$ and the gamma reflection identity:
\begin{equation}
 \frac{\mathcal I_{H,\rm RW}^{-\nu-1}}{\mathcal I_{H,\rm RW}^{\nu}}
 =-\left[\frac{\sin\pi(\nu+i\ve)}{\sin\pi(\nu-i\ve)}\right]^2,
 \qquad
 \frac{\mathcal O_{H,\rm RW}^{-\nu-1}}{\mathcal O_{H,\rm RW}^{\nu}}=-1.
 \label{eq:RW-IH-OH-ratios}
\end{equation}
At a zero of a denominator, these identities are understood in cross-multiplied form and by continuation of the complete solutions.
In particular, the second identity cancels the horizon-outgoing component of $X_0^\nu+X_0^{-\nu-1}$.

Substituting \eqref{eq:RW-X0-horizon-asymp} into \eqref{eq:RW-Xup-MST} gives
\begin{align}
\bar X^\mathrm{up}
\to
\bar C^\mathrm{ref}_\mathrm{RW}e^{-i\omega r_*}
+\bar C^\mathrm{up}_\mathrm{RW}e^{i\omega r_*},
\qquad r\to2M,
\end{align}
with
\begin{align}
\bar C^\mathrm{up}_\mathrm{RW}
&=
\mathcal N_\mathrm{RW}
\frac{\sin\pi(\nu+i\ve)}{\sin\pi(\nu-i\ve)}
\left[
\frac{\mathcal O_{H,\mathrm{RW}}^\nu}{K_\nu^\mathrm{RW}}
-i e^{i\pi\nu}\frac{\sin\pi(\nu+i\ve)}{\sin\pi(\nu-i\ve)}
\frac{\mathcal O_{H,\mathrm{RW}}^{-\nu-1}}{K_{-\nu-1}^\mathrm{RW}}
\right],
\\
\bar C^\mathrm{ref}_\mathrm{RW}
&=
\mathcal N_\mathrm{RW}
\frac{\sin\pi(\nu+i\ve)}{\sin\pi(\nu-i\ve)}
\left[
\frac{\mathcal I_{H,\mathrm{RW}}^\nu}{K_\nu^\mathrm{RW}}
-i e^{i\pi\nu}\frac{\sin\pi(\nu+i\ve)}{\sin\pi(\nu-i\ve)}
\frac{\mathcal I_{H,\mathrm{RW}}^{-\nu-1}}{K_{-\nu-1}^\mathrm{RW}}
\right].
\label{eq:RW-CupCref-bar}
\end{align}
These equations are the RW analogs of the Teukolsky expressions for $\bar C^\mathrm{up}$ and $\bar C^\mathrm{ref}$ in Appendix~\ref{app:mst}.  They show explicitly that the horizon-outgoing coefficient is controlled by $\mathcal O_{H,\mathrm{RW}}$, whereas the horizon-ingoing coefficient is controlled by $\mathcal I_{H,\mathrm{RW}}$.

We now read off the pole structure.  The RW hypergeometric connection factors involve $1\mp2i\ve$, rather than the Teukolsky-shifted parameters $1\mp s\mp2i\ve_+$.  
Hence, the local RW Matsubara sequences are the unshifted sequences \eqref{eq:RW-MM}, or equivalently $\ve_{j,\pm}=\pm i(j+1)/2$.
The zero-frequency point is excluded from these sequences and is treated separately.
These sequences follow from the local index-difference criterion of Sec.~\ref{sec:TeukolskyRW}, around \eqref{eq:Matsubara-Frobenius-resonance}: with $x_{\rm RW}=(r-2M)/(2M)$ and the indices $\rho^{\rm in/out}_{\rm RW}=\mp i\ve$ of \eqref{eq:RW-local-indices}, the Frobenius denominators $I_{\rm RW}(\rho^{\rm in/out}_{\rm RW}+p)=p(p\mp2i\ve)$, with $I_{\rm RW}(\rho)=(\rho-\rho^{\rm in}_{\rm RW})(\rho-\rho^{\rm out}_{\rm RW})$, vanish at these frequencies, and, as for the Teukolsky recurrence in Appendix~\ref{app:horizon-Frobenius}, a vanishing denominator gives a pole only if the numerator of the recurrence is nonzero.
Equivalently, the gravitational hypergeometric series in Ref.~\cite{Mano:1996mf}, Eq.~(2.4), has third parameter $1-2i\ve$, and the outgoing series in its Eq.~(2.20) has $1+2i\ve$.
The RW spin parameter enters other series parameters and coefficients, but does not shift these horizon indices.

Thus, the canonical RW variable has the unshifted Matsubara sequences \eqref{eq:RW-MM}, while the spin-shifted Teukolsky Matsubara sequences arise from the spin-dependent Frobenius index of the Teukolsky radial variable.
For example, in the gravitational Schwarzschild comparison, $\omega=-2i\kappa_\mathrm{H}$ belongs to the lower RW sequence, but to neither Teukolsky sequence for $s=-2$; it is instead the Teukolsky central Matsubara frequency $\omega_s$.

The pole at the Teukolsky central frequency $\omega_s$ also has no nonzero RW counterpart.
Indeed, for the transmission-normalized RW solutions, the Wronskian evaluated at infinity and at the horizon gives $2i\omega B^\mathrm{inc}_\mathrm{RW} = 2i\omega C^\mathrm{up}_\mathrm{RW}$, and hence
\begin{align}
C^\mathrm{up}_\mathrm{RW}=B^\mathrm{inc}_\mathrm{RW}
\qquad (\omega\ne0).
\label{eq:RW-Wronskian-relation}
\end{align}
The common factor $2i\omega$ is the Wronskian of the canonical horizon waves $e^{-i\omega r_*}$ and $e^{i\omega r_*}$.
Unlike the Teukolsky horizon Wronskian, it contains no factor of the form $\omega-\omega_s$.
Therefore, the RW decomposition has no additional nonzero sectoral pole analogous to $\omega_s=m\Omega_\mathrm{H}+is\kappa_\mathrm{H}$.  The only special point associated with the RW horizon Wronskian is $\omega=0$, which is the central frequency of the unshifted RW lattice.

At zero frequency, the above Wronskian identity cannot be divided by $2i\omega$ and the usual low-frequency matching has to be taken separately.  
The RW MST matching coefficients have the standard small-frequency behavior
\begin{align}
K_\nu^\mathrm{RW}=\order{\omega^{-\ell-1}},
\qquad
K_{-\nu-1}^\mathrm{RW}=\order{\omega^{\ell-1}},
\qquad
\omega\to0,
\label{eq:RW-Knu-lowfreq}
\end{align}
for a fixed matching integer and gravitational modes $\ell\ge2$.
The first order in \eqref{eq:RW-Knu-lowfreq} is $\order{\omega^{-\ell-1}}$, as follows from the RW MST matching formula~\cite{Mano:1996mf}; these orders are stated following Eq.~(6.9) of Ref.~\cite{Mano:1996mf}.
The precise order of a barred coefficient depends on the overall MST normalization chosen for $\bar X^\mathrm{up}$ and on $\bar C^\mathrm{trans}_\mathrm{RW}$, but the full transmission-normalized RW Green's function is regular at fixed finite radii after the standard cancellation between the connection coefficient and the common Green-function prefactor.
Its horizon sectors need not be regular separately: at $\omega=0$, the unit horizon solutions coalesce into the same static solution, while their Wronskian $2i\omega$ vanishes.
The in/out product divided by this Wronskian therefore has a simple pole with residue proportional to $X_{\rm static}(r_{\rm o})X_{\rm static}(r_{\rm s})$.
The opposite pole in the other sector cancels in the full kernel, just as for the scalar Teukolsky horizon decomposition.
This zero-frequency point is therefore distinct from the nonzero Matsubara sequences and from the sectoral pole at the Teukolsky central frequency.

\section{Symmetries and the real-frequency point}
\label{app:excitation-symmetries}

Symmetries of the radial Teukolsky equation relate the excitation factors with opposite $m$ and with opposite $s$.
In this appendix, we derive the two relations \eqref{eq:mm-excitation-conj} and \eqref{eq:mm-excitation-TS} of Sec.~\ref{sec:excitation-spin}, which hold in the same form for the QNM excitation factors \eqref{eq:qnm-excitation-factor}: the first relates the QNM of $(\ell,m)$ at $\omega_{\ell mn}$ to the QNM of $(\ell,-m)$ at $-\omega_{\ell mn}^*$, and the second relates the QNMs of spin weights $\pm|s|$, which have the same frequencies.
We also derive the divergence of the excitation factor at the real frequency $\omega_0=m\Omega_{\rm H}$ in the Schwarzschild limit, noted in Sec.~\ref{sec:excitation-spin}.

\subsection{Opposite azimuthal number}
\label{app:symmetry-m}

Complex conjugation of the radial equation maps $(\omega,m)$ to $(-\omega^*,-m)$ and the Matsubara frequencies of $m$ to those of $-m$ with the same $n$.
With the angular sheets paired accordingly, and with the amplitudes at $\Re\omega<0$ defined along the complex-conjugate paths in the $r$ plane, the excitation factors for $(\ell,-m)$ are the complex conjugates of those for $(\ell,m)$, which is \eqref{eq:mm-excitation-conj}.
The limits $a\to0^+$ for $m=-2$, taken from $\Re\omega<0$, are thus the complex conjugates of those shown in Fig.~\ref{fig:mm-excitation-plane}.
At $a=0$, where the radial equation does not depend on $m$, the excitation factors with $n\ge1$ therefore have two values, one for each side of the imaginary axis, as described in Sec.~\ref{sec:excitation-spin}.
The same holds for $m=0$ at every spin, for $n>0$; there, \eqref{eq:mm-excitation-conj} with $m=0$ relates the values on the two sides of the positive imaginary axis to each other by complex conjugation, and we take the limit from $\Re\omega>0$, in which the dataset~\cite{motohashi_2026_24385291} is computed.
The residue of $G^{\rm out}$ is nevertheless single-valued there: the two values of $\mathcal B_n$ come from the amplitude $D_n$, which cancels in the product $\mathcal B_n\Phi_n(r_{\rm o})\Phi_n(r_{\rm s})$ of \eqref{eq:mm-excitation-definition}.
No such relation holds at fixed $(s,\ell,m)$ between the excitation factors at the complex-conjugate frequencies $\omega_n$ and $\omega_{-n}$, since the radial equation is not invariant under $\omega\mapsto\omega^*$ alone.

\subsection{Opposite spin weight}
\label{app:symmetry-s}

The excitation factors of spin weights $s$ and $-s$ are related at the same frequency by the Teukolsky--Starobinsky identities~\cite{Teukolsky:1974yv,Starobinsky:1974,Chandrasekhar:1985kt}, which map the solutions $R^{\rm in}$, $R^{\rm out}$, and $R^{\rm up}$ of spin weight $-|s|$ to those of spin weight $|s|$ without changing $\omega$.
Specifically, the Teukolsky--Starobinsky identities give the relation \eqref{eq:mm-excitation-TS}, where $|\mathcal C_{|s|}|^2$ is the squared modulus of the Starobinsky constant $\mathcal C_{|s|}$ at real frequencies, continued analytically in $\omega$ and evaluated at $\omega_n$.
In terms of the separation constant ${}_{-|s|}\lambdabar$ of \eqref{eq:Frob-polynomial-radial} for spin weight $-|s|$, it is given by~\cite{Teukolsky:1974yv,Starobinsky:1974,Chandrasekhar:1985kt}
\begin{align}
 |\mathcal C_0|^2&=1,\notag\\
 |\mathcal C_1|^2&={}_{-1}\lambdabar^2+4am\omega-4a^2\omega^2,\notag\\
 |\mathcal C_2|^2&=\left[({}_{-2}\lambdabar+2)^2+4am\omega-4a^2\omega^2\right]\left({}_{-2}\lambdabar^2+36am\omega-36a^2\omega^2\right)\notag\\
 &\quad+(2\,{}_{-2}\lambdabar+3)(96a^2\omega^2-48am\omega)
 +144\omega^2(M^2-a^2).
 \label{eq:Starobinsky-constants}
\end{align}
The polynomials in $k/\kappa_{\rm H}$ that the identities produce in the horizon normalizations cancel against the horizon Wronskian in $G^{\rm out}$, so that \eqref{eq:mm-excitation-TS} holds at every Matsubara frequency with $\omega_n\ne0$ and $|\mathcal C_{|s|}|^2\ne0$.
In outline, the operator $\mathcal T=(\partial_r-iK/\Delta)^{2|s|}$ maps solutions of spin weight $-|s|$ to those of spin weight $|s|$ at the same $\omega$, and the Wronskians \eqref{eq:radial-Wronskian-definition} of the two spin weights obey $W_{|s|}[\mathcal Tf,\mathcal Tg]=|\mathcal C_{|s|}|^2W_{-|s|}[f,g]$, which we have also verified symbolically for $|s|=1$ and $2$.
Since $\mathcal T$ preserves the horizon behaviors of $R^{\rm in}$ and $R^{\rm out}$ up to constant factors, it holds that 
\begin{equation}
\frac{{}_{|s|}R^{\rm out}(r_{\rm o}){}_{|s|}R^{\rm in}(r_{\rm s})}{W_{|s|}[{}_{|s|}R^{\rm in},{}_{|s|}R^{\rm out}]}
=\frac{\mathcal T_{\rm o}\mathcal T_{\rm s}}{|\mathcal C_{|s|}|^2}\frac{{}_{-|s|}R^{\rm out}(r_{\rm o}){}_{-|s|}R^{\rm in}(r_{\rm s})}{W_{-|s|}[{}_{-|s|}R^{\rm in},{}_{-|s|}R^{\rm out}]},
\end{equation}
where $\mathcal T_{\rm o/s}\coloneqq\bigl(\partial_{r_{\rm o/s}}-iK(r_{\rm o/s})/\Delta(r_{\rm o/s})\bigr)^{2|s|}$ is $\mathcal T$ with $r$ replaced by $r_{\rm o}$ or $r_{\rm s}$.
At infinity, $\mathcal T$ multiplies the incoming wave $r^{-1}e^{-i\omega r_*}$ by $(-2i\omega)^{2|s|}$ at leading order, so that, by the Wronskian identity, it multiplies the outgoing wave by $t_{\rm out}=|\mathcal C_{|s|}|^2/(-2i\omega)^{2|s|}$, and the unit-outgoing modes are related by $\mathcal T\,{}_{-|s|}\Phi_n=t_{\rm out}\,{}_{|s|}\Phi_n$.
Taking the residue at $\omega_n$ then gives ${}_{|s|}\mathcal B_n=t_{\rm out}^2\,{}_{-|s|}\mathcal B_n/|\mathcal C_{|s|}|^2$, which is \eqref{eq:mm-excitation-TS}.

Since the boundary between the two sequences is at $n=s$, the same $n$ can belong to different sequences for $s$ and $-s$: for example, the points $n=-1$, $0$, and $1$, which are on the upper sequence for $s=-2$, are on the lower sequence for $s=2$, and the central frequency $n=-2$ for $s=-2$ is on the lower sequence for $s=2$.
We verified \eqref{eq:mm-excitation-TS} numerically for $|s|=1$ and $2$ with $\ell=m=2$, and for $|s|=1$ with $\ell=m=1$, at $a/M=0.3$, $0.7$, and $0.9$ and $-7\le n\le5$, within $2\times10^{-83}$, computing the excitation factors of spin weights $s$ and $-s$ independently with \texttt{KerrSpectrum.jl}~\cite{KerrSpectrum} at 384-bit precision.
The spin-flip conjugation of Sec.~\ref{sec:Teu}, which relates $s$ at $\omega$ to $-s$ at $\omega^*$, gives no such relation, since it exchanges the ingoing and outgoing waves both at the horizon and at infinity.

\subsection{Real-frequency point}
\label{app:real-frequency-point}

The excitation factor $\mathcal B_0$ at the real frequency $\omega_0=m\Omega_{\rm H}$ with $m\ne0$ is singular in the Schwarzschild limit, where $\omega_0\simeq ma/(4M^2)$ tends to zero.
Its leading behavior follows from \eqref{eq:mm-excitation-exact}, in which the factor $e^{-2n\kappa_{\rm H}C_{\rm H}}$ equals unity at $n=0$.
For $s<0$ the point $n=0$ lies on the upper sequence with $N=|s|$, and two quantities have to be evaluated in this limit: the obstruction $F_{|s|}^{(+)}$ and the asymptotic amplitude $D_0=B^{\rm ref}(\omega_0)$.
The obstruction remains finite: at $a=0$ and $\omega=0$ the radial equation is hypergeometric, and the recurrence \eqref{eq:main-Frobenius-recurrence} gives
\begin{equation}
 F_{|s|}^{(+)}\to\frac{(-1)^s(\ell-s)!}{(\ell+s)!\,[(|s|-1)!]^2}.
 \label{eq:obstruction-static}
\end{equation}

The divergence originates from the asymptotic amplitude.
At low frequency $R^{\rm in}$ tends to the static solution $\Delta^{-s}{}_2F_1(-\ell-s,\ell+1-s;1-s;-x)$ with $x=(r-r_+)/d$, and the matching to the far region, derived at $ma=0$ in Appendix~\ref{app:scalar-exception}, gives
\begin{equation}
 D_0\simeq\frac{(-s)!\,(2\ell)!\,(2\ell+1)!}{\ell!\,[(\ell-s)!]^2}\,
 (2M)^{-\ell-s}(2i\omega_0)^{-\ell-s-1}.
 \label{eq:D0-static}
\end{equation}
Inserting the two limits \eqref{eq:obstruction-static} and \eqref{eq:D0-static} into \eqref{eq:mm-excitation-exact}, with $d\to2M$ and $r_+^2+a^2\to4M^2$, we obtain
\begin{equation}
 (2M)^{-2s}\mathcal B_0\simeq
 \frac{(-1)^{\ell+1}[(2\ell)!\,(2\ell+1)!]^2}{2(\ell!)^2[(\ell-s)!]^3(\ell+s)!}
 \left(\frac{M}{ma}\right)^{2(\ell+s+1)}.
 \label{eq:B0-small-spin}
\end{equation}

The same expression holds for $s=0$, where $n=0$ is the central frequency and the middle line of \eqref{eq:mm-excitation-exact} applies, and for $s>0$ by \eqref{eq:mm-excitation-TS}, since $|\mathcal C_{|s|}|^2\to[(\ell+|s|)!/(\ell-|s|)!]^2$ in this limit.
The excitation factor thus diverges as $(M/a)^{2(\ell+s+1)}$, with a real coefficient of sign $(-1)^{\ell+1}$.
For $s=-2$ and $\ell=m=2$, $F_2^{(+)}\to24$ and $D_0\simeq-5i/(2\omega_0)$ with $\omega_0\simeq a/(2M^2)$, so that $(2M)^4\mathcal B_0\simeq-(75/4)(M/a)^2$.

The asymptotic amplitude \eqref{eq:D0-static} is derived in Appendix~\ref{app:scalar-exception} for $\omega\to0$ at $ma=0$, whereas here $ma$ and $\omega$ vanish together along $\omega=m\Omega_{\rm H}$; we therefore checked \eqref{eq:B0-small-spin} numerically.
For the 44 modes with $m\ne0$ of the dataset~\cite{motohashi_2026_24385291}, which have $s\le0$, the tabulated values at $0.01\le a/M\le0.08$, extrapolated to $a=0$, agree with \eqref{eq:B0-small-spin} within $3\times10^{-2}$, and within $3\times10^{-4}$ for $m=1$.
For $s=-2$ and $\ell=m=2$, a direct integration of the radial equation gives a ratio to \eqref{eq:B0-small-spin} that differs from unity by $8.0\times10^{-3}$ at $a/M=5\times10^{-4}$ and by $3.6\times10^{-3}$ at $a/M=2\times10^{-4}$, consistent with relative corrections of order $(a/M)\ln(a/M)$.
At $a=0$ this point is the zero-frequency exception treated in Sec.~\ref{sec:zero-frequency}.

\section{Numerical computations and checks}
\label{app:numerics}
This appendix collects the numerical checks of the exact residues of Sec.~\ref{sec:time} and the computation of the excitation factors of Sec.~\ref{sec:mm-excitation} with the checks of their accuracy.

Throughout the paper, the numerical calculations were performed with our Julia code \texttt{KerrSpectrum.jl}~\cite{KerrSpectrum}, which was originally developed for the computation of the QNM dataset~\cite{motohashi_2024_12696857} in Ref.~\cite{Motohashi:2024fwt}.
This code allows arbitrary-precision arithmetic and implements Leaver's method~\cite{Leaver:1985ax} with the Nollert improvement~\cite{Nollert:1993zz} and the MST formalism~\cite{Mano:1996vt,Mano:1996mf,Sasaki:2003xr} for the Teukolsky equation.
In addition to the standard Nollert improvement for the radial continued fraction, we implemented an analogous improvement of the truncation of the angular continued fraction.
We make use of this code to compute the Matsubara residues and excitation factors.
The resulting dataset is publicly available~\cite{motohashi_2026_24385291}; it was computed with a development version of the code~\cite{KerrSpectrum} preceding its first release, v0.1.0.

\subsection{Exact residues}
\label{sec:finite-residue-checks}
Regarding the exact Green-function residues in Sec.~\ref{sec:time},
we compare three evaluations of the complex residues: direct MST evaluation of the horizon-basis decomposition \eqref{eq:Rupdecomp} via \eqref{eq:MST-direct-projection}, the substituted MST residue formulae \eqref{eq:Gin-upper-MM-residue} and \eqref{eq:Gout-lower-MM-residue}, and the finite Frobenius expression \eqref{eq:main-residue-factorization}.
The comparison uses $r_{\rm o}=r_++0.4M$ and $r_{\rm s}=r_++0.2M$ for
\begin{equation}
 (s,\ell,m,a/M)\in
 \left\{\begin{gathered}
 (-2,2,2,0.7),\\
 (-1,2,1,0.5),\\
 (0,1,1,0.3),\\
 (-2,3,1,0.5)
 \end{gathered}\right\}.
 \label{eq:residue-validation-parameters}
\end{equation}
For each choice, we take $j=0,1$ on both sequences, giving 16 cases.
All are included in the comparison, including the upper-sequence $j=1$ point at the superradiant bound for $s=-2$.

The direct MST evaluation solves \eqref{eq:Rupdecomp} and its radial derivative for the two connection coefficients at a finite exterior radius, using MST values of the three homogeneous solutions:
\begin{equation}
 \begin{pmatrix}
 R^{\rm in}&R^{\rm out}\\
 \partial_r R^{\rm in}&\partial_r R^{\rm out}
 \end{pmatrix}_{r=r_{\rm o}}
 \begin{pmatrix}C^{\rm ref}\\C^{\rm up}\end{pmatrix}
 =\begin{pmatrix}R^{\rm up}\\\partial_r R^{\rm up}\end{pmatrix}_{r=r_{\rm o}}.
 \label{eq:MST-direct-projection}
\end{equation}
The system is evaluated at the nonzero frequency offsets specified below, where the horizon basis is nondegenerate; it is a change of radial basis, not an orthogonal projection.
The resulting $C^{\rm ref}$ and $C^{\rm up}$ are inserted into \eqref{eq:Ginout}, together with the independently evaluated MST amplitudes and radial functions, to construct the two kernels without using the explicit residue formulae.
From these kernels, the direct evaluation extracts the sectoral residue from $\delta\omega[G^A(\omega_\star+\delta\omega)-G^A(\omega_\star-\delta\omega)]/2$ with $M\delta\omega=10^{-5},5\times10^{-6}$, followed by Richardson extrapolation.
The substituted MST formulae \eqref{eq:Gin-upper-MM-residue} and \eqref{eq:Gout-lower-MM-residue} instead use symmetric averages of their regular limiting expressions at $M\delta\omega=\pm2\times10^{-4},\pm10^{-4}$, also with fourth-order extrapolation.
The eight refined $j=0$ tests increase the working precision from 70 to 90 digits and reduce all offsets by a factor of ten.
Their maximum discrepancy decreases from $7.657\times10^{-13}$ to $7.657\times10^{-17}$; a same-offset precision check identifies extrapolation, rather than roundoff, as the limiting error of the original grid.
The $j=1$ cases were not rerun at refined offsets.

At 70-digit working precision the two MST evaluations agree to relative differences below $10^{-12}$ in all 16 cases; the independent Frobenius residues agree with the direct MST results to below $2\times10^{-17}$.
The independent Frobenius calculation evaluates the finite recurrence and the regular solutions in \eqref{eq:main-residue-factorization} at the pole itself.
It recomputes the angular eigenvalue with 40 and 60 spherical harmonics at 100-digit precision, and compares radial sums truncated at 180 and 240 terms.
All sample radii lie inside the local convergence disk; these tests do not evaluate continuation outside it.
At larger exterior radii, the regular solution can instead be continued by integrating the radial equation from data inside that disk.
These comparisons use independently computed angular input at the sample points; they do not establish a global angular-sheet identification, large-index asymptotics, or convergence of an infinite residue sum.

Separate MST checks at $(s,\ell,m,a/M)=(-2,2,2,0.7)$, $r_{\rm s}/M=2$, and $r_{\rm o}/M=2.2$ probe the central frequency, the upper $j=0,1$ points, and the lower $j=0$ point with real offsets $M\delta\omega=10^{-5},10^{-7}$.
They check opposite sectoral residues and agreement of their sum with the full kernel, using the connection identities; they are not an independent numerical test of the explicit middle line of \eqref{eq:main-residue-factorization}.
We therefore tested the middle line separately, through $G^{\rm out}=\Delta^s(r_{\rm s})R^{\rm out}(r_>)R^{\rm in}(r_<)/W[R^{\rm in},R^{\rm out}]$, which follows from \eqref{eq:Rupdecomp}, \eqref{eq:boundary-Wronskians-in-up}, and \eqref{eq:Ginout}.
At $\omega=\omega_s\pm\delta\omega$ with $M\delta\omega=10^{-6}$, $5\times10^{-7}$, and $2.5\times10^{-7}$, $R^{\rm in}$ is evaluated from its MST series of hypergeometric functions and $R^{\rm out}$ from the same series for spin weight $-s$ at $\omega^*$ through \eqref{eq:Routin}, and the Wronskian is computed from them numerically, without using \eqref{eq:boundary-Wronskians-in-out}, \eqref{eq:central-frequency-regular-solution}, or the connection coefficients.
For the four parameter sets \eqref{eq:residue-validation-parameters}, with $r_{\rm o}=r_++0.4M$ and $r_{\rm s}=r_++0.2M$ and 77-digit working precision, the residue extracted with Richardson extrapolation agrees with the middle line of \eqref{eq:main-residue-factorization}, evaluated with the horizon series \eqref{eq:main-horizon-series} at $\omega_s$, to relative differences below $4\times10^{-34}$.

\subsection{Excitation factors}
\label{app:excitation-numerics}

Next, we describe the computation of the Matsubara excitation factors presented in Secs.~\ref{sec:excitation-spin} and \ref{sec:excitation-extremal} and the checks of their accuracy.
The angular eigenvalue at $a\omega_n$ is the continuation of the spherical value $\ell(\ell+1)-s(s+1)$ along the straight segment from $0$ to $a\omega_n$, obtained by Newton's method on Leaver's angular continued fraction.
The amplitudes $D_n$ follow from the MST connection formulae collected in Appendix~\ref{app:mst}, with the renormalized angular momentum $\nu$ solved from the MST equation and continued in $a/M$ from the extremal end.
Since $\nu$ is defined only modulo integers and $\nu\mapsto-\nu-1$~\cite{Sasaki:2003xr}, any representative gives the same $\mathcal B_n$.
The continuation fixes the representative also where $\nu$ meets its reflection about a half-integer, which can occur for $m=0$ and for $n=0$; at a real frequency, as at $n=0$, a complex $\nu$ has an integer or half-integer real part~\cite{Fujita:2005kng}, see also Sec.~4.4 of Ref.~\cite{Sasaki:2003xr}: a real $\nu$ is continued continuously, and for a complex pair on a half-integer we take $\Im\nu<0$ for $n\ge0$ and $\Im\nu>0$ for $n<0$.
The obstruction $F_N^{(\pm)}$ follows from $N-1$ steps of the recurrence \eqref{eq:main-Frobenius-recurrence}.

Every value was computed with two settings, 384 bits with truncation order 150 of the MST series and of the angular continued fraction, and 512 bits with order 200, which agree to 55 digits or better.
Among the values at the six spins beyond $1-10^{-6}$, the 26 for which this agreement is below 60 digits were recomputed with 640 bits and order 250; they agree with the tabulated values to the 50 digits given.
Spurious roots of the truncated $\nu$ equation, which satisfy it but give meaningless amplitudes, were excluded by recomputing the amplitude ratios with $\nu+1$ and $-\nu-1$.

As an independent check, we integrated the radial equation \eqref{eq:Frob-polynomial-radial} directly.
The regular solution $R^{\rm reg}_n$ is started from its horizon series near the horizon and continued in the lower half of the complex $r$ plane, with $r_*$ of \eqref{eq:tortoise} continued along the path, out to $|r|\gg1/|\omega_n|$ in the direction
\begin{equation}
 \arg r=-\frac{\pi}{2}-\arg\omega_n ,
 \label{eq:outgoing-ray}
\end{equation}
in which $|e^{i\omega_nr}|$ grows fastest and the outgoing wave $r^{-1-2s}e^{i\omega r_*}$ dominates the incoming one; its coefficient follows by matching to the asymptotic series of the two waves.
For real positive frequency the direction \eqref{eq:outgoing-ray} is the negative imaginary one.
The coefficient obtained there equals the amplitude defined on the real axis in \eqref{eq:Rinasymp} and \eqref{eq:Routasymp}, because the asymptotic expansions of the outgoing and incoming solutions hold in the sectors $-\pi<\arg(\omega r)<2\pi$ and $-2\pi<\arg(\omega r)<\pi$, respectively~\cite{Olver:1997:ASF}, which contain both directions.
Rotating the direction with $\arg\omega$ then continues these amplitudes analytically to complex frequencies with $\Re\omega>0$.
On the positive imaginary axis, i.e., for $n>0$ with $m=0$ or $a=0$, both methods give the limit from $\Re\omega>0$ (the principal branch), in accord with the convention stated after \eqref{eq:unit-outgoing-modes}.

With the angular eigenvalue from a spectral matrix and 90-digit arithmetic, this second method reproduces $\mathcal B_n$ and the angular eigenvalue to all 50 digits at all 267 spins with $a>0$, for $(s,\ell,m)=(-2,2,2)$ with $n=-3$, $-1$, $0$, $1$, and $2$, for $(-2,5,5)$ with $n=-5$ and $1$, for $(-1,3,0)$ with $n=-3$ and $2$, and for $(0,2,1)$ with $n=-2$ and $3$.
The same integration, applied to $B^{\rm inc}$ and $B^{\rm ref}$ at a QNM frequency with the derivative of $B^{\rm inc}$ from Cauchy integrals, reproduces the excitation factor \eqref{eq:qnm-excitation-factor} of the fundamental mode with $\ell=m=2$ in the dataset~\cite{motohashi_2024_12696857} within $3\times10^{-17}$ at $a=0$ and $a/M=0.7$, which tests the normalization conventions.
The prefactors and the obstruction in \eqref{eq:mm-excitation-exact} were further tested against residues computed numerically on small circles around the Matsubara frequencies with the MST solutions at generic frequencies, within $3\times10^{-33}$.

\end{widetext}

\onecolumngrid
\clearpage
\twocolumngrid
\bibliography{ref}
\end{document}